\documentclass[11pt]{article}
\usepackage[margin=2.4cm]{geometry}
\usepackage{amsmath,amssymb,amsthm,mathtools,mathrsfs}
\usepackage{xspace}
\usepackage{xcolor}
\usepackage{graphicx}
\usepackage{hyperref}
\usepackage[most]{tcolorbox}
\usepackage{tikz}
\usetikzlibrary{arrows.meta}
\usepackage{array}
\usepackage{longtable}
\usepackage{algorithm}
\usepackage{algpseudocode}
\usepackage{todonotes}
\usepackage{dsfont}
\usepackage[c2,short]{optidef}
\usepackage{stmaryrd}
\usepackage[section]{placeins}

\theoremstyle{plain}
\newtheorem{theorem}{Theorem}[section]
\numberwithin{equation}{section}
\newtheorem{lemma}{Lemma}[section]
\newtheorem{corollary}{Corollary}[section]
\newtheorem{proposition}{Proposition}[section]
\theoremstyle{definition}
\newtheorem{definition}{Definition}[section]
\theoremstyle{remark}
\newtheorem{remark}{Remark}[section]

\definecolor{defboxgray}{gray}{0.94}
\tcolorboxenvironment{definition}{%
  enhanced, breakable, boxrule=0pt, arc=2pt,
  colback=defboxgray, colframe=defboxgray,
  boxsep=3pt, left=7pt, right=7pt, top=5pt, bottom=5pt,
  before skip=8pt, after skip=8pt%
}

\definecolor{functionality}{rgb}{0.094869,0.500000,0.000000}
\definecolor{requirements}{rgb}{0.555789,0.000000,0.000000}
\definecolor{implementations}{RGB}{214,120,5}
\definecolor{dpcolor}{rgb}{0.5,0,0.5}
\definecolor{functors}{rgb}{0.5,0,0.5}
\definecolor{upcolor}{RGB}{252,3,107}
\colorlet{downcolor}{orange}
\definecolor{colorposetsymbol}{RGB}{90,90,90}
\definecolor{elementscolor}{rgb}{0.1,0,0.4}
\colorlet{formulasetcolor}{brown}

\providecommand{\mathcolor}[2]{{\color{#1}#2}}
\newcommand{\EM}[1]{\ensuremath{#1}\xspace}
\newcommand{\CatSymbol}[1]{\textup{\textbf{#1}}\xspace}
\newcommand{\colF}{\color{functionality}}
\newcommand{\colR}{\color{requirements}}
\newcommand{\colI}{\color{implementations}}
\newcommand{\colDown}{\color{downcolor}}

\newcommand{\styledp}[1]{\mathcolor{dpcolor}{\mathbf{#1}}}
\newcommand{\stylefunctors}[1]{\mathcolor{functors}{#1}}
\newcommand{\stylepos}[1]{\mathcolor{colorposetsymbol}{#1}}
\newcommand{\styleelements}[1]{{\color{colorposetsymbol}{#1}}}
\definecolor{morphisms}{RGB}{46,117,189}      
\definecolor{componentcolor}{RGB}{0,125,110}  
\definecolor{linkcolor}{RGB}{155,100,65}      
\definecolor{edgecolor}{RGB}{180,0,80}        
\definecolor{bandQ}{RGB}{255,215,170}       
\definecolor{bandE}{RGB}{190,220,245}       
\definecolor{bandS}{RGB}{255,236,140}       
\definecolor{playercolor}{RGB}{0,80,200}     
\newcommand{\stylemorph}[1]{{\mathcolor{morphisms}{#1}}}
\newcommand{\stylemaps}[1]{{\stylemorph{#1}}}
\newcommand{\stylecomp}[1]{{\mathcolor{componentcolor}{#1}}}
\newcommand{\stylelink}[1]{{\mathcolor{linkcolor}{#1}}}
\newcommand{\styleedge}[1]{{\mathcolor{edgecolor}{#1}}}
\newcommand{\stylefun}[1]{{\mathcolor{functionality}{#1}}}
\newcommand{\stylereq}[1]{{\mathcolor{requirements}{#1}}}
\DeclareRobustCommand{\player}[1]{\textcolor{playercolor}{#1}}   
\DeclareRobustCommand{\boxname}[1]{\textit{#1}}                  
\newcommand{\makesymbolpos}[1]{\EM{\stylepos{\mathbf{#1}}}}
\newcommand{\one}{\makesymbolpos{1}}
\newcommand{\funsp}{\EM{{\colF \mathbf{F}}}}
\newcommand{\funel}{\EM{{\colF f}}}
\newcommand{\funelop}{\EM{{\colF f^*}}}
\newcommand{\ressp}{\EM{{\colR\mathbf{R}}}}
\newcommand{\resel}{\EM{{\colR r}}}
\newcommand{\impsp}{\EM{{\colI\mathbf{I}}}}
\newcommand{\imp}{\EM{{\colI i}}}
\newcommand{\prov}{{\colF\aword{prov}}}
\newcommand{\req}{{\colR\aword{req}}}
\newcommand{\genericfunsp}[1]{\EM{{\colF \mathbf{#1}}}}
\newcommand{\genericressp}[1]{\EM{{\colR \mathbf{#1}}}}
\newcommand{\DP}{\CatSymbol{DP}}

\newcommand{\Pos}{\CatSymbol{Pos}}
\newcommand{\Bool}{\CatSymbol{Bool}}
\newcommand{\adpa}{\styledp{d}}
\newcommand{\adpb}{\styledp{e}}
\newcommand{\aword}[1]{\mathsf{#1}}
\newcommand{\posA}{\makesymbolpos{P}}
\newcommand{\posB}{\makesymbolpos{Q}}
\newcommand{\posAel}{\styleelements{p}}
\newcommand{\posBel}{\styleelements{q}}
\newcommand{\tup}[1]{\left\langle #1 \right\rangle}
\DeclareMathOperator*{\Min}{Min}
\DeclareMathOperator*{\Max}{Max}

\newcommand{\lowersets}{{\colDown L}}
\newcommand{\powersetof}[1]{\mathcal{P}#1}
\newcommand{\toinpos}{\mathrel{{\to}_{\Pos}}}

\newcommand{\toinSDCS}{\mathrel{{\to}_{\SDCScat}}}
\newcommand{\downitsymbol}{{\colDown\downarrow}}

\newcommand{\op}{\text{op}}

\newcommand{\vertices}{\mathcal{V}}
\newcommand{\edges}{\mathscr{E}}

\newcommand{\dpthen}{\mathbin{\fatsemi}}
\DeclareMathOperator{\Tr}{Tr}
\newcommand{\sem}[1]{\llbracket #1\rrbracket}
\newcommand{\Paracat}{\textup{\textbf{Para}}(\DP)}
\newcommand{\SDCScat}{\textup{\textbf{SDCS}}}

\newcommand{\OGcat}{\textup{\textbf{OG}}(\DP)}
\newcommand{\forgetfunctor}{\stylefunctors{\aword{Forget}}}
\newcommand{\onefunctor}{\stylefunctors{\aword{One}}}
\newcommand{\ogfunctor}{\stylefunctors{\aword{Game}}}
\newcommand{\Uposet}{{\colF\mathbf{U}}}
\newcommand{\Vposet}{{\colR\mathbf{V}}}

\theoremstyle{definition}

\newcommand{\ak}{\alpha(k)}

\newcommand{\DPk}[1]{\DP(\funsp_{k}, \ressp_{k})}

\definecolor{utilities}{RGB}{0, 80, 200}

\definecolor{dpH}{RGB}{153, 76, 0}

\newcommand{\diagramdp}{\styledp{z}}
\newcommand{\principaldp}{\adpb}
\newcommand{\feasibledp}{\adpa}
\newcommand{\candidatedp}{\styledp{g}}
\newcommand{\testdp}{\styledp{h}}
\newcommand{\minimaldp}{\styledp{m}}

\newcommand{\DPUk}{\DP({\colF\mathbf{U}}_k, {\colR \mathbf{V}}_k)}

\newcommand{\equilibria}{\mathcal{E}}
\newcommand{\maxequilibria}{\equilibria^{\max}}
\newcommand{\strategies}{\mathcal{S}}
\newcommand{\strategiesk}{\mathcal{S}_k}

\newcommand{\marginalk}{{\stylemaps{\eta}_k}}
\newcommand{\marginali}[1]{{\stylemaps{\eta}_{#1}}}

\newcommand{\players}{\mathcal{N}}
\newcommand{\ownport}{{\stylemaps{\pi}_k}}
\newcommand{\otherport}{{\stylemaps{\sigma}_k}}
\newcommand{\ownposet}{\makesymbolpos{W}_k}
\newcommand{\ownporti}[1]{{\stylemaps{\pi}_{#1}}}

\newcommand{\extport}{{\stylemaps{\tau}_k}}
\newcommand{\ownposeti}[1]{\makesymbolpos{W}_{#1}}

\newcommand{\resultquery}{\mathcal{Q}}
\newcommand{\approximatedresultquery}{\bar{\resultquery}}

\newcommand{\equalitycondition}{\resultquery\cap\equilibria=\maxequilibria}
\newcommand{\inequalitycondition}{\resultquery\cap\equilibria\subseteq\maxequilibria}

\newcommand{\FixFunMinReq}{\EM{\stylefunctors{\aword{Fix\-Fun\-Min\-Req}}}}
\newcommand{\FixReqMaxFun}{\EM{\stylefunctors{\aword{Fix\-Req\-Max\-Fun}}}}
\newcommand{\FixReqMaxFunI}{\textsf{{\color{functors}Fix\-Req\-Max\-Fun}{\colI I}}\xspace}

\newtheorem{assumption}{Assumption}

\newcommand{\wcompatibility}{(W)\xspace}
\newcommand{\pfcompatibility}{(PF)\xspace}

\makeatletter
\renewenvironment{proof}[1][\proofname]{\par
  \pushQED{\qed}%
  \normalfont \topsep18\p@\@plus6\p@\relax
  \trivlist
  \item[\hskip\labelsep\itshape #1\@addpunct{.}]\ignorespaces
}{%
  \popQED\endtrivlist\@endpefalse
}
\makeatother

\title{Towards a theory of strategic interactions in monotone co-design problems}
\author{Lorenzo Fiaschi, Andrea Censi\\[4pt]
  {\small Institute for Dynamic Systems and Control}\\
  {\small Department of Mechanical and Process Engineering, ETH Zurich}\\
  {\small \texttt{lfiaschi@ethz.ch}, \texttt{acensi@ethz.ch}}}

\begin{document}
\maketitle

\begin{abstract}
Complex engineering systems are often designed by a group of agents, each with their own objectives and constraints. 
For example, a space mission is the result of several stakeholders such as a space agency, a company designing the spaceship, and one designing the rocket.
Large-scale initiatives like these are made possible by a consortium of companies, each in charge of the implementation of a different part of the system.
Monotone co-design is the state-of-the-art methodology to model and solve complex engineering systems.
However, it assumes that the design is centralised or that the agents are cooperative and share a common goal.
In practice, the design problem is not only a matter of engineering, but also a matter of strategic interaction among the agents.
The final outcome will be an equilibrium among the agents' diverging interests.
In this paper, we introduce a class of strategic interactions within monotone co-design problems, and we propose a theory to model and solve them.
Results are validated on two illustrative scenarios concerning the design of a space mission.
This represents a first step towards a general theory of strategic interactions in monotone co-design problems.
\end{abstract}

\section{Introduction}
\label{sec:introduction}

Complex engineering systems are often designed by a group of agents, each with their own objectives and constraints \cite{lewis1998_collaborative}.
For example, urban mobility is shaped by several stakeholders: the city sets the rules, the transport companies operate the services, and the citizens choose how to travel \cite{d_he2025_hierarchical}.
Large-scale initiatives, such as a space mission, are made possible by a consortium of companies, each in charge of the implementation of a different part of the system.

\begin{figure}[t]
\centering
\includegraphics[width=0.81069\linewidth]{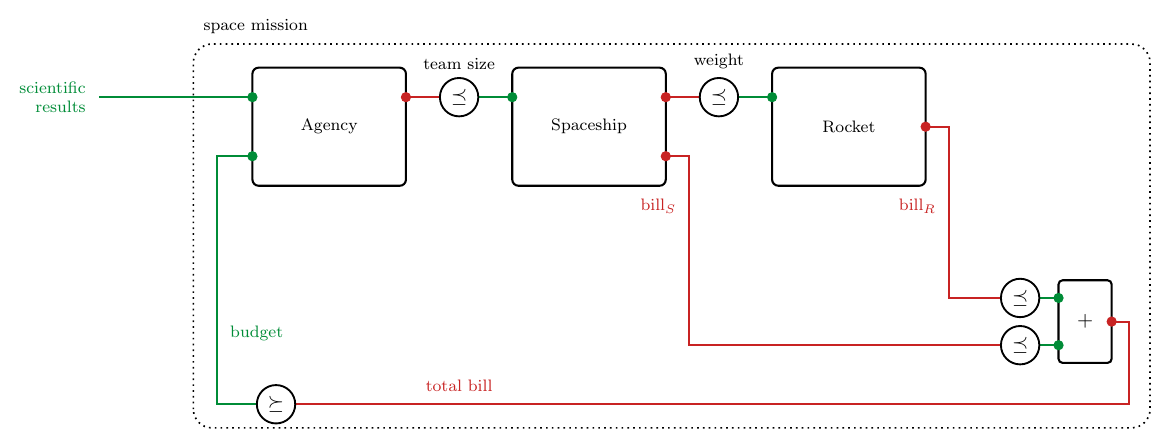}
\caption{The space mission as a co-design problem: one designer chooses the implementations of the three boxes.}
\label{fig:intro_codesign}
\end{figure}

Monotone co-design (MCD) is the state-of-the-art methodology to model and solve the design of complex engineering systems \cite{censi2015_theory,censi2026_mcdp_manual}.
In MCD, each subsystem is a design problem (DP), a box that relates the functionalities it provides to the requirements it needs.
The boxes are connected in a co-design diagram, in series, in parallel and with feedback.
The result is a monotone co-design problem (MCDP), whose solution is the set of the optimal trade-offs, its Pareto front.
Figure~\ref{fig:intro_codesign} shows an example, the design of a space mission.
The \boxname{Agency} provides scientific results and needs a team of a given size, which the \boxname{Spaceship} must carry.
The \boxname{Spaceship} needs a \boxname{Rocket} that lifts its weight.
The bills of the \boxname{Spaceship} and of the \boxname{Rocket} add up to a total bill, which cannot exceed the budget of the \boxname{Agency}.
So the budget closes a feedback loop.
One designer chooses the implementations of the three boxes, so that the mission is feasible and its scientific results are maximal.

However, MCD assumes that the design is centralised, or that the agents are cooperative and share a common goal.
For example, in \cite{zardini2019_mobility}, the authors design a mobility system as if a central authority made every decision, and they leave the interactions between the stakeholders to future work.
In practice, the design problem is not only a matter of engineering, but also a matter of strategic interaction among the agents.
The final outcome is an equilibrium among the agents' diverging interests.
Game theory has been used as a design tool since \cite{vincent1983_game}, and we review this literature in the next section.

\begin{figure}[t]
\centering
\includegraphics[width=0.81069\linewidth]{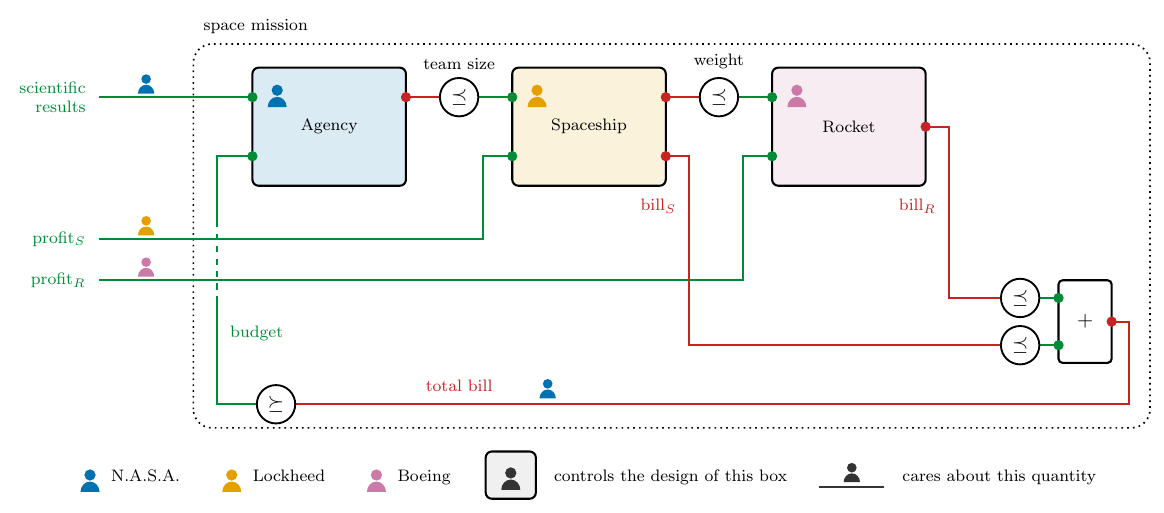}
\caption{The space mission as a strategic design of a common system: three players each design one box and care about different quantities.}
\label{fig:intro_sdcs}
\end{figure}

There are many possible ways to interpret a strategic interaction in an MCDP.
In the first one, a pool of agents designs one system together, but each agent wants the system to be aligned with its own interests.
Figure~\ref{fig:intro_sdcs} shows this interaction for the space mission.
\player{N.A.S.A.} designs the \boxname{Agency}, \player{Lockheed} designs the \boxname{Spaceship}, and \player{Boeing} designs the \boxname{Rocket}.
\player{N.A.S.A.} wants more scientific results and a lower total bill, while \player{Lockheed} and \player{Boeing} want higher profits.
A higher profit for a company means a higher bill for the agency, so their interests diverge.
Still, the mission exists only if the three designs fit together.
In the second one, some agents are not cooperative and want to sabotage the design of the system.
An example is the design of a network infrastructure, where some users want to overload it and make it unusable for the others.
In the third one, several systems are to be designed, and the players are competitors that want to be selected for the projects.
An example is research and development, where companies design their portfolios of products to enter as many projects as possible and maximise their profits.
More classes are possible, and they will be the object of future work.

In this paper, we focus on the first class, which we call \textit{Strategic design of a common system} (SDCS).
The contribution of this paper is the following:
\begin{itemize}
\item We introduce SDCS problems as a class of strategic interactions in MCDPs, and we develop the theoretical framework to model them (Section~\ref{sec:SDCS}).
\item We show that equilibria exist under a mild assumption (Theorem~\ref{thm:existence}).
We also study when the queries of MCD retrieve maximal equilibria: the query of the maximal utility DPs always contains some of them (Theorem~\ref{thm:maxfunminreq}), and two sufficient conditions make its equilibria exactly the maximal ones.
\item We propose an algorithm, based on the MCDP library, that retrieves a maximal equilibrium for each utility class of the maximal equilibria under either condition (Theorem~\ref{thm:library_retrieval}).
We validate it, and the theory, on two simplified scenarios of the design of a space mission (Section~\ref{sec:case_studies}).
\item We provide a categorical construction of SDCS problems within open games \cite{ghani2018_open}: every SDCS problem is an open game with the same equilibria (Section~\ref{sec:categorical_foundation}).
\end{itemize}

\section{Related work}

In this section, we present the existing literature about strategic interactions in joint decision making problems.
Game theory is the research field of reference for the SDCS setup.
Each of the listed contributions partially answers it but all of them fall short of being able to tackle it in its generality.

\subsection{Game theory in engineering design}
Game theory has found application in engineering design.
In \cite{vincent1983_game,lewis1997_modeling,lewis1998_collaborative}, the authors model the designer of each subsystem as a player with one or more objectives.
They observe that Nash equilibria are usually not Pareto-efficient.
Later works give a convergence condition for sequential best responses \cite{chanron2005_convergence}, and a protocol that reaches Pareto-efficient designs by sharing information \cite{ciucci2012_information}.
In \cite{smirnov2021_design}, the authors compare the equilibria with the centralised Pareto-efficient designs, for different allocations of the design variables among the designers.
They measure the gap on a combined heat and power plant with two design teams.
However, they do not give conditions under which the equilibria are Pareto-efficient.
All these works analyse games of two or three designers, each with real design variables and one real-valued objective.
In an SDCS problem, instead, players choose implementations of their boxes from a poset and have partially ordered utilities.

\subsection{Generalised Nash equilibrium problems}
Generalised Nash equilibrium problems (GNEPs) are games where the players' strategies are jointly constrained.
An SDCS problem falls in this category: the available strategies, i.e., designs for each player are those that jointly lead to a feasible system.
In \cite{facchinei2010_gnep,fischer2014_gnep}, the authors survey GNEPs with real variables and objectives.
They report that existence rests on continuity, convexity and compactness.
Equilibria often form a continuum, and many methods compute only variational equilibria, a subset of them.
However, these surveys do not consider partially ordered utilities, which instead are present in our setup.
In \cite{ding2000_hspace,ding2003_lconvex,yu2003_weak}, the authors investigate GNEPs with vector costs ordered by convex cones.
Through a scalarisation of the costs and a fixed-point theorem, they show that equilibria exist, in our sense \cite{ding2000_hspace,ding2003_lconvex} or in a weaker sense \cite{yu2003_weak}.
However, their results assume generalised forms of continuity, convexity and compactness, while our existence result assumes only that each box has finitely many maximal implementations and that every implementation lies below one of them (Assumption~\ref{ass:maximal}).
In \cite{kulkarni2014_shared,sagratella2017_mixed}, the authors show that global minimisers of a potential over a shared constraint are equilibria.
However, their potentials are real-valued, while ours takes values in a poset.
In \cite{monfared2021_poe}, the authors study the equilibria that are also Pareto-efficient, which they call Pareto-optimal equilibria.
They leave open which structures guarantee their existence.
In \cite{feinstein2024_vector}, the authors characterise all equilibria through vector optimisation problems, also for vector costs ordered by convex cones.
They compute them exactly only for linear games.
In \cite{sagratella2017_mixed}, the author notes that every Pareto-efficient profile is an equilibrium when each objective depends only on the player's own variables.
However, these works do not guarantee Pareto-efficient equilibria when utilities depend on other players' choices.

\subsection{Constraint games}
Constraint games use constraint programming to give finite games a compact representation \cite{nguyen2014_complete,palmieri2017_revisited}.
In \cite{nguyen2013_constraint}, the authors define this framework and propose a local search solver, which looks for one pure Nash equilibrium.
Each player controls some variables with finite domains, and a constraint satisfaction or optimisation problem defines its utility.
Hard constraints, shared by all players, forbid some strategy profiles.
A player can deviate only if the new profile satisfies the hard constraints.
In an SDCS problem, the feasibility of its MCD diagram plays the same role.
In \cite{nguyen2014_complete}, the authors develop a complete solver, which returns all the pure Nash equilibria.
They also show that deciding whether a constraint game with Boolean utilities has a pure Nash equilibrium is $\Sigma_2^p$-complete.
In \cite{palmieri2017_revisited}, the authors propose another complete solver, which handles only games without hard constraints.
It can exploit the graph of dependencies among the players.
However, in these works the utilities are Boolean or scalar, while in our setup they are partially ordered.

\subsection{Games on graphs}
An SDCS problem is a game played on an MCD diagram.
Games on graphs are studied both in game theory and in formal methods.
In graphical games, a graph states whose actions enter each player's payoff \cite{kearns2007_graphical}.
In \cite{gottlob2005_pure}, the authors show that the pure equilibria are exactly the solutions of a constraint problem on this graph.
In \cite{apt2008_comparing}, the authors show that every optimal solution of a weighted constraint problem is a Pareto-efficient equilibrium of its graphical game.
In network games, spectral properties of the network guarantee existence and uniqueness of equilibria \cite{parise2019_variational}.
In \cite{elliott2019_network}, the authors show that, in public goods games on networks, an equilibrium is Pareto-efficient only if nobody contributes.
In formal methods, games on graphs model interacting systems with their own objectives \cite{bouyer2012_ordered}.
In \cite{bouyer2012_ordered,kulkarni2024_incomplete,bruyere2025_automatic}, the authors study Nash equilibria when the players' preferences need not be total.
For turn-based games whose preferences are recognised by automata, equilibria exist if every preference is a preorder with finitely many classes of equally preferred plays \cite[Proposition~10, Theorem~11]{bruyere2025_automatic}.
In \cite{fisman2010_rational}, the authors synthesise an equilibrium that meets the system's specification.
In \cite{condurache2021_commons}, the authors also require that the equilibrium outcome does not deplete a shared energy resource.
However, none of these works combines partially ordered preferences with a constraint that couples the players' strategies, which instead are both present in our setup.
Moreover, in these works the graph states whose actions affect whom, or how the play moves between states.
In an SDCS problem, instead, the edges of the MCD diagram impose feasibility constraints between subsystems.

\subsection{Open games}
Finally, open games are the mathematical framework to model games in category theory.
MCD is founded on category theory.
Therefore, a comparison is necessary.
Compositional game theory builds games from smaller ones and draws them as string diagrams.
In \cite{ghani2018_open}, the authors introduce open games, which compose in sequence and in parallel.
Players choose through selection functions, and outcomes need not be real numbers.
In \cite{hedges2023_semantics}, the author builds open games over the \CatSymbol{Int} construction on directed-complete partial orders.
These open games form a compact closed category, so they also compose with feedback.
The author defines equilibria through the least fixed point of the play around the loop.
However, a loop carries moves or payoffs, while in an MCDP a loop imposes feasibility constraints.
In \cite{dilavore2021_network}, the authors build network games by mapping open graphs to open games.
They note that, in general, the equilibria of the whole game do not follow from those of its parts.
In \cite{capucci2022_translating}, the authors introduce open games with agency, and translate extensive form games into them, keeping their Nash equilibria.
A game consists of an arena, which carries moves and payoffs, and of the players' preferences.
A player can control several decisions.
The only constraint on its strategies is to choose the same move at all the nodes of an information set.
In \cite{capucci2023_diegetic}, the author plugs the players on top of the arena, as a system of their own.
In normal-form games, the Nash equilibria are the fixed points of this system.
In both works, the results on equilibria use argmax, so a player's strategy must be at least as good as every alternative.
In SDCS, instead, utilities are partially ordered, and it suffices that no alternative is strictly better.
However, none of these works considers a constraint that couples the players' strategies, which instead is present in the SDCS setup.
Moreover, none of them gives an existence result for equilibria.
Another difference is that, in \cite{ghani2018_open,hedges2023_semantics,dilavore2021_network}, it is the games that compose.
On the contrary, an SDCS problem of Definition~\ref{def:codesign_game} is one game, in which the subsystems to design compose to deliver the overall system.
In \cite{capucci2022_translating,capucci2023_diegetic}, as in Definition~\ref{def:codesign_game}, the arena is composed first, and the players are attached to it last.
However, in all these works, the string diagram describes how moves and payoffs flow between the players.
In SDCS, instead, the MCD diagram describes the structure of the system that the players design, which is one of the strengths of SDCS.
Nevertheless, in Section~\ref{sec:categorical_foundation} we show that every SDCS problem is an open game with the same equilibria.
There, the query of the maximal utility DPs (Definition~\ref{def:maxfunminreq}) returns the equilibria of the same open game with all the players merged into one, as when one agent makes both decisions of the prisoner's dilemma in \cite[pp.~246--247]{capucci2022_foundations}.

\section{Theoretical background}

In this section, we give a concise overview of the theoretical background needed for the present work.
\begin{definition}[Design problem with implementations, after {\cite[Definition~10]{censi2015_theory}} and {\cite[Definition~14.1]{censi2026_mcdp_manual}}]
\label{def:dpi}
A design problem with implementations (DPI) is a monotone relation $\adpa\colon\funsp^\op\times\ressp\toinpos\Bool$ represented by the tuple $\adpa=\tup{\funsp,\ressp,\impsp,\prov,\req}$ where 
\begin{itemize}
\item $\funsp$ is a poset of functionalities,
\item $\ressp$ is a poset of requirements,
\item $\impsp$ is a poset of implementations,
\item $\prov\colon\impsp\toinpos\funsp$ and $\req\colon\impsp\toinpos\ressp^{\op}$ are monotone maps.
\end{itemize}
Then,
\[
\adpa(\stylefun{f^*},\stylereq{r}) = \top_{\Bool} \iff \exists\,\imp\in\impsp \text{ such that } \prov(\imp) \succeq_{\funsp} \stylefun{f} \text{ and } \req(\imp) \preceq_{\ressp} \stylereq{r}.
\]
\end{definition}
We will use the symbol $\DP(\funsp,\ressp)$ to indicate the lattice of all the DPIs relating $\funsp$ and $\ressp$.
$\DP(\funsp,\ressp)$ is ordered pointwise, as a lattice of relations; a map such as \FixReqMaxFunI below, which returns one-implementation DPIs, takes and returns DPIs together with their representing tuples.
We will use the symbol $\DP_{\imp}(\funsp,\ressp)$ to indicate the DPI $\adpa\in\DP(\funsp,\ressp)$ whose implementation poset contains only $\imp$, i.e., $\impsp = \{\imp\}$.
For the sake of brevity, we will shorten a DPI notation to $\adpa=\tup{\funsp,\ressp,\impsp}$.
For a poset $\posA$, we write $\lowersets\posA$ for the poset of its lower sets, ordered by inclusion, and $\downitsymbol\posAel$ for the lower set of $\posAel\in\posA$.
We write $\one=\{\bullet\}$ for the one-point poset.

We now give the definition of an MCD diagram.
It is inspired by \cite[Definition~12]{censi2015_theory} and \cite[Definitions~25.10 and~25.19]{censi2026_mcdp_manual} but is rewritten to simplify the presentation of the theory coming next.

\begin{definition}[Monotone co-design diagram]
\label{def:codesign_graph}
An MCD diagram has the following constituents:
\begin{itemize}
  \item A multi-graph $\tup{\vertices,\edges}$
  \item A DPI $\adpa_v=\tup{\funsp_v, \ressp_v, \impsp_v}$ $\forall\,v\in\vertices$
  \item Each poset $\funsp_v=\prod_{j\in I_{\funsp_v}}\funsp_v^j$ and $\ressp_v=\prod_{j\in I_{\ressp_v}}\ressp_v^j$, with $I_{\funsp_v}$ and $I_{\ressp_v}$ finite and disjoint
  \item $\edges\subseteq\{\tup{\tup{v,j},\tup{v',l}}\mid v,v'\in\vertices,\ j\in I_{\ressp_v},\ l\in I_{\funsp_{v'}}\}\cup\{\tup{\bullet,\tup{v',l}}\mid v'\in\vertices,\ l\in I_{\funsp_{v'}}\}\cup\{\tup{\tup{v,j},\bullet}\mid v\in\vertices,\ j\in I_{\ressp_v}\}$, where $\ressp_v^j$ and $\funsp_{v'}^l$ are subposets of one poset
\end{itemize}
A joint implementation $\imp\in\prod_{v\in\vertices}\impsp_v$ is feasible if and only if
\[
\req_v^j(\imp_v)\preceq\prov_{v'}^l(\imp_{v'})\quad\forall\,\tup{\tup{v,j},\tup{v',l}}\in\edges,
\]
where $\prov_v^j$ and $\req_v^j$ are the components of the maps $\prov_v$ and $\req_v$ of the DPI $\adpa_v=\tup{\funsp_v,\ressp_v,\impsp_v}$ at $v$.
\end{definition}
Since DPIs that are in series, in parallel or in a loop in an MCD diagram compose into a DPI, an MCD diagram can be seen as a DPI on its own.
Its functionalities and requirements are those at the open edges, and its implementations are the feasible joint implementations:
\[
\tup{\prod_{\tup{\bullet,\tup{v,l}}\in\edges}\funsp_v^l,\ \prod_{\tup{\tup{v,j},\bullet}\in\edges}\ressp_v^j,\ \impsp},
\]
where $\impsp\subseteq\prod_{v\in\vertices}\impsp_v$ is the set of the feasible joint implementations, with the product order, $\prov(\imp)\coloneqq\tup{\prov_v^l(\imp_v)}_{\tup{\bullet,\tup{v,l}}\in\edges}$ and $\req(\imp)\coloneqq\tup{\req_v^j(\imp_v)}_{\tup{\tup{v,j},\bullet}\in\edges}$.
We now give the two queries of an MCDP.
\begin{definition}[Queries of a monotone co-design problem, after {\cite[Definitions~14.3 and~14.4]{censi2026_mcdp_manual}}]
\label{def:mcdp}
Let $\adpa=\tup{\funsp,\ressp,\impsp}$ be a DPI.
Given $\resel_0\in\ressp$, the query \FixReqMaxFun of the MCDP $\adpa$ is
\begin{customopti*}
{\Max}{\imp\in\impsp}{\prov(\imp)}{}{}
\addConstraint{\req(\imp)}{\preceq\resel_0.}
\end{customopti*}

Given $\funel_0\in\funsp$, the query \FixFunMinReq of the MCDP $\adpa$ is
\begin{customopti*}
{\Min}{\imp\in\impsp}{\req(\imp)}{}{}
\addConstraint{\funel_0}{\preceq\prov(\imp).}
\end{customopti*}
The solutions are the antichains of the maximal $\prov(\imp)$ and of the minimal $\req(\imp)$, with the implementations that attain them.
\end{definition}

The MCDP library solves an MCDP using Kleene's algorithm.
We now introduce the map \FixReqMaxFunI that models the MCDP library solver to address the first of the two problems in Definition~\ref{def:mcdp}.
Discussing the other problem is redundant for the purpose of this work and therefore avoided.
\begin{definition}[The map \FixReqMaxFunI]
\label{def:fixreqmaxfuni}
For a non-empty set $S$, let $\stylemaps{\aword{some}}(S)$ be one element of $S$, not specified which.
Given an MCDP $\adpa=\tup{\funsp,\ressp,\impsp}\in\DP(\funsp,\ressp)$ and $\resel_0\in\ressp$, the \FixReqMaxFunI is any map
\[
\begin{split}
\FixReqMaxFunI\colon&\DP(\funsp,\ressp)\times\ressp\to\powersetof{\DP(\funsp,\ressp)}\\
\tup{\adpa,\resel_0}&\mapsto\{\stylemaps{\aword{some}}(\{\DP_\imp(\funsp,\ressp)\mid\imp\in\impsp,\ \prov(\imp)=\stylefun{y},\ \req(\imp)\preceq\resel_0\})\mid\stylefun{y}\in Y\},
\end{split}
\]
where
\[
Y\coloneqq\Max\{\prov(\imp)\mid\imp\in\impsp,\ \req(\imp)\preceq\resel_0\}.
\]
\end{definition}

\begin{definition}[Trivial DPI]
A DPI $\adpa=\tup{\funsp,\ressp,\impsp}$ is said to be trivial if $\impsp$ is an antichain.
\end{definition}
Examples of trivial boxes are the sum, the product or the constants.

For a DPI $\adpa=\tup{\funsp,\ressp,\impsp}$, we denote by $M_{\adpa}$ the set of its maximal one-implementation DPIs,
\[
M_{\adpa}\coloneqq\Max\{\DP_{\imp}(\funsp,\ressp)\mid\imp\in\impsp\},
\]
and, for a tuple $\diagramdp$ of DPIs, $M_{\diagramdp}\coloneqq\prod_i M_{\diagramdp_i}$.

\begin{assumption}[Maximal implementations]
\label{ass:maximal}
For every DPI $\adpa=\tup{\funsp,\ressp,\impsp}$ in the study, $M_{\adpa}$ is finite, and every $\DP_{\imp}(\funsp,\ressp)$ with $\imp\in\impsp$ lies below an element of $M_{\adpa}$.
\end{assumption}

\begin{assumption}[Compact implementations]
\label{ass:compact}
Let $\tup{\vertices,\edges}$ be an MCD diagram in the study, and $\impsp\subseteq\prod_{v\in\vertices}\impsp_v$ its set of feasible joint implementations.
Then, $\forall\,v\in\vertices$, $l\in I_{\funsp_v}$ and $j\in I_{\ressp_v}$, there are order embeddings
\[
\iota_v^l\colon\tup{\{\prov_v^l(\imp)\mid\imp\in\impsp_v\},\preceq_{\funsp_v^l}}\hookrightarrow\mathbb{R}^N
\quad\text{and}\quad
\iota_v^j\colon\tup{\{\req_v^j(\imp)\mid\imp\in\impsp_v\},\preceq_{\ressp_v^j}}\hookrightarrow\mathbb{R}^N
\]
such that
\[
\Big\{\tup{\tup{\iota_v^l\big(\prov_v^l(\imp_v)\big)}_{v\in\vertices,\,l\in I_{\funsp_v}},\ \tup{\iota_v^j\big(\req_v^j(\imp_v)\big)}_{v\in\vertices,\,j\in I_{\ressp_v}}}\ \Big|\ \imp\in\impsp\Big\}
\]
is compact.
\end{assumption}

\section{Strategic design of a common system}
\label{sec:SDCS}

In this section we present the contribution of this work.
We first introduce the class of problems we called \textit{strategic design of a common system} and their formalisation.
Then, we show under which assumptions equilibria exist and we give sufficient conditions under which MCD queries are able to retrieve maximal equilibria.
Moreover, we propose an algorithm, based on the MCDP library, that retrieves a maximal equilibrium for each utility class of the maximal equilibria under these conditions.
Finally, we give a categorical foundation of SDCS problems, in which every SDCS problem is an open game with the same equilibria.

\subsection{Theoretical framework}

A problem of \textit{strategic design of a common system} (SDCS) starts from a design problem modelled as an MCDP.
Then, the players in charge of the design are split over the subsystems and put in charge of their design.
The goal is to deliver a jointly feasible system that is an equilibrium among the players' interests.
The definition of such a problem is given in the following.

\begin{definition}[Strategic design of a common system problem]
\label{def:codesign_game}
A strategic design of a common system problem consists of
\begin{itemize}
\item A set of $n$ players $\players=\{1,\ldots,n\}$.

\item $m$ DPIs $\feasibledp_i=\tup{\funsp_i,\ressp_i,\impsp_i}$, $i=1,\ldots,m$, representing the designs available to the players.
We will denote $\feasibledp\coloneqq\tup{\feasibledp_i}_{i=1}^m$.

\item A set of labels $\vertices_0$ and, for each $v\in\vertices_0$, a trivial DPI $\adpa_v=\tup{\funsp_v,\ressp_v,\impsp_v}$.

\item The multi-graph $\tup{\vertices,\edges}$ of an MCD diagram (Definition~\ref{def:codesign_graph}), with $\vertices=\{1,\ldots,m\}\sqcup\vertices_0$.
The $m$ vertices are those available for the players to be designed.

\item For finite sets $A$ of functionality components and $B$ of requirement components of the boxes $1,\ldots,m$, let ${\colF\mathbf{U}}\coloneqq\prod_{\tup{i,j}\in A}\funsp_i^j$ and ${\colR\mathbf{V}}\coloneqq\prod_{\tup{i,j}\in B}\ressp_i^j$.
The marginalisation map
\[
\marginali{{\colF\mathbf{U}},{\colR\mathbf{V}}}\colon\DP(\funsp_1,\ressp_1)\times\cdots\times\DP(\funsp_m,\ressp_m)\toinpos\DP({\colF\mathbf{U}},{\colR\mathbf{V}})
\]
maps $\diagramdp$ to the DPI of the MCD diagram obtained from $\tup{\vertices,\edges}$ as follows:
\begin{itemize}
\item the vertex $i$ carries $\diagramdp_i$, $i=1,\ldots,m$;
\item the open edges $\tup{\bullet,\tup{i,j}}$, $\tup{i,j}\in A$, and $\tup{\tup{i,j},\bullet}$, $\tup{i,j}\in B$, are added;
\item every other open edge is removed.
\end{itemize}
We denote by $\impsp(\diagramdp)$ the set of the feasible joint implementations of the vertices of $\vertices$ in this diagram.
An open edge imposes no constraint, so $\impsp(\diagramdp)$ does not depend on $A$ and $B$.

\item A filling-and-closing map $\stylemaps{\varphi}$ that takes $m$ DPIs, plugs them in the multi-graph and then closes it.
It is the marginalisation with $A=B=\emptyset$, which removes every open edge:
\[
\begin{split}
\stylemaps{\varphi}\colon\DP(\funsp_1,\ressp_1)\times\cdots\times\DP(\funsp_m,\ressp_m)&\toinpos\DP(\one,\one)\\
\diagramdp&\mapsto\marginali{\one,\one}(\diagramdp),
\end{split}
\]
so $\stylemaps{\varphi}(\diagramdp)=\top_{\DP(\one,\one)}$ if and only if $\impsp(\diagramdp)\neq\emptyset$.
For the well-posedness of the problem, we assume: 
\begin{equation}
\stylemaps{\varphi}(\feasibledp) \succeq \top_{\DP(\one,\one)}.
\label{eq:d_feasible}
\end{equation}

\item A map $\alpha\colon\players\rightarrow \powersetof{\{1,\ldots,m\}}$ that maps each player to the boxes it controls, such that 
\[
\bigcup_{k\in\players}\alpha(k) = \{1,\ldots,m\}, \quad \alpha(k) \cap \alpha(h) = \emptyset \quad \forall\,k\neq h,\,k,h\in\players, \quad \alpha(k) \neq \emptyset \quad \forall\,k\in\players.
\]
From now on, we will denote $\alpha(-k)\coloneqq\bigcup_{h\neq k}\alpha(h)$ and $\diagramdp_I\coloneqq\tup{\diagramdp_i}_{i\in I}$ for every tuple $\diagramdp$ and every $I\subseteq\{1,\ldots,m\}$.

\item For each player $k$, the poset of actions (pure strategies)
\begin{equation}
\strategiesk \coloneqq \prod_{v\in\ak}\{\DP_{\imp}(\funsp_v,\ressp_v)\mid\imp\in\impsp_v\}.
\label{eq:strategies_k}
\end{equation}
We will denote $\strategies\coloneqq\prod_{k\in\players}\strategiesk$ and $\strategies_{-k}\coloneqq\prod_{h\neq k}\strategies_h$.

\item For each player $k$, the utility index sets 
\[
U_k \subseteq \{\tup{i,j}\mid i\in\{1,\ldots,m\},\,j\in I_{\funsp_i}\},\qquad V_k \subseteq \{\tup{i,j}\mid i\in\{1,\ldots,m\},\,j\in I_{\ressp_i}\}.
\]

\item  For each player $k$, the utility posets ${\colF\mathbf{U}}_k$ whose values player $k$ wants to increase and ${\colR\mathbf{V}}_k$ whose values player $k$ wants to decrease, with 
\[
{\colF\mathbf{U}}_k \coloneqq \prod_{\tup{i,j}\in U_k} \funsp_i^j, \qquad {\colR\mathbf{V}}_k \coloneqq \prod_{\tup{i,j}\in V_k} \ressp_i^j.
\]

\item For each player $k$, the utility function $\stylemaps{J}_k$ to be maximised
\begin{equation}
\begin{aligned}
\stylemaps{J}_k \colon &\strategies \toinpos \lowersets \DPUk,\\
\principaldp \mapsto & \downitsymbol \marginalk(\principaldp)
\label{eq:utility}
\end{aligned}
\end{equation}
where $\marginalk\coloneqq\marginali{{\colF\mathbf{U}}_k,{\colR\mathbf{V}}_k}$.
Let $\stylemaps{J}_{\players}(\principaldp)\coloneqq\tup{\stylemaps{J}_1,\,\ldots,\stylemaps{J}_n}(\principaldp)$.

\item The joint marginalisation map
\[
\marginali{\players}\coloneqq\marginali{{\colF\mathbf{U}}_{\players},{\colR\mathbf{V}}_{\players}},\qquad{\colF\mathbf{U}}_{\players}\coloneqq\prod_{\tup{i,j}\in U_1\cup\cdots\cup U_n}\funsp_i^j,\qquad{\colR\mathbf{V}}_{\players}\coloneqq\prod_{\tup{i,j}\in V_1\cup\cdots\cup V_n}\ressp_i^j.
\]

\end{itemize}
\end{definition}

\begin{remark}
\label{rem:reordering}
With a slight abuse of notation, for $\principaldp\in\strategies$ we write $\stylemaps{\varphi}(\principaldp)$, $\marginali{{\colF\mathbf{U}},{\colR\mathbf{V}}}(\principaldp)$ and $\principaldp_I$, assuming that $\principaldp$ is first reordered, through $\alpha$, into $\tup{\principaldp_i}_{i=1}^m\in\DP(\funsp_1,\ressp_1)\times\cdots\times\DP(\funsp_m,\ressp_m)$.
We also read a profile $\principaldp$, with $\principaldp_i=\DP_{\imp_i}(\funsp_i,\ressp_i)$, as its tuple of values $\tup{\tup{\prov_i(\imp_i),\req_i(\imp_i)}}_{i=1}^m\in\prod_{i=1}^m(\funsp_i\times\ressp_i)$, and write $\principaldp_i^j$ for its value at the component $\tup{i,j}$.
\end{remark}

We now formulate the concepts of feasible strategy profiles, feasible responses, equilibria and maximal equilibria in the language of MCD.
We explicitly state the definition of maximal equilibria because, as shown later, they will play a central role in SDCS problems.

\begin{definition}[Feasible strategy profiles]
\label{def:feasible_profiles}
The set of feasible profiles is
\begin{equation}
\Phi \coloneqq \{\principaldp\in\strategies\,\mid\, \stylemaps{\varphi}(\principaldp) \succeq \top_{\DP(\one,\one)}\}.
\label{eq:feasible_profiles}
\end{equation}
\end{definition}
By Assumption~\ref{ass:maximal}, $\Phi\cap M_{\feasibledp}$ is finite, and every $\principaldp\in\Phi$ lies below an element of $\Phi\cap M_{\feasibledp}$, as $\stylemaps{\varphi}$ is monotone.
So, for every monotone map $g$ on $\Phi$ and every $S\subseteq\Phi$ that contains every profile of $\Phi$ above one of its elements, every $g(\principaldp)$ with $\principaldp\in S$ lies below an element of $\Max g(S)=\Max g(S\cap M_{\feasibledp})$.

\begin{definition}[Feasible responses]
\label{def:response_strategies}
Given $\principaldp_{\alpha(-k)}\in\strategies_{-k}$, the set of feasible responses of player $k$ is
\begin{equation}
\Phi(\principaldp_{\alpha(-k)}) \coloneqq \{\principaldp_{\ak}'\in\strategiesk\,\mid\, \tup{\principaldp_{\ak}',\,\principaldp_{\alpha(-k)}}\in\Phi\}.
\label{eq:feasible_responses}
\end{equation}
\end{definition}

Each player faces the following jointly constrained problem
\begin{maxi*}
{\principaldp_{\ak}\in\strategiesk}{\stylemaps{J}_k(\principaldp_{\ak},\principaldp_{\alpha(-k)})}{}{}
\addConstraint{\tup{\principaldp_{\ak},\principaldp_{\alpha(-k)}}}{\in\Phi.}
\end{maxi*}

\begin{definition}[Equilibria]
\label{def:equilibria}
A profile $\principaldp\in\Phi$ is an equilibrium if, $\forall\,k\in\players$, $\nexists\,\principaldp_{\ak}'\in\Phi(\principaldp_{\alpha(-k)})$ such that
\[
\stylemaps{J}_k(\principaldp_{\ak}', \principaldp_{\alpha(-k)}) \succ \stylemaps{J}_k(\principaldp).
\]
The set of equilibria is denoted by $\equilibria$.
\end{definition}

\begin{definition}[Pareto efficiency and maximal equilibria]
\label{def:maximal_equilibria}
For $\principaldp,\principaldp'\in\Phi$, the profile $\principaldp'$ Pareto-dominates $\principaldp$ if $\stylemaps{J}_k(\principaldp')\succeq \stylemaps{J}_k(\principaldp)$ $\forall\,k\in\players$ and $\stylemaps{J}_j(\principaldp')\succ \stylemaps{J}_j(\principaldp)$ for some $j\in\players$.
A profile in $\Phi$ is Pareto-efficient if no profile in $\Phi$ Pareto-dominates it.
An equilibrium is maximal if no equilibrium Pareto-dominates it.
The set of maximal equilibria is denoted by $\maxequilibria$.
\end{definition}

We now introduce the concepts of own-box and other-box marginalisations.
They allow us to distinguish the utilities of a player that depend on its controlled boxes from those that depend on the boxes controlled by others.
We will need this to build a potential of an SDCS problem (Proposition~\ref{prop:own_port_potential}) and to prove the existence of equilibria.

\begin{definition}[Own-box and other-box marginalisations]
\label{def:own_other_ports}
$\forall\,k\in\players$, let
\[
\begin{aligned}
U_{\ownport}&\coloneqq\{\tup{i,j}\in U_k\mid i\in\ak\}, & U_{\otherport}&\coloneqq U_k\setminus U_{\ownport},\\
V_{\ownport}&\coloneqq\{\tup{i,j}\in V_k\mid i\in\ak\}, & V_{\otherport}&\coloneqq V_k\setminus V_{\ownport},
\end{aligned}
\]
with ${\colF\mathbf{U}}_{\ownport}\coloneqq\prod_{\tup{i,j}\in U_{\ownport}}\funsp_i^j$, ${\colR\mathbf{V}}_{\ownport}\coloneqq\prod_{\tup{i,j}\in V_{\ownport}}\ressp_i^j$, and ${\colF\mathbf{U}}_{\otherport}$, ${\colR\mathbf{V}}_{\otherport}$ likewise.
So ${\colF\mathbf{U}}_k={\colF\mathbf{U}}_{\ownport}\times{\colF\mathbf{U}}_{\otherport}$ and ${\colR\mathbf{V}}_k={\colR\mathbf{V}}_{\ownport}\times{\colR\mathbf{V}}_{\otherport}$, up to the order of the factors.\\

We define the own-box marginalisation map $\stylemaps{\pi}_k$ and other-box marginalisation map $\stylemaps{\sigma}_k$ as follows: 
\[
\ownport\coloneqq\marginali{{\colF\mathbf{U}}_{\ownport},{\colR\mathbf{V}}_{\ownport}},\qquad\otherport\coloneqq\marginali{{\colF\mathbf{U}}_{\otherport},{\colR\mathbf{V}}_{\otherport}},\qquad\ownposet\coloneqq\DP({\colF\mathbf{U}}_{\ownport},{\colR\mathbf{V}}_{\ownport}),
\]
with $\ownposet$ ordered by inclusion.
On $\Phi$, we write $\stylemaps{J}_k=\tup{\ownport,\otherport}$: for $\principaldp\in\Phi$, the lower set $\downitsymbol\marginalk(\principaldp)$ and the pair $\tup{\ownport(\principaldp),\otherport(\principaldp)}$ are fixed by the values of $\principaldp$ at $U_k\cup V_k$, and they are ordered in the same way.\\

The joint own-box marginalisation is $\ownporti{\players}\coloneqq\tup{\ownporti{1},\ldots,\ownporti{n}}$, with $\ownporti{-k}\coloneqq\tup{\ownporti{h}}_{h\neq k}$ $\forall\,k\in\players$, and $\ownposeti{\players}\coloneqq\prod_{k\in\players}\ownposeti{k}$ carries the product order.
\end{definition}

To define the notion of a potential of an SDCS problem, we leverage the existing literature on potential games.
\begin{definition}[Potential of an SDCS problem, after \cite{monderer1996_potential,kukushkin1999_ordinal,facchinei2011_gpg}]
\label{def:potential}
Given a poset $\makesymbolpos{W}$, a map $\psi\colon\Phi\to\makesymbolpos{W}$ is a potential if, $\forall\,k\in\players$, $\principaldp\in\Phi$ and $\principaldp_{\ak}'\in\Phi(\principaldp_{\alpha(-k)})$,
\[
\stylemaps{J}_k(\principaldp_{\ak}', \principaldp_{\alpha(-k)}) \succ \stylemaps{J}_k(\principaldp)\Longrightarrow\psi(\principaldp_{\ak}', \principaldp_{\alpha(-k)}) \succ \psi(\principaldp).
\]
\end{definition}

We now introduce the query of the maximal utility DPs.
It is an abstraction of the search for the implementations that deliver the maximal utility as if the design were centralised.
We will bridge the gap between the query and the actual implementations in Section \ref{sec:how_to_retrieve_maximal_equilibria}.

\begin{definition}[The query of the maximal utility DPs]
\label{def:maxfunminreq}
Given an SDCS problem, the query of the maximal utility DPs is
\[
\begin{split}
\resultquery\colon\DP(\funsp_1,&\ressp_1)\times\cdots\times\DP(\funsp_m,\ressp_m)\to \powersetof{\Phi}\\
\diagramdp\mapsto& \{\principaldp\in\Phi\mid \marginali{\players}(\principaldp)\in M_{\marginali{\players}(\diagramdp)}\}.
\end{split}
\]

From now on we will denote $\resultquery(\feasibledp)$ simply as $\resultquery$.
\end{definition}

Finally, we introduce the concept of utility class, which will be useful in the upcoming arguments.
Two strategy profiles belong to the same utility class if the utility attained by each player is the same in the two.

\begin{definition}[Utility classes]
\label{def:utility_class}
The utility class of $\principaldp\in\Phi$ is defined as
\[
[\principaldp]\coloneqq\{\principaldp'\in\Phi\mid \stylemaps{J}_k(\principaldp')=\stylemaps{J}_k(\principaldp)\,\,\forall\,k\in\players\}.
\]
\end{definition}
We denote by $\Min[\principaldp]$ and $\Max[\principaldp]$ the sets of the minimal and of the maximal elements of $[\principaldp]$ in the order $\preceq$ of profiles.
By Assumption~\ref{ass:compact}, every $\principaldp\in\Phi$ lies above an element of $\Min[\principaldp]$.
Indeed, under the embeddings, $\Phi$ is compact, as the projection of the compact set of the values of the feasible joint implementations (the values of a profile lie in the domains of the embeddings), and so is $K\coloneqq[\principaldp]\cap\downitsymbol\principaldp$.
For a chain $C\subseteq K$, the closed sets $K\cap\downitsymbol\testdp$, $\testdp\in C$, have the finite intersection property, so they meet, and $C$ has a lower bound in $K$.
By Zorn's lemma, $K$ has a minimal element, which lies in $\Min[\principaldp]$.

\subsection{Existence of equilibria}

For ease of reading, the proofs of lemmas and corollaries are moved to Appendix~\ref{app:proofs}.
To prove existence of equilibria, we first state a well-known result from the literature on potential games within the MCD framework.

\begin{lemma}[Profiles at maximal values of a potential are equilibria, {\cite[Lemma~2.1]{monderer1996_potential}} and {\cite[Proposition~2.1]{voorneveld1997_infinite}}]
\label{lem:potential_maxima_equilibria}
If $\psi\colon\Phi\to\makesymbolpos{W}$ is a potential, then $\psi^{-1}\big(\Max\psi(\Phi)\big)\subseteq\equilibria$.
\end{lemma}

We now prove that the joint own-box marginalisation is a potential of the SDCS problem (Proposition \ref{prop:own_port_potential}).
This will imply that SDCS problems have equilibria under Assumption~\ref{ass:maximal} (Theorem \ref{thm:existence}).

\begin{proposition}[The joint own-box marginalisation is a potential of an SDCS problem]
\label{prop:own_port_potential}
The restriction $\ownporti{\players}|_{\Phi}\colon\Phi\toinpos\ownposeti{\players}$ is a potential.
\end{proposition}

\begin{proof}[Proof of Proposition~\ref{prop:own_port_potential}]
Let $k\in\players$, $\principaldp\in\Phi$, $\principaldp'_{\ak}\in\Phi(\principaldp_{\alpha(-k)})$, $\principaldp'\coloneqq\tup{\principaldp'_{\ak},\principaldp_{\alpha(-k)}}$, and $\stylemaps{J}_k(\principaldp')\succ \stylemaps{J}_k(\principaldp)$.
Then:
\[
\stylemaps{J}_k(\principaldp')=\tup{\ownport(\principaldp'),\otherport(\principaldp')}=\tup{\ownport(\principaldp'),\otherport(\principaldp)}\succ \stylemaps{J}_k(\principaldp)=\tup{\ownport(\principaldp),\otherport(\principaldp)}\implies\ownport(\principaldp')\succ\ownport(\principaldp)
\]
as $\otherport$ depends only on the boxes outside $\alpha(k)$, and
\[
\ownporti{-k}(\principaldp')=\ownporti{-k}(\principaldp).
\]
Therefore
\begin{align*}
\ownporti{\players}(\principaldp')&=\tup{\ownporti{1}(\principaldp'),\ldots,\ownport(\principaldp'),\ldots,\ownporti{n}(\principaldp')}=\tup{\ownporti{1}(\principaldp),\ldots,\ownport(\principaldp'),\ldots,\ownporti{n}(\principaldp)}\\
&\succ\tup{\ownporti{1}(\principaldp),\ldots,\ownport(\principaldp),\ldots,\ownporti{n}(\principaldp)}=\ownporti{\players}(\principaldp).
\end{align*}
\end{proof}

\begin{theorem}[Existence of equilibria in SDCS problems, above every feasible profile in the own-box potential]
\label{thm:existence}
$\equilibria\neq\emptyset$, and $\forall\,\principaldp\in\Phi$ there is $\principaldp^*\in\equilibria$ such that $\ownporti{\players}(\principaldp^*)\succeq\ownporti{\players}(\principaldp)$.
\end{theorem}

\begin{proof}[Proof of Theorem~\ref{thm:existence}]
By Assumption~\ref{ass:maximal},
\[
\exists\,\principaldp^*\in\Phi\colon\ownporti{\players}(\principaldp^*)\in\Max\ownporti{\players}(\Phi),\ \ownporti{\players}(\principaldp^*)\succeq\ownporti{\players}(\principaldp),
\]
which, by Proposition~\ref{prop:own_port_potential} and Lemma~\ref{lem:potential_maxima_equilibria}, implies
\[
\principaldp^*\in\equilibria.
\]
By \eqref{eq:d_feasible}, $\impsp(\feasibledp)\neq\emptyset$, and the implementations of the boxes $1,\ldots,m$ of any of its elements form a profile in $\Phi$.
Therefore $\Phi\neq\emptyset$, and $\equilibria\neq\emptyset$.
\end{proof}

The result on existence of equilibria can be strengthened.
In Proposition \ref{prop:maximal_values_attained}, we show that maximal equilibria exist.
More importantly, they attain every maximal value of the own-box potential and this happens at maximal implementations.
In Corollary \ref{cor:equilibria_maximal_implementations}, we show that for every feasible profile there is an equilibrium at a maximal implementation whose own-box potential is at least as large.

\begin{proposition}[Every maximal value of the own-box potential is attained by a Pareto-efficient maximal equilibrium at maximal implementations]
\label{prop:maximal_values_attained}
$\forall\,w\in\Max\ownporti{\players}(\Phi)$ $\exists\,\principaldp^*\in\maxequilibria\cap M_{\feasibledp}$ such that $\principaldp^*$ is Pareto-efficient and $\ownporti{\players}(\principaldp^*)=w$.
\end{proposition}

\begin{proof}[Proof of Proposition~\ref{prop:maximal_values_attained}]
Let $\principaldp\in\Phi$ such that $\ownporti{\players}(\principaldp)=w$.
By Assumption~\ref{ass:maximal}, $\exists\,\principaldp'\in\Phi$ such that $\stylemaps{J}_{\players}(\principaldp)\preceq \stylemaps{J}_{\players}(\principaldp')\in\Max \stylemaps{J}_{\players}(\Phi)$, and, as $\stylemaps{J}_k=\tup{\ownport,\otherport}$ $\forall\,k\in\players$, $w=\ownporti{\players}(\principaldp)\preceq\ownporti{\players}(\principaldp')$.
By Assumption~\ref{ass:maximal}, $\exists\,\principaldp^*\in M_{\feasibledp}$ such that $\principaldp'\preceq\principaldp^*$.
Then:
\begin{itemize}
\item $\principaldp^*\in\Phi$ by monotonicity of $\stylemaps{\varphi}$,
\item $\stylemaps{J}_{\players}(\principaldp')\preceq \stylemaps{J}_{\players}(\principaldp^*)$ by monotonicity of $\stylemaps{J}_{\players}$, so $\stylemaps{J}_{\players}(\principaldp^*)=\stylemaps{J}_{\players}(\principaldp')\in\Max \stylemaps{J}_{\players}(\Phi)$ and $\principaldp^*$ is Pareto-efficient,
\item $w\preceq\ownporti{\players}(\principaldp')\preceq\ownporti{\players}(\principaldp^*)$ by monotonicity of $\ownporti{\players}$, so $\ownporti{\players}(\principaldp^*)=w$, as $w\in\Max\ownporti{\players}(\Phi)$.
\end{itemize}
Therefore, by Proposition~\ref{prop:own_port_potential} and Lemma~\ref{lem:potential_maxima_equilibria}, $\principaldp^*\in\equilibria$, and $\principaldp^*\in\equilibria^{\max}\cap M_{\feasibledp}$, since no profile of $\Phi$ Pareto-dominates it.
\end{proof}

\begin{corollary}[Equilibria at maximal implementations, above every feasible profile in the own-box potential]
\label{cor:equilibria_maximal_implementations}
$\forall\,\principaldp\in\Phi\,\,\exists\,\principaldp^*\in\equilibria\cap M_{\feasibledp}$ such that $\ownporti{\players}(\principaldp^*)\succeq\ownporti{\players}(\principaldp)$.
\end{corollary}

These results show that every maximal value of the own-box potential is attained by a maximal equilibrium at maximal implementations.
However, a maximal equilibrium need not lie at maximal implementations, nor have the same utilities as an equilibrium that does.
Theorem \ref{thm:maxfunminreq} links the search for maximal equilibria to the centralised query $\resultquery$.

\begin{theorem}[$\resultquery$ contains maximal equilibria]
\label{thm:maxfunminreq}
The following hold.
\begin{itemize}
\item[(i)] $\resultquery=\{\principaldp\in\Phi\mid\principaldp\text{ is Pareto-efficient}\}$;
\item[(ii)] $\inequalitycondition$, and $\forall\,w\in\Max\ownporti{\players}(\Phi)$ there is $\principaldp^*\in\resultquery\cap\equilibria\cap M_{\feasibledp}$ such that $\ownporti{\players}(\principaldp^*)=w$;
\item[(iii)] $\resultquery\cap\maxequilibria\neq\emptyset$.
\end{itemize}
\end{theorem}

\begin{proof}[Proof of Theorem~\ref{thm:maxfunminreq}]\hfill\\
(i) Since $\stylemaps{J}_{\players}$ and $\marginali{\players}$ induce the same preorder on $\Phi$, $\forall\,\principaldp\in\Phi$,
\[
\principaldp\in\resultquery\iff\marginali{\players}(\principaldp)\in M_{\marginali{\players}(\feasibledp)}=\Max\marginali{\players}(\Phi)\iff\principaldp\text{ is Pareto-efficient}.
\]
The equality holds because $\marginali{\players}(\Phi)=\{\DP_{\imp}({\colF\mathbf{U}}_{\players},{\colR\mathbf{V}}_{\players})\mid\imp\in\impsp(\feasibledp)\}$: the implementations of the boxes $1,\ldots,m$ of any $\imp\in\impsp(\feasibledp)$ form a profile $\principaldp'\in\Phi$ with $\marginali{\players}(\principaldp')=\DP_{\imp}({\colF\mathbf{U}}_{\players},{\colR\mathbf{V}}_{\players})$, and every $\principaldp'\in\Phi$ arises so.

\bigskip
\noindent(ii) By (i), no profile of $\Phi$ Pareto-dominates a profile of $\resultquery\cap\equilibria$, so $\resultquery\cap\equilibria\subseteq\equilibria^{\max}$.
By Proposition~\ref{prop:maximal_values_attained}, there is a Pareto-efficient $\principaldp^*\in\equilibria^{\max}\cap M_{\feasibledp}$ with $\ownporti{\players}(\principaldp^*)=w$ and $\principaldp^*\in\resultquery$ by (i).

\bigskip
\noindent(iii) By Theorem~\ref{thm:existence}, $\emptyset\neq\equilibria\subseteq\Phi$, so, by Assumption~\ref{ass:maximal}, $\Max\ownporti{\players}(\Phi)\neq\emptyset$.
Therefore, by (ii),
\[
\emptyset\neq\resultquery\cap\equilibria\subseteq\resultquery\cap\equilibria^{\max}.
\]
\end{proof}

Informally, in Theorem \ref{thm:maxfunminreq}, we state that the tools from MCD theory can be used to retrieve some of the maximal equilibria of the SDCS problem.
Moreover, at least one can always be found.
Despite the wide class of cases that SDCS covers, the result applies under the very mild Assumption~\ref{ass:maximal}, which always holds in real problems.
In the next subsection we will look for sufficient conditions under which we have $\equalitycondition$.
This will allow us to solve SDCS problems leveraging the existing MCDP libraries.

\subsection{Sufficient conditions for \texorpdfstring{$\equalitycondition$}{𝒬 ∩ ℰ = ℰ\textasciicircum max} to hold}

We are interested in sufficient conditions that can be assessed from properties of the MCD diagram and players' utilities.
In this way, they can be certified ``by eye'' when approaching the SDCS problem.
In this section we will present two of them.

\subsubsection{The weak compatibility condition}
The first sufficient condition has a simple behavioural interpretation.
It can be interpreted as ``what each player prefers is not in contrast with what the others care about or does not constrain others' choices.''
This simplicity comes at the price of limited applicability.
Indeed, none of the case studies in Section \ref{sec:case_studies} satisfies it.

The statement of such a condition passes through the definition of three preorders on the feasible profiles $\Phi$.
The ``own-utility preorder'' will represent the players' preferences.
The ``externality preorder'' will represent the players' interests alignment.
The ``compatibility preorder'' will represent the players' mutual constraining.

\begin{definition}[Own-utility preorder]
\label{def:own_utility_preorder}
$\forall\,k\in\players$, on $\Phi$, let $\lesssim_{\stylemaps{\pi}_k}$ be the preorder pulled back from $\ownposet$ along $\ownport$, and let $<_{\stylemaps{\pi}_k}$ be its strict part:
\[
\principaldp\lesssim_{\stylemaps{\pi}_k}\principaldp'\;:\Longleftrightarrow\;\ownport(\principaldp)\preceq\ownport(\principaldp'),\qquad
\principaldp<_{\stylemaps{\pi}_k}\principaldp'\;:\Longleftrightarrow\;\ownport(\principaldp)\prec\ownport(\principaldp').
\]
\end{definition}

\begin{definition}[Externality preorder]
\label{def:externality_preorder}
$\forall\,k\in\players$, let
\[
U_{\extport}\coloneqq\bigcup_{l\neq k}\{\tup{i,j}\in U_l\mid i\in\ak\},\qquad V_{\extport}\coloneqq\bigcup_{l\neq k}\{\tup{i,j}\in V_l\mid i\in\ak\},
\]
with ${\colF\mathbf{U}}_{\extport}\coloneqq\prod_{\tup{i,j}\in U_{\extport}}\funsp_i^j$ and ${\colR\mathbf{V}}_{\extport}\coloneqq\prod_{\tup{i,j}\in V_{\extport}}\ressp_i^j$, and let $\extport\coloneqq\marginali{{\colF\mathbf{U}}_{\extport},{\colR\mathbf{V}}_{\extport}}$.

On $\Phi$, let $\lesssim_{\stylemaps{\tau}_k}$ be the preorder pulled back along $\extport$ from $\DP({\colF\mathbf{U}}_{\extport},{\colR\mathbf{V}}_{\extport})$, ordered by inclusion:
\[
\principaldp\lesssim_{\stylemaps{\tau}_k}\principaldp'\;:\Longleftrightarrow\;\extport(\principaldp)\preceq\extport(\principaldp').
\]
\end{definition}

\begin{remark}
\label{rem:externality}
$\forall\,k\in\players$, every $\stylecomp{p}\in U_{\extport}\cup V_{\extport}$ is called an externality component of player $k$.
\end{remark}

\begin{definition}[Compatibility preorder]
\label{def:compatibility_preorder}
$\forall\,k\in\players$ and $\principaldp_{\ak}\in\strategiesk$, let $C_k(\principaldp_{\ak})\coloneqq\{\principaldp_{\alpha(-k)}'\in\strategies_{-k}\mid\tup{\principaldp_{\ak},\,\principaldp_{\alpha(-k)}'}\in\Phi\}$.
On $\Phi$, let $\lesssim_{C_k}$ be the preorder pulled back from $(\powersetof{\strategies_{-k}},\subseteq)$ along $\principaldp\mapsto C_k(\principaldp_{\ak})$:
\[
\principaldp\lesssim_{C_k}\principaldp'\;:\Longleftrightarrow\;C_k(\principaldp_{\ak})\subseteq C_k(\principaldp_{\ak}').
\]
\end{definition}

The first sufficient condition we present is called ``weak compatibility''.

\begin{definition}[Weak compatibility condition]
\label{def:weak_compatibility}  
An SDCS problem satisfies the weak compatibility condition \wcompatibility if $\forall\,k\in\players$
\[
{<_{\stylemaps{\pi}_k}}\cap(\Phi\cap M_{\feasibledp})^2\subseteq{\lesssim_{C_k}}\cup{\lesssim_{\stylemaps{\tau}_k}}
\]
\end{definition}

We now prove that, under \wcompatibility, the query $\resultquery$ contains all the profiles that are maximal equilibria.
We state it in Proposition \ref{prop:weak_compatibility_maximal}, and we achieve it through three lemmas and one proposition.
Notice that we will prove a stronger result than $\equalitycondition$.
Under \wcompatibility, any feasible profile that attains the utilities of a maximal equilibrium is a maximal equilibrium.

\begin{lemma}[Under \wcompatibility, an improving deviation from a profile above an equilibrium leads to a profile still above it, with a higher own-box potential]
\label{lem:weak_compatibility_step}
If the SDCS problem satisfies \wcompatibility, then, $\forall\,\principaldp\in\equilibria$ and $\hat{\principaldp}\in M_{\feasibledp}$ with $\principaldp\preceq\hat{\principaldp}$, the set
\[
B(\principaldp,\hat{\principaldp})\coloneqq\{\testdp\in\Phi\cap M_{\feasibledp}\mid \stylemaps{J}_{\players}(\testdp)\succeq \stylemaps{J}_{\players}(\principaldp),\ \ownporti{\players}(\testdp)\succeq\ownporti{\players}(\hat{\principaldp})\}
\]
satisfies: $\forall\,\testdp\in B(\principaldp,\hat{\principaldp})\setminus\equilibria$ $\exists\,\testdp''\in B(\principaldp,\hat{\principaldp})$ such that $\ownporti{\players}(\testdp'')\succ\ownporti{\players}(\testdp)$.
\end{lemma}

\begin{lemma}[Under \wcompatibility, the profiles of $B(\principaldp,\hat{\principaldp})$ are equilibria with the utilities of the maximal equilibrium]
\label{lem:weak_compatibility_class}
If the SDCS problem satisfies \wcompatibility, then, $\forall\,\principaldp\in\maxequilibria$ and $\hat{\principaldp}\in M_{\feasibledp}$ with $\principaldp\preceq\hat{\principaldp}$, every $\testdp\in B(\principaldp,\hat{\principaldp})$ (Lemma~\ref{lem:weak_compatibility_step}) is an equilibrium with $\stylemaps{J}_{\players}(\testdp)=\stylemaps{J}_{\players}(\principaldp)$.
\end{lemma}

\begin{lemma}[Lowering a profile without changing the utilities keeps it an equilibrium]
\label{lem:lowering_equilibria}
$\forall\,\principaldp\in\equilibria$ and every $\principaldp'\in\Phi$ with $\principaldp'\preceq\principaldp$ and $\stylemaps{J}_k(\principaldp')=\stylemaps{J}_k(\principaldp)$ $\forall\,k\in\players$: $\principaldp'\in\equilibria$.
\end{lemma}

\begin{proposition}[Under \wcompatibility, the maximal equilibria are closed upward in the Pareto order]
\label{prop:weak_compatibility_upward}
If the SDCS problem satisfies \wcompatibility, then, $\forall\,\principaldp\in\maxequilibria$ and every $\principaldp'\in\Phi$ with $\stylemaps{J}_k(\principaldp')\succeq \stylemaps{J}_k(\principaldp)$ $\forall\,k\in\players$: $\principaldp'\in\maxequilibria$ and $\stylemaps{J}_k(\principaldp')=\stylemaps{J}_k(\principaldp)$ $\forall\,k\in\players$.
\end{proposition}

\begin{proof}[Proof of Proposition~\ref{prop:weak_compatibility_upward}]
By Assumption~\ref{ass:maximal}, $\exists\,\hat{\principaldp},\principaldp''\in M_{\feasibledp}$ such that $\principaldp\preceq\hat{\principaldp}$ and $\principaldp'\preceq\principaldp''$.
Then:
\begin{itemize}
\item $\hat{\principaldp},\principaldp''\in\Phi$, by monotonicity of $\stylemaps{\varphi}$;
\item $\stylemaps{J}_{\players}(\principaldp)\preceq \stylemaps{J}_{\players}(\hat{\principaldp})$ and $\stylemaps{J}_{\players}(\principaldp)\preceq \stylemaps{J}_{\players}(\principaldp')\preceq \stylemaps{J}_{\players}(\principaldp'')$, by monotonicity of $\stylemaps{J}_{\players}$.
\end{itemize}
So $\hat{\principaldp}\in B(\principaldp,\hat{\principaldp})$ (Lemma~\ref{lem:weak_compatibility_step}).
By Lemma~\ref{lem:weak_compatibility_class} for $\hat{\principaldp}$, $\ownporti{\players}(\hat{\principaldp})=\ownporti{\players}(\principaldp)\preceq\ownporti{\players}(\principaldp')\preceq\ownporti{\players}(\principaldp'')$, so $\principaldp''\in B(\principaldp,\hat{\principaldp})$.
By Lemma~\ref{lem:weak_compatibility_class} for $\principaldp''$, $\principaldp''\in\equilibria$ and
\[
\stylemaps{J}_{\players}(\principaldp)\preceq \stylemaps{J}_{\players}(\principaldp')\preceq \stylemaps{J}_{\players}(\principaldp'')=\stylemaps{J}_{\players}(\principaldp)\implies \stylemaps{J}_{\players}(\principaldp')=\stylemaps{J}_{\players}(\principaldp).
\]
Therefore, by Lemma~\ref{lem:lowering_equilibria}, as $\principaldp'\preceq\principaldp''$, $\principaldp'\in\equilibria$, and $\principaldp'\in\equilibria^{\max}$, since an equilibrium that Pareto-dominates $\principaldp'$ would Pareto-dominate $\principaldp$.
\end{proof}

\begin{proposition}[Under \wcompatibility, the maximal equilibria are exactly the equilibria returned by the centralised query, and exactly the returned profiles that attain their utilities]
\label{prop:weak_compatibility_maximal}
If the SDCS problem satisfies \wcompatibility, then
\[
\maxequilibria=\resultquery\cap\equilibria=\resultquery\cap\marginali{\players}^{-1}\big(\marginali{\players}(\maxequilibria)\big).
\]
\end{proposition}

\begin{proof}[Proof of Proposition~\ref{prop:weak_compatibility_maximal}]
Let $\principaldp\in\equilibria^{\max}$.
By Proposition~\ref{prop:weak_compatibility_upward}, $\forall\,\principaldp'\in\Phi$,
\[
\stylemaps{J}_{\players}(\principaldp')\succeq \stylemaps{J}_{\players}(\principaldp)\implies \stylemaps{J}_{\players}(\principaldp')=\stylemaps{J}_{\players}(\principaldp),
\]
so no profile of $\Phi$ Pareto-dominates $\principaldp$.
Then, by Theorem~\ref{thm:maxfunminreq} (i) and (ii),
\[
\equilibria^{\max}\subseteq\resultquery\cap\equilibria\subseteq\equilibria^{\max}.
\]
Hence $\equilibria^{\max}=\resultquery\cap\equilibria\subseteq\resultquery\cap\marginali{\players}^{-1}\big(\marginali{\players}(\equilibria^{\max})\big)$.
Conversely, for $\principaldp\in\resultquery\cap\marginali{\players}^{-1}\big(\marginali{\players}(\equilibria^{\max})\big)$, since $\stylemaps{J}_{\players}$ and $\marginali{\players}$ induce the same preorder on $\Phi$,
\[
\exists\,\principaldp^*\in\equilibria^{\max}\colon\marginali{\players}(\principaldp)=\marginali{\players}(\principaldp^*)\implies \stylemaps{J}_{\players}(\principaldp)=\stylemaps{J}_{\players}(\principaldp^*)\implies\principaldp\in\equilibria^{\max},
\]
by Proposition~\ref{prop:weak_compatibility_upward}.
\end{proof}

\begin{corollary}[Every maximal equilibrium lies above a maximal equilibrium that is minimal among the profiles with the same utilities]
\label{cor:minimal_maximal_equilibria}
$\forall\,\principaldp\in\maxequilibria$ there is
\[
\principaldp_*\in\maxequilibria\cap\Min[\principaldp]
\]
such that $\principaldp_*\preceq\principaldp$.
\end{corollary}

\subsubsection{The pinning-and-filling condition }
The second sufficient condition for $\equalitycondition$ to hold explicitly takes into consideration how players' boxes are interconnected.
This is a feature missing in the previous condition, limiting its applicability.
To state it, we need to formally model the connection between players' boxes.
We therefore introduce the notion of link and we characterise when a link is violated.

\begin{definition}[Links]
\label{def:links}
Given $\styleedge{\varepsilon}=\tup{\tup{v,j},\tup{v',l}}\in\edges$, let $\partial\styleedge{\varepsilon}\coloneqq\{v,v'\}$ be its vertices; for an open edge $\styleedge{\varepsilon}=\tup{\bullet,\tup{v,l}}$ or $\styleedge{\varepsilon}=\tup{\tup{v,j},\bullet}$, let $\partial\styleedge{\varepsilon}\coloneqq\{v\}$.
Let $\sim$ be the smallest equivalence relation on $\vertices_0$ such that 
\[
v\sim v' \ \text{if}\ \exists\,\styleedge{\varepsilon}\in\edges \text{ s.t. } \partial\styleedge{\varepsilon}=\{v,v'\}.
\] 
Its classes are the maximal sets of trivial boxes connected by edges.
Then, a link of player $k$ is a pair $\stylelink{\ell}_k = \tup{T,\Lambda}$, with $T\subseteq\vertices_0$ and $\Lambda\subseteq\edges$, such that either
\begin{itemize}
\item $T=\emptyset$ and $\Lambda=\{\styleedge{\varepsilon}\}$, with $\partial\styleedge{\varepsilon}\cap\ak\neq\emptyset$ and $\partial\styleedge{\varepsilon}\cap\alpha(-k)\neq\emptyset$; or
\item $T\in\vertices_0/{\sim}$ and $\Lambda=\{\styleedge{\varepsilon}\in\edges\mid\partial\styleedge{\varepsilon}\cap T\neq\emptyset\}$, and $\exists\,\styleedge{\varepsilon},\styleedge{\varepsilon}'\in\Lambda$ such that $\partial\styleedge{\varepsilon}\cap\ak\neq\emptyset$ and $\partial\styleedge{\varepsilon}'\cap\alpha(-k)\neq\emptyset$.
\end{itemize}
\end{definition}

\begin{definition}[Violated links]
\label{def:violated_links}
A tuple $\tup{\tup{\funel_i,\resel_i}}_{i=1}^m\in\prod_{i=1}^m(\funsp_i\times\ressp_i)$ violates a link $\stylelink{\ell}=\tup{T,\Lambda}$ if $\nexists\,\tup{\tup{\funel_v,\resel_v}}_{v\in T}\in\prod_{v\in T}(\funsp_v\times\ressp_v)$ that satisfies the conditions at $T$ and $\Lambda$:
\[
\adpa_v(\tup{\funelop_v,\resel_v})=\top_{\Bool}\ \ \forall\,v\in T,\qquad\resel_v^j\preceq\funel_{v'}^l\ \ \forall\,\tup{\tup{v,j},\tup{v',l}}\in\Lambda.
\]
For $T=\emptyset$ and $\Lambda=\{\tup{\tup{v,j},\tup{v',l}}\}$, the condition becomes $\resel_v^j\not\preceq\funel_{v'}^l$.
\end{definition}


We now introduce three more notions needed to present the condition.
One is a preorder induced on the profiles by the values attained at a component.
The second one formalises when no deviations from a profile can decrease it in such an order.
Finally, the third one is a property of the SDCS that guarantees the joint feasibility constraint is met tightly at links where utilities exist.

\begin{definition}[Component preorder]
Let $\stylecomp{p}=\tup{i,j}$ for some $i\in\{1,\ldots,m\}$ and $j\in I_{\funsp_i}\cup I_{\ressp_i}$.
Then,
\[
\principaldp \lesssim_{\stylecomp{p}} \principaldp' \iff \principaldp_i^j \preceq \principaldp_i'^j,
\]
in the order of $\funsp_i^j$ or $\ressp_i^{j\,\op}$ depending on whether $j\in I_{\funsp_i}$ or $j\in I_{\ressp_i}$.
We write $\principaldp=_{\stylecomp{p}}\principaldp'$ if $\principaldp\lesssim_{\stylecomp{p}}\principaldp'$ and $\principaldp'\lesssim_{\stylecomp{p}}\principaldp$.
\end{definition}

\begin{definition}[Pinned components]
\label{def:pinned}
Let $k\in\players$, $\principaldp\in\Phi$, and $\stylecomp{p}\in U_{\extport}\cup V_{\extport}$.
The component $\stylecomp{p}$ is pinned at $\principaldp$ if $\principaldp\lesssim_{\stylecomp{p}}\principaldp'$ $\forall\,\principaldp'\in\Phi$ with $\principaldp'_{\alpha(-k)}=\principaldp_{\alpha(-k)}$.
\end{definition}

\begin{definition}[Fillers]
\label{def:filler}
Let $\stylelink{\ell}=\tup{T,\Lambda}$ be a link, 
\[
\bar\Lambda\coloneqq\{\tup{i,j}\in\bigcup_{\tup{\stylecomp{c},\stylecomp{c'}}\in\Lambda}\{\stylecomp{c},\stylecomp{c'}\}\mid i\in\{1,\ldots,m\}\},
\]
and $\stylecomp{q}\in\bar\Lambda\setminus\bigcup_{k\in\players}(U_k\cup V_k)$.
The component $\stylecomp{q}$ is a filler of $\stylelink{\ell}$ if $\forall\,\principaldp\in\Phi$ $\exists\,\principaldp'\in\Phi$
\begin{itemize}
  \item $\principaldp'\lesssim_{\stylecomp{q}}\principaldp$,
  \item $\principaldp'=_{\stylecomp{z}}\principaldp$ $\forall\,\stylecomp{z}\neq \stylecomp{q}$, 
  \item $\forall\,\stylecomp{p}\in\bar\Lambda\cap\bigcup_{k\in\players}(U_{\extport}\cup V_{\extport})$, $\nexists\,\principaldp''\in\prod_{i=1}^m(\funsp_i\times\ressp_i)$ satisfying $\stylelink{\ell}$ such that
  \begin{itemize}
    \item $\principaldp''=_{\stylecomp{z}}\principaldp'$ $\forall\,\stylecomp{z}\neq \stylecomp{p}$,
    \item $\principaldp'\not\lesssim_{\stylecomp{p}} \principaldp''$.
  \end{itemize}
\end{itemize}  
\end{definition}

The following is the \textit{pinning-and-filling} condition (PF).

\begin{definition}[Condition (PF)]
\label{def:PF}
For a link $\stylelink{\ell}=\tup{T,\Lambda}$, let $\bar\Lambda$ be as in Definition~\ref{def:filler}.
The SDCS problem satisfies \pfcompatibility if, $\forall\,k\in\players$ and $\stylecomp{p}\in(U_{\extport}\cup V_{\extport})\setminus(U_{\ownport}\cup V_{\ownport})$, $\stylecomp{p}$ satisfies:

\[
\exists\,\stylelink{\ell}_k \text{ with a filler such that } \{\tup{i,j}\in\bar\Lambda\mid i\in\ak\}=\{\stylecomp{p}\}
\]
\end{definition}

In Proposition \ref{prop:PF}, we show that the $\equalitycondition$ holds under \pfcompatibility.
The result is even stronger, as we can show that for every profile in the query $\resultquery$, there exists an equilibrium with an equivalent utility.
To prove such a result, we pass through three lemmas.

\begin{lemma}[A profile of maximal own-box potential above a profile, at which the externality components outside the own-box marginalisations are pinned, is an equilibrium]
\label{lem:PF_pinned_equilibrium}
$\forall\,\principaldp\in\Phi$, with $A\coloneqq\{\testdp\in\Phi\mid \stylemaps{J}_{\players}(\testdp)\succeq \stylemaps{J}_{\players}(\principaldp)\}$, every $\testdp\in A$ with $\ownporti{\players}(\testdp)\in\Max\ownporti{\players}(A)$, at which every externality component of every $k\in\players$ that is not a component of $\ownport$ is pinned, is an equilibrium.
\end{lemma}

\begin{lemma}[Below every feasible profile, its utility class has a profile at which the externality components of \pfcompatibility are pinned]
\label{lem:PF_pinning}
$\forall\,\testdp\in\Phi$ $\exists\,\hat\testdp\in[\testdp]$ with $\hat\testdp\preceq\testdp$ such that, $\forall\,k\in\players$, every $\stylecomp{p}\in U_{\extport}\cup V_{\extport}$ that satisfies \pfcompatibility is pinned at $\hat\testdp$.
\end{lemma}

\begin{lemma}[Under \pfcompatibility, the class of a profile of maximal own-box potential above a feasible profile has an equilibrium below that profile, and its minimal profiles are equilibria]
\label{lem:PF_equilibrium}
If the SDCS problem satisfies \pfcompatibility, then, $\forall\,\principaldp\in\Phi$, with $A\coloneqq\{\testdp\in\Phi\mid \stylemaps{J}_{\players}(\testdp)\succeq \stylemaps{J}_{\players}(\principaldp)\}$, and every $\testdp\in A$ with $\ownporti{\players}(\testdp)\in\Max\ownporti{\players}(A)$:
\begin{itemize}
\item[(i)] $\exists\,\hat\testdp\in[\testdp]\cap\equilibria$ with $\hat\testdp\preceq\testdp$;
\item[(ii)] $\Min[\testdp]\subseteq\equilibria$.
\end{itemize}
\end{lemma}

\begin{proposition}[Under \pfcompatibility, the maximal equilibria are Pareto-efficient, and an equilibrium attains every utility value of the query]
\label{prop:PF}
If the SDCS problem satisfies \pfcompatibility, then the following hold.
\begin{itemize}
\item[(i)] $\maxequilibria=\resultquery\cap\equilibria$;
\item[(ii)] $\forall\,\principaldp\in\resultquery$ $[\principaldp]\cap\equilibria\neq\emptyset$.
\end{itemize}
\end{proposition}

\begin{proof}[Proof of Proposition~\ref{prop:PF}]\hfill\\
(i) By Theorem~\ref{thm:maxfunminreq} (ii), $\resultquery\cap\equilibria\subseteq\equilibria^{\max}$.
Conversely, let $\principaldp\in\equilibria^{\max}$ and suppose that some $\principaldp'\in\Phi$ Pareto-dominates $\principaldp$.
Let $A\coloneqq\{\testdp\in\Phi\mid \stylemaps{J}_{\players}(\testdp)\succeq \stylemaps{J}_{\players}(\principaldp')\}$.
By Assumption~\ref{ass:maximal}, let $\testdp\in A$ with $\ownporti{\players}(\testdp)\in\Max\ownporti{\players}(A)$.
By Lemma~\ref{lem:PF_equilibrium} (i) at $\principaldp'$, let $\hat\testdp\in[\testdp]\cap\equilibria$.
Then $\stylemaps{J}_{\players}(\hat\testdp)=\stylemaps{J}_{\players}(\testdp)\succeq \stylemaps{J}_{\players}(\principaldp')$, so $\hat\testdp\in\equilibria$ Pareto-dominates $\principaldp$, against $\principaldp\in\equilibria^{\max}$.
Therefore no profile of $\Phi$ Pareto-dominates $\principaldp$, and $\principaldp\in\resultquery\cap\equilibria$ by Theorem~\ref{thm:maxfunminreq} (i).

\bigskip
\noindent(ii) Let $A\coloneqq\{\testdp\in\Phi\mid \stylemaps{J}_{\players}(\testdp)\succeq \stylemaps{J}_{\players}(\principaldp)\}$.
By Assumption~\ref{ass:maximal}, let $\testdp\in A$ with $\ownporti{\players}(\testdp)\in\Max\ownporti{\players}(A)$.
By Lemma~\ref{lem:PF_equilibrium} (i), let $\hat\testdp\in[\testdp]\cap\equilibria$.
As $\stylemaps{J}_{\players}(\hat\testdp)=\stylemaps{J}_{\players}(\testdp)\succeq \stylemaps{J}_{\players}(\principaldp)$ and $\principaldp$ is Pareto-efficient (Theorem~\ref{thm:maxfunminreq} (i)), $\stylemaps{J}_{\players}(\hat\testdp)=\stylemaps{J}_{\players}(\principaldp)$.
Therefore $\hat\testdp\in[\principaldp]\cap\equilibria$.
\end{proof}

\subsection{How to retrieve maximal equilibria numerically}
\label{sec:how_to_retrieve_maximal_equilibria}

The set $\maxequilibria$ is arbitrarily large in general.
We cannot expect to obtain it in its entirety in real applications.
A reasonable approximation is a set $\approximatedresultquery$ that contains one minimal profile for each utility class of $\resultquery$.
Under \wcompatibility{} or \pfcompatibility{}, such a set contains an equilibrium for each utility class of $\maxequilibria$ (Theorem~\ref{thm:approximated_query}).
We now show how to obtain such a set by leveraging the MCDP library, up to the user-defined numerical resolution.
The choice of the resolution for a game is outside the scope of this work.
We start by defining the set of interest $\approximatedresultquery$.

\begin{definition}[Approximated query of the maximal utility DPs]
\label{def:approximated_queries}
Given an SDCS problem, the approximated query of the maximal utility DPs is any
\[
\approximatedresultquery\colon\DP(\funsp_1,\ressp_1)\times\cdots\times\DP(\funsp_m,\ressp_m)\to \powersetof{\Phi}
\]
such that, $\forall\,\diagramdp$ and $\forall\,\principaldp\in\resultquery(\diagramdp)$,
\[
\approximatedresultquery(\diagramdp)\subseteq\bigcup_{\principaldp'\in\resultquery(\diagramdp)}\Min[\principaldp'],\qquad|\approximatedresultquery(\diagramdp)\cap[\principaldp]|=1.
\]
From now on we will denote $\approximatedresultquery(\feasibledp)$ simply as $\approximatedresultquery$.
\end{definition}

We now show that $\approximatedresultquery$ is a non-forgetful approximation of $\resultquery$.

\begin{theorem}[$\approximatedresultquery$ contains maximal equilibria, one for each utility class of $\maxequilibria$ under \wcompatibility{} or \pfcompatibility]
\label{thm:approximated_query}
The following three facts hold:
\begin{itemize}
\item[(i)] $\approximatedresultquery\cap\equilibria\subseteq\maxequilibria$;
\item[(ii)] $\forall\,w\in\Max\ownporti{\players}(\Phi)$ $\exists\,\principaldp^*\in\approximatedresultquery\cap\equilibria$ such that $\ownporti{\players}(\principaldp^*)=w$;
\item[(iii)] if \wcompatibility{} or \pfcompatibility{} hold, then $\forall\,\principaldp\in\maxequilibria$ $\exists\,\principaldp'\in\approximatedresultquery\cap\equilibria$ such that $\stylemaps{J}_{\players}(\principaldp) = \stylemaps{J}_{\players}(\principaldp')$.
\end{itemize}
\end{theorem}

\begin{proof}[Proof of Theorem~\ref{thm:approximated_query}]\hfill\\
(i) $\Min[\principaldp]\subseteq[\principaldp]\subseteq\resultquery$ $\forall\,\principaldp\in\resultquery$, by Theorem~\ref{thm:maxfunminreq} (i), so $\approximatedresultquery\subseteq\resultquery$.
Therefore $\approximatedresultquery\cap\equilibria\subseteq\resultquery\cap\equilibria\subseteq\maxequilibria$, by Theorem~\ref{thm:maxfunminreq} (ii).

\bigskip
\noindent(ii) Let $\principaldp\in\resultquery\cap\equilibria$ with $\ownporti{\players}(\principaldp)=w$ (Theorem~\ref{thm:maxfunminreq} (ii)), and let $\principaldp^*\in\approximatedresultquery\cap[\principaldp]$.
As $\stylemaps{J}_k=\tup{\ownport,\otherport}$ $\forall\,k\in\players$, $\ownporti{\players}(\principaldp^*)=\ownporti{\players}(\principaldp)=w$, so
\[
\principaldp^*\in\ownporti{\players}|_{\Phi}^{-1}\big(\Max\ownporti{\players}(\Phi)\big)\subseteq\equilibria,
\]
by Proposition~\ref{prop:own_port_potential} and Lemma~\ref{lem:potential_maxima_equilibria}.

\bigskip
\noindent(iii) Let $\principaldp\in\maxequilibria$.
Then $\principaldp\in\resultquery$, by Proposition~\ref{prop:weak_compatibility_maximal} under \wcompatibility{} and by Proposition~\ref{prop:PF} (i) under \pfcompatibility{}.
Let $\principaldp'\in\approximatedresultquery\cap[\principaldp]$.
Then $\principaldp'\in\Min[\principaldp'']$ for some $\principaldp''\in\resultquery$, and $[\principaldp'']=[\principaldp]$, so $\principaldp'\in\Min[\principaldp]$ and $\stylemaps{J}_{\players}(\principaldp')=\stylemaps{J}_{\players}(\principaldp)$, so $\marginali{\players}(\principaldp')=\marginali{\players}(\principaldp)$.
\begin{itemize}
\item Under \wcompatibility{}, $\principaldp'\in\resultquery\cap\marginali{\players}^{-1}\big(\marginali{\players}(\maxequilibria)\big)=\maxequilibria$, by Proposition~\ref{prop:weak_compatibility_maximal}.
\item Under \pfcompatibility{}, $\{\testdp\in\Phi\mid\stylemaps{J}_{\players}(\testdp)\succeq\stylemaps{J}_{\players}(\principaldp)\}=[\principaldp]$, by Theorem~\ref{thm:maxfunminreq} (i), and $\ownporti{\players}$ is constant on $[\principaldp]$; so $\principaldp'\in\Min[\principaldp]\subseteq\equilibria$, by Lemma~\ref{lem:PF_equilibrium} (ii).
\end{itemize}
Therefore $\principaldp'\in\approximatedresultquery\cap\equilibria$ and $\stylemaps{J}_{\players}(\principaldp')=\stylemaps{J}_{\players}(\principaldp)$.
\end{proof}

Notice that (iii) would not hold if Definition~\ref{def:approximated_queries} did not take the profiles of $\approximatedresultquery$ in $\Min[\principaldp]$.
For instance, in the results of the first case study reported in Table~\ref{tab:validation_bills_equilibria}, the profile with the \boxname{Agency} at $\tup{1,3,1}$ lies in $\resultquery$ but is not an equilibrium, while the minimal profile of its utility class, with the \boxname{Agency} at $\tup{1,2,1}$, is a maximal equilibrium.

Let $\marginali{\players}^{\flat}\colon\DP(\funsp_1,\ressp_1)\times\cdots\times\DP(\funsp_m,\ressp_m)\toinpos\DP({\colF\mathbf{U}}_{\players}\times{\colR\mathbf{V}}_{\players}^{\op},\one)$ map each $\diagramdp$ to the DPI $\marginali{\players}(\diagramdp)$ with its requirements turned into dual functionalities:
\[
\marginali{\players}^{\flat}(\diagramdp)\coloneqq\tup{{\colF\mathbf{U}}_{\players}\times{\colR\mathbf{V}}_{\players}^{\op},\,\one,\,\impsp(\diagramdp)},\qquad\prov^{\flat}(\imp)\coloneqq\tup{\prov_{U_{\players}}(\imp),\req_{V_{\players}}(\imp)},\qquad\req^{\flat}(\imp)\coloneqq\bullet,
\]
with $U_{\players}\coloneqq U_1\cup\cdots\cup U_n$, $V_{\players}\coloneqq V_1\cup\cdots\cup V_n$ and $\one=\{\bullet\}$.
We identify $\DP(\funsp_1,\ressp_1)\times\cdots\times\DP(\funsp_m,\ressp_m)\times\one$ with $\DP(\funsp_1,\ressp_1)\times\cdots\times\DP(\funsp_m,\ressp_m)$.
For $\imp\in\impsp(\feasibledp)$, let $\principaldp^{\imp}\in\Phi$ be the profile of its implementations of the boxes $1,\ldots,m$.
The map that reads the profiles of a set of one-implementation DPIs is
\[
\begin{split}
\stylemaps{\rho}\colon&\powersetof{\DP({\colF\mathbf{U}}_{\players}\times{\colR\mathbf{V}}_{\players}^{\op},\one)}\to\powersetof{\Phi}\\
X&\mapsto\{\principaldp^{\imp}\mid\imp\in\impsp(\feasibledp),\ \DP_{\imp}\in X\\
&\qquad(\DP_{\imp}\text{ with its representing implementation }\imp\text{, as in the definition of }\textnormal{\FixReqMaxFunI})\}.
\end{split}
\]
We now show that \FixReqMaxFunI, applied to the DPI $\marginali{\players}^{\flat}(\feasibledp)$ and the maximum requirement $\bullet$, returns a profile for each utility class of $\resultquery$.

\begin{lemma}[\FixReqMaxFunI returns a profile for each utility class of $\resultquery$]
\label{lem:fixreqmaxfuni}
Let 
\[
\hat{\resultquery}\coloneqq\stylemaps{\rho}\circ\textnormal{\FixReqMaxFunI}\circ(\marginali{\players}^{\flat}\times\mathrm{id}_{\one}).
\]
Then
\begin{itemize}
  \item $\hat{\resultquery}(\feasibledp)\subseteq\resultquery$,
  \item $|\hat{\resultquery}(\feasibledp)\cap[\principaldp]|=1$ $\forall\,\principaldp\in\resultquery$.
\end{itemize}
\end{lemma}

So, $\hat{\resultquery}(\feasibledp)$, which from now on we denote simply as $\hat{\resultquery}$, holds exactly one profile of each utility class of $\resultquery$.
However, $\hat{\resultquery}$ is not yet a set $\approximatedresultquery$, because its profiles need not lie in $\Min[\principaldp]$.
To fix this, we need to lower the implementations that are not minima.
We now introduce the map that, given a set of profiles, replaces each profile with a minimal profile of the same utility below it.

\begin{definition}[Minimisation map]
\label{def:minimisation_map}
A minimisation map is any
\[
\begin{split}
\mu\colon&\powersetof{\Phi}\toinpos\powersetof{\Phi}\\
X\mapsto&\{\stylemaps{\aword{some}}(\Min[\principaldp]\cap\downitsymbol\principaldp)\mid \principaldp\in X\}.
\end{split}
\]
\end{definition}

By Assumption~\ref{ass:compact}, minimisation maps exist.
With finite posets, $\mu(\{\principaldp\})$ is found by a finite search below $\principaldp$.
We now show that applying such a map to $\hat{\resultquery}$ gives a set $\approximatedresultquery$, and so, under \wcompatibility{} or \pfcompatibility{}, an equilibrium for each utility class of $\maxequilibria$.

\begin{theorem}[Algorithm to retrieve a maximal equilibrium for each utility class of $\maxequilibria$ under \wcompatibility{} or \pfcompatibility]
\label{thm:library_retrieval}
Given a minimisation map $\mu$, $\exists\,\approximatedresultquery$ as per Definition~\ref{def:approximated_queries} such that
\[
\approximatedresultquery=\big(\mu\circ\stylemaps{\rho}\circ\textnormal{\FixReqMaxFunI}\circ(\marginali{\players}^{\flat}\times\mathrm{id}_{\one})\big)(\feasibledp,\bullet).
\]
Moreover, 
\begin{itemize}
  \item \wcompatibility{} or \pfcompatibility{} $\implies$ $\forall\,\principaldp\in\maxequilibria$ $\exists\,\principaldp'\in\mu(\hat{\resultquery})\cap\equilibria$ such that $\stylemaps{J}_{\players}(\principaldp')=\stylemaps{J}_{\players}(\principaldp)$,
  \item \pfcompatibility{} $\implies$ $\mu(\hat{\resultquery})\subseteq\maxequilibria$.
\end{itemize}
\end{theorem}

\begin{proof}[Proof of Theorem~\ref{thm:library_retrieval}]
$\mu(\hat{\resultquery})\subseteq\bigcup_{\principaldp\in\resultquery}\Min[\principaldp]$, by Definition~\ref{def:minimisation_map} and Lemma~\ref{lem:fixreqmaxfuni}.
As $\mu(\{\principaldp\})\subseteq[\principaldp]$ $\forall\,\principaldp\in\resultquery$, and $|\hat{\resultquery}\cap[\principaldp]|=1$ $\forall\,\principaldp\in\resultquery$ by Lemma~\ref{lem:fixreqmaxfuni}, $|\mu(\hat{\resultquery})\cap[\principaldp]|=1$ $\forall\,\principaldp\in\resultquery$, as the utility classes partition $\Phi$.
So $\mu(\hat{\resultquery})$ is a set $\approximatedresultquery$ of Definition~\ref{def:approximated_queries}, and Theorem~\ref{thm:approximated_query} (iii) gives the second claim.
Under \pfcompatibility{}, $\forall\,\principaldp\in\resultquery$, $\{\testdp\in\Phi\mid\stylemaps{J}_{\players}(\testdp)\succeq\stylemaps{J}_{\players}(\principaldp)\}=[\principaldp]$, by Theorem~\ref{thm:maxfunminreq} (i), so $\Min[\principaldp]\subseteq\equilibria$, by Lemma~\ref{lem:PF_equilibrium} (ii).
Therefore $\mu(\hat{\resultquery})\subseteq\resultquery\cap\equilibria=\maxequilibria$, by Proposition~\ref{prop:PF} (i).
\end{proof}

\subsection{Categorical foundation of SDCS problems}
\label{sec:categorical_foundation}

In this section, we bridge four categories: the category of design problems \DP, its parametrised version \Paracat, a category of SDCS problems \SDCScat, and a category of open games \OGcat.
We first recall the category of design problems and its parametrised version, which keeps the implementations.
Then, we introduce the category of SDCS problems and relate it to the first two.
Finally, we show that an SDCS problem can be seen as an open game with the same equilibria.

\begin{definition}[The category \DP, after {\cite[Definition~11.1 and Lemmas~11.2--11.4]{censi2026_mcdp_manual}}, {\cite[Lemma~33.9]{censi2024_act4e}} and {\cite[Section~1]{furter2026_composable}}]
\label{def:dp_category}
The traced symmetric monoidal category $\DP$ of design problems is defined by:
\begin{enumerate}
\item \emph{Objects}: all posets.
\item \emph{Morphisms}: given posets $\funsp$ and $\ressp$, the hom-set $\DP(\funsp,\ressp)$ is the set of the DPIs relating $\funsp$ and $\ressp$, read as relations.
\item \emph{Composition}: given $\adpa\in\DP(\funsp,\ressp)$ and $\candidatedp\in\DP(\genericfunsp{R},\genericressp{T})$, $\adpa\dpthen\candidatedp\in\DP(\funsp,\genericressp{T})$ is defined by
\[
(\adpa\dpthen\candidatedp)(\funel^*,\stylereq{t})\coloneqq\bigvee_{\styleelements{r}\in\makesymbolpos{R}}\adpa(\funel^*,\styleelements{r})\wedge\candidatedp(\styleelements{r}^*,\stylereq{t}).
\]
\item \emph{Identity morphisms}: given a poset $\funsp$, its identity morphism is $\mathrm{id}_{\funsp}(\funel^*,\funel')\coloneqq[\funel\preceq\funel']$, where $[\,\cdot\,]\in\Bool$ is the truth value of a statement.
\item \emph{Monoidal product}: $\funsp\otimes\funsp'\coloneqq\funsp\times\funsp'$, with the unit $\one$, and, given $\adpa\in\DP(\funsp,\ressp)$ and $\adpa'\in\DP(\funsp',\ressp')$,
\[
(\adpa\otimes\adpa')(\tup{\funel,\funel'}^*,\tup{\resel,\resel'})\coloneqq\adpa(\funel^*,\resel)\wedge\adpa'(\funel'^*,\resel').
\]
\item \emph{Symmetries}: given posets $\funsp$ and $\funsp'$, $\mathrm{br}_{\funsp,\funsp'}\in\DP(\funsp\times\funsp',\funsp'\times\funsp)$ is
\[
\mathrm{br}_{\funsp,\funsp'}(\tup{\funel_1,\funel'_1}^*,\tup{\funel'_2,\funel_2})\coloneqq[\funel_1\preceq\funel_2]\wedge[\funel'_1\preceq\funel'_2].
\]
\item \emph{Trace}: the feedback of co-design \cite[p.~150, Definition~25.19, and p.~80, eq.~(74)]{censi2026_mcdp_manual}; given $\adpa\in\DP(\funsp\times\makesymbolpos{Z},\ressp\times\makesymbolpos{Z})$,
\[
\Tr^{\makesymbolpos{Z}}(\adpa)(\funel^*,\resel)\coloneqq\bigvee_{\styleelements{z}\in\makesymbolpos{Z}}\adpa(\tup{\funel,\styleelements{z}}^*,\tup{\resel,\styleelements{z}}).
\]
\end{enumerate}
We write $\bot$ for the empty relation, and identify $\one\times\makesymbolpos{X}$ and $\makesymbolpos{X}\times\one$ with $\makesymbolpos{X}$.
\end{definition}

The composition of $\DP$ forgets the implementations of the DPIs.
We now recall parametrised DPs, which keep them.

\begin{definition}[The category \Paracat, after {\cite[Definitions~15 and~16]{huang2025_parametric}} and {\cite[Theorem~3.13 and Remark~3.15]{furter2026_composable}}]
\label{def:para}
A parametrised DP from $\funsp$ to $\ressp$ is a pair $\tup{\posA,\adpa}$ of a poset $\posA$ of parameters and a monotone map $\adpa\colon\posA\toinpos\DP(\funsp,\ressp)$, $\posAel\mapsto\adpa_{\posAel}$.
The symmetric monoidal category $\Paracat$ of parametrised DPs is defined by:
\begin{enumerate}
\item \emph{Objects}: all posets.
\item \emph{Morphisms}: given posets $\funsp$ and $\ressp$, the hom-set $\Paracat(\funsp,\ressp)$ is the set of the parametrised DPs from $\funsp$ to $\ressp$, up to isomorphisms of the parameters.
\item \emph{Composition}: the composition of $\DP$ at each parameter, with the parameters multiplied,
\[
\tup{\posA,\adpa}\dpthen\tup{\posB,\candidatedp}\coloneqq\tup{\posA\times\posB,\ \tup{\posAel,\posBel}\mapsto\adpa_{\posAel}\dpthen\candidatedp_{\posBel}}.
\]
\item \emph{Identity morphisms}: given a poset $\funsp$, its identity morphism is $\tup{\one,\ \bullet\mapsto\mathrm{id}_{\funsp}}$.
\item \emph{Monoidal product}: as in $\DP$ on objects, and
\[
\tup{\posA,\adpa}\otimes\tup{\posB,\candidatedp}\coloneqq\tup{\posA\times\posB,\ \tup{\posAel,\posBel}\mapsto\adpa_{\posAel}\otimes\candidatedp_{\posBel}}.
\]
\item \emph{Symmetries}: given posets $\funsp$ and $\funsp'$, $\tup{\one,\ \bullet\mapsto\mathrm{br}_{\funsp,\funsp'}}$.
\end{enumerate}
\end{definition}

As in \cite[Definition~11]{huang2026_distributional}, the trace of $\DP$ can be taken at each parameter.
We now show that this makes $\Paracat$ a traced symmetric monoidal category.

\begin{proposition}[$\Paracat$ is traced, with the trace taken at each parameter]
\label{prop:para_trace}
For $\tup{\posA,\adpa}\in\Paracat(\funsp\times\makesymbolpos{Z},\ressp\times\makesymbolpos{Z})$, let
\[
\Tr^{\makesymbolpos{Z}}\tup{\posA,\adpa}\coloneqq\tup{\posA,\ \posAel\mapsto\Tr^{\makesymbolpos{Z}}(\adpa_{\posAel})}.
\]
Then $\Tr$ makes $\Paracat$ a traced symmetric monoidal category.
\end{proposition}

\begin{proof}[Proof of Proposition~\ref{prop:para_trace}]
The map $\posAel\mapsto\Tr^{\makesymbolpos{Z}}(\adpa_{\posAel})$ is monotone, as the formula of $\Tr$ in Definition~\ref{def:dp_category} uses only $\wedge$ and $\bigvee$, and isomorphic parameters give isomorphic traces.
Each law of a trace equates two composites of the same parametrised DPs $\tup{\posA_1,\adpa_1},\ldots,\tup{\posA_l,\adpa_l}$ by $\dpthen$, $\otimes$, $\Tr$, identities and symmetries.
Then:
\begin{itemize}
\item both composites have the parameters $\prod_{i}\posA_i$, up to the canonical isomorphisms of products, which Definition~\ref{def:para} identifies;
\item at each $\tup{\posAel_1,\ldots,\posAel_l}$, both composites are the two sides of the same law in $\DP$, applied to the DPs $(\adpa_i)_{\posAel_i}$, so they are equal, as $\DP$ is traced (Definition~\ref{def:dp_category}).
\end{itemize}
Therefore $\Tr$ makes $\Paracat$ a traced symmetric monoidal category.
\end{proof}

As in \cite[Definition~11 and Section~III-B]{huang2025_parametric}, a DPI $\adpa=\tup{\funsp,\ressp,\impsp}$ gives the parametrised DP $\sem{\adpa}\coloneqq\tup{\impsp,\ \imp\mapsto\DP_{\imp}(\funsp,\ressp)}$, and $\adpa=\bigvee_{\imp\in\impsp}\DP_{\imp}(\funsp,\ressp)$.

We now introduce the category $\SDCScat$ of SDCS problems.
Its morphisms are MCDPs whose implementations are chosen by players, with the components that the players care about on their boundary.
An SDCS problem of Definition~\ref{def:codesign_game} is closed: $\stylemaps{\varphi}$ removes every open edge of its diagram.
To build SDCS problems from their parts, the category also contains open SDCS problems, whose boundary $\funsp\to\ressp$ is still to be connected.
Every SDCS problem gives a closed one, $\one\to\one$ (Proposition~\ref{prop:sdcs_closed}), and the converse holds under the conditions of Proposition~\ref{prop:closed_sdcs_problems}.

\begin{definition}[Open SDCS problems]
\label{def:open_sdcs}
An open SDCS problem $\mathcal{G}\colon\funsp\to\ressp$ consists of
\begin{itemize}
\item a finite set $\players_{\mathcal{G}}$ of players and, for each player $k$, a poset $\strategiesk$ of strategies, with 
\[
\strategies\coloneqq\prod_{k\in\players_{\mathcal{G}}}\strategiesk;
\]
\item finite index sets $A$ and $B$, and posets $\Uposet^{a}$, $a\in A$, and $\Vposet^{b}$, $b\in B$, with 
\[
\Uposet\coloneqq\prod_{a\in A}\Uposet^{a} \text{ and } \Vposet\coloneqq\prod_{b\in B}\Vposet^{b};
\]
\item for each player $k$, the utility index sets $U_k\subseteq A$ and $V_k\subseteq B$;
\item an owner map $o\colon A\sqcup B\to\players_{\mathcal{G}}$;
\item a play 
\[
\begin{split}
\strategies\toinpos&\DP(\funsp\times\Uposet,\ressp\times\Vposet),\\
\principaldp&\mapsto\mathcal{G}_{\principaldp},
\end{split}
\]
with
\[
\mathcal{G}_{\principaldp}(\tup{\funel,\stylefun{u}}^*,\tup{\resel,\stylereq{v}})=\mathcal{G}^{0}_{\principaldp}(\funel^*,\resel)\wedge[\stylefun{u}\preceq \stylemaps{\hat{u}}(\principaldp)]\wedge[\stylemaps{\hat{v}}(\principaldp)\preceq\stylereq{v}]
\]
for monotone maps $\mathcal{G}^{0}\colon\strategies\toinpos\DP(\funsp,\ressp)$, $\stylemaps{\hat{u}}\colon\strategies\toinpos\Uposet$ and $\stylemaps{\hat{v}}\colon\strategies\toinpos\Vposet^{\op}$, where $\stylemaps{\hat{u}}^{a}(\principaldp)$ depends only on the strategy of the player $o(a)$ $\forall\,a\in A$, and $\stylemaps{\hat{v}}^{b}(\principaldp)$ only on the strategy of $o(b)$ $\forall\,b\in B$.
\end{itemize}
\end{definition}

We identify two open SDCS problems when a bijection of their players, isomorphisms of the strategy posets and bijections of the index sets carry one into the other.

\begin{definition}[The category of SDCS problems]
\label{def:sdcs_category}
The category $\SDCScat$ of SDCS problems is defined by:
\begin{enumerate}
\item \emph{Objects}: all posets.
\item \emph{Morphisms}: given posets $\funsp$ and $\ressp$, the hom-set $\SDCScat(\funsp,\ressp)$ is the set of the open SDCS problems $\mathcal{G}\colon\funsp\toinSDCS\ressp$, up to the identification above.
\item \emph{Composition}: given $\mathcal{G}\colon\funsp\toinSDCS\ressp$ and $\mathcal{H}\colon\genericfunsp{R}\toinSDCS\genericressp{T}$, the problem $\mathcal{G}\dpthen\mathcal{H}\colon\funsp\toinSDCS\genericressp{T}$ has the players $\players_{\mathcal{G}}\sqcup\players_{\mathcal{H}}$, the index sets $A_{\mathcal{G}}\sqcup A_{\mathcal{H}}$ and $B_{\mathcal{G}}\sqcup B_{\mathcal{H}}$, with $\Uposet=\Uposet_{\mathcal{G}}\times\Uposet_{\mathcal{H}}$ and $\Vposet=\Vposet_{\mathcal{G}}\times\Vposet_{\mathcal{H}}$, the owners of $\mathcal{G}$ and $\mathcal{H}$, and the play
\[
(\mathcal{G}\dpthen\mathcal{H})_{\tup{\principaldp,\principaldp'}}(\tup{\funel,\tup{\stylefun{u},\stylefun{u}'}}^*,\tup{\stylereq{t},\tup{\stylereq{v},\stylereq{v}'}})\coloneqq\bigvee_{\styleelements{r}\in\makesymbolpos{R}}\mathcal{G}_{\principaldp}(\tup{\funel,\stylefun{u}}^*,\tup{\styleelements{r},\stylereq{v}})\wedge\mathcal{H}_{\principaldp'}(\tup{\styleelements{r},\stylefun{u}'}^*,\tup{\stylereq{t},\stylereq{v}'}).
\]
\item \emph{Identity morphisms}: given a poset $\funsp$, its identity morphism has no players, $A=B=\emptyset$, and the play $\bullet\mapsto\mathrm{id}_{\funsp}$.
\end{enumerate}
\end{definition}

The reader may notice that open SDCS problems compose as open games arenas with players do \cite[p.~228]{capucci2022_translating}.
Later, we will show that open SDCS problems are indeed open games, and that the equilibria match.
We now show that the monoidal product, the symmetries and the trace of $\DP$, with the players and the index sets side by side, make $\SDCScat$ a traced symmetric monoidal category.

\begin{proposition}[$\SDCScat$ is a traced symmetric monoidal category]
\label{prop:sdcs_tsmc}
Let $\funsp\otimes\funsp'\coloneqq\funsp\times\funsp'$, with the unit $\one$.
For $\mathcal{G}\colon\funsp\toinSDCS\ressp$ and $\mathcal{H}\colon\funsp'\toinSDCS\ressp'$, let $\mathcal{G}\otimes\mathcal{H}$ have the players $\players_{\mathcal{G}}\sqcup\players_{\mathcal{H}}$, the index sets $A_{\mathcal{G}}\sqcup A_{\mathcal{H}}$ and $B_{\mathcal{G}}\sqcup B_{\mathcal{H}}$, with $\Uposet=\Uposet_{\mathcal{G}}\times\Uposet_{\mathcal{H}}$ and $\Vposet=\Vposet_{\mathcal{G}}\times\Vposet_{\mathcal{H}}$, the owners of $\mathcal{G}$ and $\mathcal{H}$, and the play
\[
(\mathcal{G}\otimes\mathcal{H})_{\tup{\principaldp,\principaldp'}}(\tup{\tup{\funel,\funel'},\tup{\stylefun{u},\stylefun{u}'}}^*,\tup{\tup{\resel,\resel'},\tup{\stylereq{v},\stylereq{v}'}})\coloneqq\mathcal{G}_{\principaldp}(\tup{\funel,\stylefun{u}}^*,\tup{\resel,\stylereq{v}})\wedge\mathcal{H}_{\principaldp'}(\tup{\funel',\stylefun{u}'}^*,\tup{\resel',\stylereq{v}'}).
\]
For $\mathcal{G}\colon\funsp\times\makesymbolpos{Z}\to\ressp\times\makesymbolpos{Z}$, let $\Tr^{\makesymbolpos{Z}}(\mathcal{G})$ have the players, the index sets and the owners of $\mathcal{G}$, and the play
\[
\Tr^{\makesymbolpos{Z}}(\mathcal{G})_{\principaldp}(\tup{\funel,\stylefun{u}}^*,\tup{\resel,\stylereq{v}})\coloneqq\bigvee_{\styleelements{z}\in\makesymbolpos{Z}}\mathcal{G}_{\principaldp}(\tup{\tup{\funel,\styleelements{z}},\stylefun{u}}^*,\tup{\tup{\resel,\styleelements{z}},\stylereq{v}}).
\]
Let the symmetry of $\funsp$ and $\funsp'$ have no players, $A=B=\emptyset$, and the play $\bullet\mapsto\mathrm{br}_{\funsp,\funsp'}$.
Then $\SDCScat$ is a category, and these operations make it a traced symmetric monoidal category.
\end{proposition}

\begin{proof}[Proof of Proposition~\ref{prop:sdcs_tsmc}]
Let $\mathcal{G}^{0}$, $\stylemaps{\hat{u}}$, $\stylemaps{\hat{v}}$ and $\mathcal{H}^{0}$, $\stylemaps{\hat{u}}'$, $\stylemaps{\hat{v}}'$ be the maps of Definition~\ref{def:open_sdcs} for $\mathcal{G}$ and $\mathcal{H}$.
As the conditions on the utility components do not depend on $\styleelements{r}$, and $\wedge$ distributes over $\bigvee$,
\[
\begin{aligned}
&(\mathcal{G}\dpthen\mathcal{H})_{\tup{\principaldp,\principaldp'}}(\tup{\funel,\tup{\stylefun{u},\stylefun{u}'}}^*,\tup{\stylereq{t},\tup{\stylereq{v},\stylereq{v}'}})\\
&\qquad=(\mathcal{G}^{0}_{\principaldp}\dpthen\mathcal{H}^{0}_{\principaldp'})(\funel^*,\stylereq{t})\wedge[\tup{\stylefun{u},\stylefun{u}'}\preceq\tup{\stylemaps{\hat{u}}(\principaldp),\stylemaps{\hat{u}}'(\principaldp')}]\wedge[\tup{\stylemaps{\hat{v}}(\principaldp),\stylemaps{\hat{v}}'(\principaldp')}\preceq\tup{\stylereq{v},\stylereq{v}'}].
\end{aligned}
\]
In the same way, the plays of $\mathcal{G}\otimes\mathcal{H}$ and $\Tr^{\makesymbolpos{Z}}(\mathcal{G})$ have the form of Definition~\ref{def:open_sdcs}, with $\mathcal{G}^{0}_{\principaldp}\otimes\mathcal{H}^{0}_{\principaldp'}$, $\tup{\stylemaps{\hat{u}},\stylemaps{\hat{u}}'}$ and $\tup{\stylemaps{\hat{v}},\stylemaps{\hat{v}}'}$, and with $\Tr^{\makesymbolpos{Z}}(\mathcal{G}^{0}_{\principaldp})$, $\stylemaps{\hat{u}}$ and $\stylemaps{\hat{v}}$.
Each utility component keeps its owner, and the identities and the symmetries have no utility components.

Each law of a category and of a traced symmetric monoidal category equates two composites of the same morphisms $\mathcal{G}_1,\ldots,\mathcal{G}_l$ of $\SDCScat$ by $\dpthen$, $\otimes$, $\Tr$, identities and symmetries.
Then:
\begin{itemize}
\item both composites have the players $\bigsqcup_{i}\players_{\mathcal{G}_i}$, the strategies $\prod_{i}\strategies_{\mathcal{G}_i}$, the index sets $\bigsqcup_{i}A_{\mathcal{G}_i}$ and $\bigsqcup_{i}B_{\mathcal{G}_i}$, and the utility index sets of the $\mathcal{G}_i$, up to the canonical bijections of disjoint unions and products, which the identification of Definition~\ref{def:sdcs_category} absorbs;
\item at each profile $\tup{\principaldp_1,\ldots,\principaldp_l}$, the plays of both composites are composites in $\DP$ of the plays $\mathcal{G}_{i,\principaldp_i}$, identities and symmetries, which carry the utility components, so they are equal by the laws of the traced symmetric monoidal category $\DP$ (Definition~\ref{def:dp_category}).
\end{itemize}
The operations respect the identification, and their maps $\mathcal{G}^{0}$ are monotone in the profiles, as the formulas of $\dpthen$, $\otimes$ and $\Tr$ in Definition~\ref{def:dp_category} use only $\wedge$ and $\bigvee$.
Therefore $\SDCScat$ is a category, and a traced symmetric monoidal category with the operations of the statement.
\end{proof}

A player who controls boxes in two composed problems appears twice in their composite.
Regrouping identifies such players.

\begin{definition}[Regrouping, after {\cite[p.~228]{capucci2022_translating}}]
\label{def:regrouping}
Let $\mathcal{G}$ be an open SDCS problem and $\theta\colon\players_{\mathcal{G}}\to\players'$ a map.
The problem $\theta_*\mathcal{G}$ has the players $\players'$, the strategies $\prod_{\theta(k)=q}\strategiesk$ and the utility index sets $\bigcup_{\theta(k)=q}U_k$ and $\bigcup_{\theta(k)=q}V_k$ for each $q\in\players'$, the owners $\theta\circ o$, and the index sets and the play of $\mathcal{G}$.
\end{definition}

We now define the equilibria of a problem without boundary.
For $U'\subseteq A$ and $V'\subseteq B$, let $\adpa\in\DP(\funsp\times\Uposet,\ressp\times\Vposet)$, with $\Uposet=\Uposet'\times\Uposet''$, $\Uposet'\coloneqq\prod_{a\in U'}\Uposet^{a}$ and $\Uposet''\coloneqq\prod_{a\in A\setminus U'}\Uposet^{a}$, and the same for $\Vposet$.
Then the marginal $\adpa|_{U',V'}\in\DP(\funsp\times\Uposet',\ressp\times\Vposet')$, which keeps the utility components of $U'$ and $V'$, is defined as
\[
\adpa|_{U',V'}(\tup{\funel,\stylefun{u}'}^*,\tup{\resel,\stylereq{v}'})\coloneqq\bigvee_{\stylefun{u}''\in\Uposet'',\ \stylereq{v}''\in\Vposet''}\adpa(\tup{\funel,\tup{\stylefun{u}',\stylefun{u}''}}^*,\tup{\resel,\tup{\stylereq{v}',\stylereq{v}''}}).
\]

\begin{definition}[Feasible profiles, utilities and equilibria of a closed SDCS problem]
\label{def:closed_sdcs}
Let $\mathcal{G}\colon\one\to\one$ be an open SDCS problem, and $\Uposet_k\coloneqq\prod_{a\in U_k}\Uposet^{a}$, $\Vposet_k\coloneqq\prod_{b\in V_k}\Vposet^{b}$.
Its feasible profiles, the utility of player $k$ and its equilibria are
\[
\Phi_{\mathcal{G}}\coloneqq\{\principaldp\in\strategies\mid\mathcal{G}_{\principaldp}\neq\bot\},\qquad
\stylemaps{J}^{\mathcal{G}}_k(\principaldp)\coloneqq\mathcal{G}_{\principaldp}|_{U_k,V_k}\in\DP(\Uposet_k,\Vposet_k),
\]
\[
\equilibria_{\mathcal{G}}\coloneqq\{\principaldp\in\Phi_{\mathcal{G}}\mid\forall\,k\in\players_{\mathcal{G}}\ \nexists\,\principaldp'_k\in\strategiesk:\ \tup{\principaldp'_k,\principaldp_{-k}}\in\Phi_{\mathcal{G}},\ \stylemaps{J}^{\mathcal{G}}_k(\principaldp'_k,\principaldp_{-k})\succ\stylemaps{J}^{\mathcal{G}}_k(\principaldp)\},
\]
where $\principaldp_k$ is the strategy of player $k$ in $\principaldp$, written $\principaldp_{\ak}$ for the SDCS problems of Definition~\ref{def:codesign_game}, and $\principaldp_{-k}$ those of the other players.
\end{definition}

We now show that the SDCS problems of Definition~\ref{def:codesign_game} are closed problems of $\SDCScat$.
For an SDCS problem, let $\mathcal{G}_{\feasibledp}\colon\one\to\one$ have the players $\players$, the strategies $\strategiesk$, the index sets $A\coloneqq U_1\cup\cdots\cup U_n$ and $B\coloneqq V_1\cup\cdots\cup V_n$ with $\Uposet^{\tup{i,j}}\coloneqq\funsp_i^j$ and $\Vposet^{\tup{i,j}}\coloneqq\ressp_i^j$, the utility index sets $U_k$ and $V_k$, the owner $k$ of every component $\tup{i,j}$ with $i\in\ak$, and the play $\principaldp\mapsto\marginali{\players}(\principaldp)$.

\begin{proposition}[SDCS problems are closed problems of $\SDCScat$]
\label{prop:sdcs_closed}
$\mathcal{G}_{\feasibledp}$ is an open SDCS problem, $\Phi_{\mathcal{G}_{\feasibledp}}=\Phi$, $\downitsymbol\stylemaps{J}^{\mathcal{G}_{\feasibledp}}_k=\stylemaps{J}_k$ $\forall\,k\in\players$, and $\equilibria_{\mathcal{G}_{\feasibledp}}=\equilibria$.
\end{proposition}

\begin{proof}[Proof of Proposition~\ref{prop:sdcs_closed}]
Let $\principaldp\in\strategies$.
By Remark~\ref{rem:reordering}, $\principaldp$ fixes the values $\principaldp_i^j$, so
\[
\marginali{\players}(\principaldp)(\stylefun{u}^*,\stylereq{v})=[\impsp(\principaldp)\neq\emptyset]\wedge[\stylefun{u}\preceq\tup{\principaldp_i^j}_{\tup{i,j}\in A}]\wedge[\tup{\principaldp_i^j}_{\tup{i,j}\in B}\preceq\stylereq{v}],
\]
where:
\begin{itemize}
\item $[\impsp(\principaldp)\neq\emptyset]=\stylemaps{\varphi}(\principaldp)$ is monotone in $\principaldp$;
\item $\principaldp_i^j$ is monotone in $\principaldp$, into $\funsp_i^j$ for $\tup{i,j}\in A$ and into $(\ressp_i^j)^{\op}$ for $\tup{i,j}\in B$, as $\DP_{\imp}\preceq\DP_{\imp'}$ if and only if $\prov(\imp)\preceq\prov(\imp')$ and $\req(\imp')\preceq\req(\imp)$;
\item $\principaldp_i^j$ depends only on the strategy of the owner of $\tup{i,j}$.
\end{itemize}
So $\mathcal{G}_{\feasibledp}$ is an open SDCS problem.
Moreover, $\marginali{\players}(\principaldp)=\bot$ if and only if $\impsp(\principaldp)=\emptyset$, that is, if and only if $\stylemaps{\varphi}(\principaldp)\neq\top_{\DP(\one,\one)}$.
So $\Phi_{\mathcal{G}_{\feasibledp}}=\Phi$.
For $k\in\players$, $\stylefun{u}\in{\colF\mathbf{U}}_k$ and $\stylereq{v}\in{\colR\mathbf{V}}_k$,
\[
\begin{aligned}
\marginali{\players}(\principaldp)|_{U_k,V_k}(\stylefun{u}^*,\stylereq{v})&=\bigvee_{\stylefun{u}',\stylereq{v}'}\marginali{\players}(\principaldp)(\tup{\stylefun{u},\stylefun{u}'}^*,\tup{\stylereq{v},\stylereq{v}'})\\
&=[\exists\,\imp\in\impsp(\principaldp)\colon\stylefun{u}\preceq\prov_{U_k}(\imp),\ \req_{V_k}(\imp)\preceq\stylereq{v}]\\
&=\marginalk(\principaldp)(\stylefun{u}^*,\stylereq{v}),
\end{aligned}
\]
as the join is attained at the values of $\imp$ at the other components, and $\impsp(\principaldp)$ does not depend on the open edges.
So $\downitsymbol\stylemaps{J}^{\mathcal{G}_{\feasibledp}}_k(\principaldp)=\downitsymbol\marginalk(\principaldp)=\stylemaps{J}_k(\principaldp)$, by~\eqref{eq:utility}.
As $\downitsymbol$ is an order embedding, the strictly better deviations of Definitions~\ref{def:closed_sdcs} and~\ref{def:equilibria} coincide.
Therefore $\equilibria_{\mathcal{G}_{\feasibledp}}=\equilibria$.
\end{proof}

We now show the converse, for the closed problems with $\strategies\neq\emptyset$ whose index sets are those of their utilities.

\begin{proposition}[Closed problems of $\SDCScat$ are SDCS problems]
\label{prop:closed_sdcs_problems}
Let $\mathcal{G}\colon\one\to\one$ be an open SDCS problem with $\strategies\neq\emptyset$, $A=\bigcup_{k}U_k$ and $B=\bigcup_{k}V_k$.
Then there is an SDCS problem $\feasibledp$, without~\eqref{eq:d_feasible} when $\Phi_{\mathcal{G}}=\emptyset$, such that $\mathcal{G}_{\feasibledp}$ is identified with $\mathcal{G}$.
\end{proposition}

\begin{proof}[Proof of Proposition~\ref{prop:closed_sdcs_problems}]
Let $\mathcal{G}^{0}$, $\stylemaps{\hat{u}}$ and $\stylemaps{\hat{v}}$ be the maps of Definition~\ref{def:open_sdcs} for $\mathcal{G}$.
Then $\Phi_{\mathcal{G}}=\{\principaldp\in\strategies\mid\mathcal{G}^{0}_{\principaldp}=\top\}$, an upper set, as $\mathcal{G}^{0}$ is monotone.
Let $\feasibledp$ be the SDCS problem with:
\begin{itemize}
\item for each player $k$, one box $k$ with $\alpha(k)=\{k\}$, $\impsp_k\coloneqq\strategiesk$, $\funsp_k\coloneqq\strategiesk\times\prod_{a\in A,\,o(a)=k}\Uposet^{a}$, $\ressp_k\coloneqq\prod_{b\in B,\,o(b)=k}\Vposet^{b}$, $\prov_k(s)\coloneqq\tup{s,\tup{\stylemaps{\hat{u}}^{a}(s)}_{a}}$ and $\req_k(s)\coloneqq\tup{\stylemaps{\hat{v}}^{b}(s)}_{b}$, with $\stylemaps{\hat{u}}^{a}$ and $\stylemaps{\hat{v}}^{b}$ read on a profile in which their owner $k$ plays $s$, which exists as $\strategies\neq\emptyset$;
\item one trivial box $t$ with $\funsp_t\coloneqq\one$, $\ressp_t\coloneqq\strategies$, the implementations $\Phi_{\mathcal{G}}$ with the discrete order, an antichain, and $\req_t(\principaldp)\coloneqq\principaldp$;
\item for each player $k$, the edge from the component $\strategiesk$ of $\ressp_t$ to the component $\strategiesk$ of $\funsp_k$;
\item the utility index sets $U_k$ and $V_k$, with $a\in A$ read as the component $\tup{o(a),a}$, and $b\in B$ as $\tup{o(b),b}$.
\end{itemize}
Then:
\begin{itemize}
\item $s\mapsto\DP_{s}(\funsp_k,\ressp_k)$ is an order isomorphism from $\strategiesk$ onto the strategies of player $k$ in $\feasibledp$, as $\DP_{s}\preceq\DP_{s'}$ if and only if $\prov_k(s)\preceq\prov_k(s')$ and $\req_k(s')\preceq\req_k(s)$, $s$ is the first component of $\prov_k(s)$, and $\stylemaps{\hat{u}}$ and $\stylemaps{\hat{v}}$ are monotone;
\item a profile $\principaldp$ is feasible if and only if $\exists\,\principaldp'\in\Phi_{\mathcal{G}}$ with $\principaldp'\preceq\principaldp$, that is, if and only if $\principaldp\in\Phi_{\mathcal{G}}$, as $\Phi_{\mathcal{G}}$ is an upper set;
\item at $\principaldp$, the components $\tup{o(a),a}$ and $\tup{o(b),b}$ have the values $\stylemaps{\hat{u}}^{a}(\principaldp)$ and $\stylemaps{\hat{v}}^{b}(\principaldp)$.
\end{itemize}
So, by Definition~\ref{def:codesign_game}, $\forall\,\principaldp\in\strategies$,
\[
\marginali{\players}(\principaldp)(\stylefun{u}^*,\stylereq{v})=[\principaldp\in\Phi_{\mathcal{G}}]\wedge[\stylefun{u}\preceq \stylemaps{\hat{u}}(\principaldp)]\wedge[\stylemaps{\hat{v}}(\principaldp)\preceq\stylereq{v}]=\mathcal{G}_{\principaldp}(\stylefun{u}^*,\stylereq{v}),
\]
and the owners coincide.
Moreover, $\stylemaps{\varphi}(\feasibledp)=\top_{\DP(\one,\one)}$ if and only if a joint implementation is feasible, that is, if and only if $\Phi_{\mathcal{G}}\neq\emptyset$.
Therefore, as $A=\bigcup_kU_k$ and $B=\bigcup_kV_k$, $\mathcal{G}_{\feasibledp}$ is identified with $\mathcal{G}$, and $\feasibledp$ satisfies~\eqref{eq:d_feasible} if and only if $\Phi_{\mathcal{G}}\neq\emptyset$.
\end{proof}

So $\SDCScat$ also contains problems without feasible profiles, which~\eqref{eq:d_feasible} excludes from Definition~\ref{def:codesign_game}.

We now relate $\SDCScat$ to $\Paracat$.
Forgetting the players and their utilities gives back a parametrised DP, and giving all the strategies to one player gives an SDCS problem.

\begin{definition}[Forgetful and one-player maps]
\label{def:forget_one}
The forgetful map and the two one-player maps are defined as follows.
\begin{itemize}
\item $\forgetfunctor\colon\SDCScat\to\Paracat$ maps $\mathcal{G}\colon\funsp\to\ressp$ to $\tup{\strategies,\ \principaldp\mapsto\mathcal{G}_{\principaldp}|_{\emptyset,\emptyset}}$.
\item $\onefunctor$ maps $\tup{\posA,\adpa}\in\Paracat(\funsp,\ressp)$ to the problem $\funsp\to\ressp$ with one player $\star$, the strategies $\posA$, $A=B=\emptyset$, and the play $\adpa$.
\item $\onefunctor^{\flat}$ maps $\tup{\posA,\adpa}\in\Paracat(\Uposet,\Vposet)$, with $\Uposet=\prod_{a\in A}\Uposet^{a}$ and $\Vposet=\prod_{b\in B}\Vposet^{b}$, to the closed problem with one player $\star$, the strategies $\posA$, these index sets, $U_\star\coloneqq A$, $V_\star\coloneqq B$, and the play $\adpa$, if this is an open SDCS problem.
\end{itemize}
\end{definition}

For a DPI $\adpa=\tup{\funsp,\ressp,\impsp}$, let $\adpa^{\flat}$ be $\adpa$ with its requirements turned into dual functionalities, as in Subsection~\ref{sec:how_to_retrieve_maximal_equilibria}:
\[
\adpa^{\flat}\coloneqq\tup{\funsp\times\ressp^{\op},\,\one,\,\impsp},\qquad\prov^{\flat}(\imp)\coloneqq\tup{\prov(\imp),\req(\imp)},\qquad\req^{\flat}(\imp)\coloneqq\bullet.
\]

\begin{proposition}[Forgetting the players gives back the parametrised DP]
\label{prop:forget_one}
The following hold.
\begin{itemize}
\item[(i)] $\forgetfunctor$ is a strict symmetric monoidal functor that preserves the trace, and $\forgetfunctor\circ\theta_*=\forgetfunctor$ for every regrouping $\theta$.
\item[(ii)] $\forgetfunctor\circ\onefunctor=\mathrm{id}_{\Paracat}$, and $\onefunctor\big(\tup{\posA,\adpa}\dpthen\tup{\posB,\candidatedp}\big)=\nabla_*\big(\onefunctor\tup{\posA,\adpa}\dpthen\onefunctor\tup{\posB,\candidatedp}\big)$, with $\nabla\colon\{\star\}\sqcup\{\star\}\to\{\star\}$.
\item[(iii)] For $\tup{\posA,\adpa}$ in the domain of $\onefunctor^{\flat}$,
\[
\equilibria_{\onefunctor^{\flat}\tup{\posA,\adpa}}=\{\posAel\in\posA\mid\adpa_{\posAel}\neq\bot,\ \nexists\,\posAel'\in\posA:\ \adpa_{\posAel'}\succ\adpa_{\posAel}\}.
\]
For a DPI $\adpa=\tup{\funsp,\ressp,\impsp}$, $\equilibria_{\onefunctor^{\flat}\sem{\adpa}}=\{\imp\in\impsp\mid\DP_{\imp}(\funsp,\ressp)\in M_{\adpa}\}$, the implementations that attain the solution of \FixReqMaxFun (Definition~\ref{def:mcdp}) on $\adpa^{\flat}$ and $\bullet$.
\end{itemize}
\end{proposition}

\begin{proof}[Proof of Proposition~\ref{prop:forget_one}]\hfill\\
(i) Let $\mathcal{G}\colon\funsp\to\ressp$, $\mathcal{H}\colon\ressp\to\genericressp{T}$ and $\tup{\principaldp,\principaldp'}\in\strategies_{\mathcal{G}}\times\strategies_{\mathcal{H}}$.
As $\wedge$ distributes over $\bigvee$,
\[
\begin{aligned}
(\mathcal{G}\dpthen\mathcal{H})_{\tup{\principaldp,\principaldp'}}|_{\emptyset,\emptyset}(\funel^*,\stylereq{t})&=\bigvee_{\resel}\Big(\bigvee_{\stylefun{u},\stylereq{v}}\mathcal{G}_{\principaldp}(\tup{\funel,\stylefun{u}}^*,\tup{\resel,\stylereq{v}})\Big)\wedge\Big(\bigvee_{\stylefun{u}',\stylereq{v}'}\mathcal{H}_{\principaldp'}(\tup{\resel,\stylefun{u}'}^*,\tup{\stylereq{t},\stylereq{v}'})\Big)\\
&=\big(\mathcal{G}_{\principaldp}|_{\emptyset,\emptyset}\dpthen\mathcal{H}_{\principaldp'}|_{\emptyset,\emptyset}\big)(\funel^*,\stylereq{t}).
\end{aligned}
\]
The same argument gives the monoidal product and the trace.
The identities and the symmetries have no players and $A=B=\emptyset$, so $\forgetfunctor$ maps them to those of $\Paracat$.
$\theta_*$ keeps the play, and $\prod_{q\in\players'}\prod_{\theta(k)=q}\strategiesk\cong\strategies$, so $\forgetfunctor\circ\theta_*=\forgetfunctor$.
Identified problems give parametrised DPs that are equal up to an isomorphism of the parameters, so $\forgetfunctor$ is defined on $\SDCScat$.

\bigskip
\noindent(ii) $\onefunctor\tup{\posA,\adpa}$ has $A=B=\emptyset$, so $\forgetfunctor\circ\onefunctor=\mathrm{id}_{\Paracat}$.
$\onefunctor\big(\tup{\posA,\adpa}\dpthen\tup{\posB,\candidatedp}\big)$ has one player with the strategies $\posA\times\posB$ and the play $\tup{\posAel,\posBel}\mapsto\adpa_{\posAel}\dpthen\candidatedp_{\posBel}$.
$\onefunctor\tup{\posA,\adpa}\dpthen\onefunctor\tup{\posB,\candidatedp}$ has the same play and two players, with the strategies $\posA$ and $\posB$, which $\nabla_*$ merges.

\bigskip
\noindent(iii) $\onefunctor^{\flat}\tup{\posA,\adpa}$ has one player with $U_\star=A$ and $V_\star=B$, so $\stylemaps{J}_\star=\adpa$ and $\Phi_{\onefunctor^{\flat}\tup{\posA,\adpa}}=\{\posAel\in\posA\mid\adpa_{\posAel}\neq\bot\}$.
As $\adpa_{\posAel'}\succ\adpa_{\posAel}\neq\bot$ implies $\adpa_{\posAel'}\neq\bot$, Definition~\ref{def:closed_sdcs} gives the first claim.
For a DPI $\adpa$, $\sem{\adpa}$ is in the domain of $\onefunctor^{\flat}$, with $\mathcal{G}^{0}=\top$, $\stylemaps{\hat{u}}=\prov$ and $\stylemaps{\hat{v}}=\req$, as $\DP_{\imp}(\funsp,\ressp)(\funel^*,\resel)=[\funel\preceq\prov(\imp)]\wedge[\req(\imp)\preceq\resel]$.
Moreover, $\DP_{\imp}(\funsp,\ressp)\neq\bot$ $\forall\,\imp\in\impsp$, and
\[
\DP_{\imp}(\funsp,\ressp)\preceq\DP_{\imp'}(\funsp,\ressp)\iff\prov^{\flat}(\imp)\preceq\prov^{\flat}(\imp')\ \text{in}\ \funsp\times\ressp^{\op}.
\]
So $\equilibria_{\onefunctor^{\flat}\sem{\adpa}}=\{\imp\in\impsp\mid\DP_{\imp}(\funsp,\ressp)\in M_{\adpa}\}=\{\imp\in\impsp\mid\prov^{\flat}(\imp)\in\Max\{\prov^{\flat}(\imp')\mid\imp'\in\impsp\}\}$, and $\req^{\flat}(\imp)\preceq\bullet$ $\forall\,\imp\in\impsp$.
Therefore these are the implementations that attain the solution of \FixReqMaxFun on $\adpa^{\flat}$ and $\bullet$, by Definition~\ref{def:mcdp}.
\end{proof}

Merging all the players into one gives the query of the maximal utility DPs.

\begin{proposition}[The query is the SDCS problem with all the players merged]
\label{prop:query_merged}
Let $!\colon\players\to\{\star\}$.
Then $!_*\mathcal{G}_{\feasibledp}=\onefunctor^{\flat}\tup{\strategies,\marginali{\players}}$ and $\equilibria_{!_*\mathcal{G}_{\feasibledp}}=\resultquery$.
\end{proposition}

\begin{proof}[Proof of Proposition~\ref{prop:query_merged}]
By Definition~\ref{def:regrouping}, $!_*\mathcal{G}_{\feasibledp}$ has one player, the strategies $\prod_{k\in\players}\strategiesk=\strategies$, $U_\star=U_1\cup\cdots\cup U_n=A$, $V_\star=B$, and the play $\marginali{\players}$: it is $\onefunctor^{\flat}\tup{\strategies,\marginali{\players}}$, an open SDCS problem by Proposition~\ref{prop:sdcs_closed}.
By Propositions~\ref{prop:forget_one}~(iii) and~\ref{prop:sdcs_closed}, and as $\marginali{\players}(\principaldp')\succ\marginali{\players}(\principaldp)\neq\bot$ implies $\principaldp'\in\Phi$,
\[
\equilibria_{!_*\mathcal{G}_{\feasibledp}}=\{\principaldp\in\Phi\mid\nexists\,\principaldp'\in\Phi:\ \marginali{\players}(\principaldp')\succ\marginali{\players}(\principaldp)\}.
\]
As $\stylemaps{J}_{\players}$ and $\marginali{\players}$ induce the same preorder on $\Phi$, $\principaldp'$ Pareto-dominates $\principaldp$ if and only if $\marginali{\players}(\principaldp')\succ\marginali{\players}(\principaldp)$.
So $\equilibria_{!_*\mathcal{G}_{\feasibledp}}$ is the set of the Pareto-efficient profiles of $\Phi$.
Therefore $\equilibria_{!_*\mathcal{G}_{\feasibledp}}=\resultquery$, by Theorem~\ref{thm:maxfunminreq}~(i).
\end{proof}

We now show that an SDCS problem can be seen as an open game.
We do it by showing that there is a strict symmetric monoidal functor between $\SDCScat$ and the category of open games over $\DP$ that keeps the equilibria of every problem with a player or a feasible profile.
We first recall open games over $\DP$.

\begin{definition}[Open games over $\DP$, after {\cite[p.~427, Definitions~1 and~2, and Propositions~5 to~7, pp.~434--436]{hedges2023_semantics}}]
\label{def:open_games}
An open game $\mathbb{G}\colon\funsp\to\ressp$ over $\DP$ consists of a set $\Sigma_{\mathbb{G}}$ of strategy profiles, a labelling $\Sigma_{\mathbb{G}}\to\DP(\funsp,\ressp)$, $\varsigma\mapsto\mathbb{G}_{\varsigma}$, and a winning relation $|\mathbb{G}|\subseteq\Sigma_{\mathbb{G}}\times\DP(\ressp,\funsp)$.
An element $\styledp{\kappa}\in\DP(\ressp,\funsp)$ is a context of $\mathbb{G}$: the rest of the system, which closes $\mathbb{G}$ into a loop.
The symmetric monoidal category $\OGcat$ of open games over $\DP$ is defined by:
\begin{enumerate}
\item \emph{Objects}: all posets.
\item \emph{Morphisms}: given posets $\funsp$ and $\ressp$, the hom-set $\OGcat(\funsp,\ressp)$ is the set of the open games $\mathbb{G}\colon\funsp\to\ressp$ over $\DP$, up to compatible bijections of their strategy profiles.
\item \emph{Composition}: given $\mathbb{G}\colon\funsp\to\ressp$, $\mathbb{H}\colon\ressp\to\genericressp{T}$ and $\styledp{\kappa}\in\DP(\genericressp{T},\funsp)$,
\[
\Sigma_{\mathbb{G}\dpthen\mathbb{H}}\coloneqq\Sigma_{\mathbb{G}}\times\Sigma_{\mathbb{H}},\qquad
(\mathbb{G}\dpthen\mathbb{H})_{\tup{\varsigma,\varsigma'}}\coloneqq\mathbb{G}_{\varsigma}\dpthen\mathbb{H}_{\varsigma'},\qquad
|\mathbb{G}\dpthen\mathbb{H}|^{\tup{\varsigma,\varsigma'}}_{\styledp{\kappa}}\iff|\mathbb{G}|^{\varsigma}_{\mathbb{H}_{\varsigma'}\dpthen\styledp{\kappa}}\wedge|\mathbb{H}|^{\varsigma'}_{\styledp{\kappa}\dpthen\mathbb{G}_{\varsigma}}.
\]
\item \emph{Identity morphisms}: given a poset $\funsp$, its identity morphism is the zero-player open game $\tup{\{\bullet\},\ \bullet\mapsto\mathrm{id}_{\funsp}}$, which wins in every context.
\item \emph{Monoidal product}: as in $\DP$ on objects; given $\mathbb{G}\colon\funsp\to\ressp$, $\mathbb{H}\colon\funsp'\to\ressp'$ and $\styledp{\kappa}\in\DP(\ressp\times\ressp',\funsp\times\funsp')$, $\mathbb{G}\otimes\mathbb{H}$ has the profiles $\Sigma_{\mathbb{G}}\times\Sigma_{\mathbb{H}}$, the labelling $\tup{\varsigma,\varsigma'}\mapsto\mathbb{G}_{\varsigma}\otimes\mathbb{H}_{\varsigma'}$, and
\[
|\mathbb{G}\otimes\mathbb{H}|^{\tup{\varsigma,\varsigma'}}_{\styledp{\kappa}}\iff|\mathbb{G}|^{\varsigma}_{\mathbb{H}_{\varsigma'}/\styledp{\kappa}}\wedge|\mathbb{H}|^{\varsigma'}_{\mathbb{G}_{\varsigma}\backslash\styledp{\kappa}},
\]
where the contexts of \cite[Proposition~5]{hedges2023_semantics} read, in $\DP$,
\[
\begin{aligned}
(\mathbb{H}_{\varsigma'}/\styledp{\kappa})(\resel^*,\funel)&\coloneqq\bigvee_{\funel',\resel'}\styledp{\kappa}(\tup{\resel,\resel'}^*,\tup{\funel,\funel'})\wedge\mathbb{H}_{\varsigma'}(\funel'^*,\resel'),\\
(\mathbb{G}_{\varsigma}\backslash\styledp{\kappa})(\resel'^*,\funel')&\coloneqq\bigvee_{\funel,\resel}\styledp{\kappa}(\tup{\resel,\resel'}^*,\tup{\funel,\funel'})\wedge\mathbb{G}_{\varsigma}(\funel^*,\resel).
\end{aligned}
\]
\item \emph{Symmetries}: given posets $\funsp$ and $\funsp'$, the zero-player open game $\tup{\{\bullet\},\ \bullet\mapsto\mathrm{br}_{\funsp,\funsp'}}$, which wins in every context.
\end{enumerate}
Mapping $\adpa$ to the zero-player open game $\tup{\{\bullet\},\ \bullet\mapsto\adpa}$, which wins in every context, is a faithful identity-on-objects symmetric strong monoidal functor $\DP\to\OGcat$ \cite[Proposition~7]{hedges2023_semantics}.
\end{definition}

\begin{definition}[The open game of an SDCS problem]
\label{def:og_functor}
Let $\mathcal{G}\colon\funsp\to\ressp$ be an open SDCS problem and $\styledp{\kappa}\in\DP(\ressp,\funsp)$ a context.
Closing $\mathcal{G}$ with $\styledp{\kappa}$ gives the utilities
\[
\aword{cl}_{\styledp{\kappa}}(\mathcal{G}_{\principaldp})(\stylefun{u}^*,\stylereq{v})\coloneqq\bigvee_{\funel\in\funsp,\ \resel\in\ressp}\mathcal{G}_{\principaldp}(\tup{\funel,\stylefun{u}}^*,\tup{\resel,\stylereq{v}})\wedge\styledp{\kappa}(\resel^*,\funel),\qquad
\stylemaps{J}^{\styledp{\kappa}}_k(\principaldp)\coloneqq\aword{cl}_{\styledp{\kappa}}(\mathcal{G}_{\principaldp})|_{U_k,V_k}.
\]
The open game $\ogfunctor(\mathcal{G})\colon\funsp\to\ressp$ has the strategy profiles $\strategies$, the labelling $\principaldp\mapsto\mathcal{G}_{\principaldp}|_{\emptyset,\emptyset}$, and the winning relation
\[
|\ogfunctor(\mathcal{G})|^{\principaldp}_{\styledp{\kappa}}\iff\forall\,k\in\players_{\mathcal{G}}:\ \stylemaps{J}^{\styledp{\kappa}}_k(\principaldp)\neq\bot\ \wedge\ \nexists\,\principaldp'_k\in\strategiesk:\ \stylemaps{J}^{\styledp{\kappa}}_k(\principaldp'_k,\principaldp_{-k})\succ\stylemaps{J}^{\styledp{\kappa}}_k(\principaldp).
\]
\end{definition}

So a profile wins in a context if it is feasible in that context and no player has a strictly better deviation against the rest of the system.

\begin{theorem}[SDCS problems are open games]
\label{thm:sdcs_open_games}
The following hold.
\begin{itemize}
\item[(i)] $\ogfunctor\colon\SDCScat\to\OGcat$ is a strict symmetric monoidal functor, up to the canonical bijections of the strategy profiles.
\item[(ii)] If $\players_{\mathcal{G}}=\emptyset$, then $\ogfunctor(\mathcal{G})$ is the zero-player open game of $\mathcal{G}_{\bullet}|_{\emptyset,\emptyset}$.
\item[(iii)] If $\mathcal{G}\colon\one\to\one$ has a player or a feasible profile, then the profiles that win in the context $\mathrm{id}_{\one}$ are the equilibria: $\{\principaldp\in\strategies\mid|\ogfunctor(\mathcal{G})|^{\principaldp}_{\mathrm{id}_{\one}}\}=\equilibria_{\mathcal{G}}$.
\end{itemize}
\end{theorem}

\begin{proof}[Proof of Theorem~\ref{thm:sdcs_open_games}]\hfill\\
(i) Let $\mathcal{G}\colon\funsp\to\ressp$, $\mathcal{H}\colon\ressp\to\genericressp{T}$, $\tup{\principaldp,\principaldp'}\in\strategies_{\mathcal{G}}\times\strategies_{\mathcal{H}}$, $\styledp{\kappa}\in\DP(\genericressp{T},\funsp)$, $\bar{\mathcal{G}}_{\principaldp}\coloneqq\mathcal{G}_{\principaldp}|_{\emptyset,\emptyset}$ and $\bar{\mathcal{H}}_{\principaldp'}\coloneqq\mathcal{H}_{\principaldp'}|_{\emptyset,\emptyset}$.
By Proposition~\ref{prop:forget_one}~(i), the labelling of $\ogfunctor(\mathcal{G}\dpthen\mathcal{H})$ at $\tup{\principaldp,\principaldp'}$ is $\bar{\mathcal{G}}_{\principaldp}\dpthen\bar{\mathcal{H}}_{\principaldp'}$.
For $k\in\players_{\mathcal{G}}$, $U_k\subseteq A_{\mathcal{G}}$ and $V_k\subseteq B_{\mathcal{G}}$, so the marginal also joins over all the utility components of $\mathcal{H}$.
For $\stylefun{u}\in\Uposet_k$ and $\stylereq{v}\in\Vposet_k$, let $\bar{\stylefun{u}}$ range over the elements of $\Uposet_{\mathcal{G}}$ with the values $\stylefun{u}$ at $U_k$, and $\bar{\stylereq{v}}$ over those of $\Vposet_{\mathcal{G}}$ with the values $\stylereq{v}$ at $V_k$.
As $\wedge$ distributes over $\bigvee$,
\[
\aword{cl}_{\styledp{\kappa}}\big((\mathcal{G}\dpthen\mathcal{H})_{\tup{\principaldp,\principaldp'}}\big)|_{U_k,V_k}(\stylefun{u}^*,\stylereq{v})
=\bigvee_{\bar{\stylefun{u}},\bar{\stylereq{v}}}\ \bigvee_{\funel,\resel}\mathcal{G}_{\principaldp}(\tup{\funel,\bar{\stylefun{u}}}^*,\tup{\resel,\bar{\stylereq{v}}})\wedge\bigvee_{\stylereq{t}}\bar{\mathcal{H}}_{\principaldp'}(\resel^*,\stylereq{t})\wedge\styledp{\kappa}(\stylereq{t}^*,\funel)
\]
and
\[
\bigvee_{\stylereq{t}}\bar{\mathcal{H}}_{\principaldp'}(\resel^*,\stylereq{t})\wedge\styledp{\kappa}(\stylereq{t}^*,\funel)=(\bar{\mathcal{H}}_{\principaldp'}\dpthen\styledp{\kappa})(\resel^*,\funel),
\]
so we have
\[
\aword{cl}_{\styledp{\kappa}}\big((\mathcal{G}\dpthen\mathcal{H})_{\tup{\principaldp,\principaldp'}}\big)|_{U_k,V_k}=\aword{cl}_{\bar{\mathcal{H}}_{\principaldp'}\dpthen\styledp{\kappa}}(\mathcal{G}_{\principaldp})|_{U_k,V_k}.
\]
For $k\in\players_{\mathcal{H}}$, the join over $\funel$ gives $\bigvee_{\funel}\styledp{\kappa}(\stylereq{t}^*,\funel)\wedge\bar{\mathcal{G}}_{\principaldp}(\funel^*,\resel)=(\styledp{\kappa}\dpthen\bar{\mathcal{G}}_{\principaldp})(\stylereq{t}^*,\resel)$ in the same way, so
\[
\aword{cl}_{\styledp{\kappa}}\big((\mathcal{G}\dpthen\mathcal{H})_{\tup{\principaldp,\principaldp'}}\big)|_{U_k,V_k}=\aword{cl}_{\styledp{\kappa}\dpthen\bar{\mathcal{G}}_{\principaldp}}(\mathcal{H}_{\principaldp'})|_{U_k,V_k}.
\]
These equalities hold for every strategy of player $k$, so the clause of $k$ in the winning relation of $\ogfunctor(\mathcal{G}\dpthen\mathcal{H})$ at $\styledp{\kappa}$ is the clause of $k$ in that of $\ogfunctor(\mathcal{G})$ at $\bar{\mathcal{H}}_{\principaldp'}\dpthen\styledp{\kappa}$, or of $\ogfunctor(\mathcal{H})$ at $\styledp{\kappa}\dpthen\bar{\mathcal{G}}_{\principaldp}$.
So, by Definition~\ref{def:open_games},
\[
|\ogfunctor(\mathcal{G}\dpthen\mathcal{H})|^{\tup{\principaldp,\principaldp'}}_{\styledp{\kappa}}\iff|\ogfunctor(\mathcal{G})|^{\principaldp}_{\bar{\mathcal{H}}_{\principaldp'}\dpthen\styledp{\kappa}}\wedge|\ogfunctor(\mathcal{H})|^{\principaldp'}_{\styledp{\kappa}\dpthen\bar{\mathcal{G}}_{\principaldp}}\iff|\ogfunctor(\mathcal{G})\dpthen\ogfunctor(\mathcal{H})|^{\tup{\principaldp,\principaldp'}}_{\styledp{\kappa}}.
\]
The same argument, with the contexts $\bar{\mathcal{H}}_{\principaldp'}/\styledp{\kappa}$ and $\bar{\mathcal{G}}_{\principaldp}\backslash\styledp{\kappa}$, gives $\ogfunctor(\mathcal{G}\otimes\mathcal{H})=\ogfunctor(\mathcal{G})\otimes\ogfunctor(\mathcal{H})$.
The identities and the symmetries of $\SDCScat$ have no players, so, by (ii), $\ogfunctor$ maps them to the zero-player open games of the identities and the symmetries of $\DP$, which are those of $\OGcat$ \cite[Proposition~7]{hedges2023_semantics}.
Identified problems give open games whose profiles correspond by a bijection that keeps the labelling and the winning relation, so $\ogfunctor$ is defined on $\SDCScat$.

\bigskip
\noindent(ii) If $\players_{\mathcal{G}}=\emptyset$, then $\strategies=\{\bullet\}$, and the condition $\forall\,k\in\players_{\mathcal{G}}$ holds in every context.

\bigskip
\noindent(iii) Let $\principaldp\in\strategies$.
As $\aword{cl}_{\mathrm{id}_{\one}}(\mathcal{G}_{\principaldp})=\mathcal{G}_{\principaldp}$, $\stylemaps{J}^{\mathrm{id}_{\one}}_k=\stylemaps{J}^{\mathcal{G}}_k$ $\forall\,k\in\players_{\mathcal{G}}$.
If $\players_{\mathcal{G}}=\emptyset$, then $\Phi_{\mathcal{G}}\neq\emptyset$ by the hypothesis, so $\strategies=\{\bullet\}=\Phi_{\mathcal{G}}=\equilibria_{\mathcal{G}}$, and $\bullet$ wins.
Otherwise:
\begin{itemize}
\item $\stylemaps{J}^{\mathcal{G}}_k(\principaldp)\neq\bot$ $\forall\,k\in\players_{\mathcal{G}}$ if and only if $\principaldp\in\Phi_{\mathcal{G}}$, as the marginal is a join;
\item $\stylemaps{J}^{\mathcal{G}}_k(\principaldp'_k,\principaldp_{-k})\succ\stylemaps{J}^{\mathcal{G}}_k(\principaldp)\neq\bot$ implies $\stylemaps{J}^{\mathcal{G}}_k(\principaldp'_k,\principaldp_{-k})\neq\bot$, so $\tup{\principaldp'_k,\principaldp_{-k}}\in\Phi_{\mathcal{G}}$.
\end{itemize}
Therefore $\{\principaldp\in\strategies\mid|\ogfunctor(\mathcal{G})|^{\principaldp}_{\mathrm{id}_{\one}}\}=\equilibria_{\mathcal{G}}$, by Definition~\ref{def:closed_sdcs}.
\end{proof}

\begin{corollary}[Equilibria and query as winning profiles]
\label{cor:equilibria_query_open_games}
$\equilibria$ and $\resultquery$ are the profiles that win, in the context $\mathrm{id}_{\one}$, the open games $\ogfunctor(\mathcal{G}_{\feasibledp})$ and $\ogfunctor(!_*\mathcal{G}_{\feasibledp})$, respectively.
\end{corollary}

So $\equilibria$ and $\resultquery$ come from the same play: $\equilibria$ with one player per owner, and $\resultquery$ with all the players merged into one.

\begin{figure}[ht]
\centering
\includegraphics[width=\linewidth]{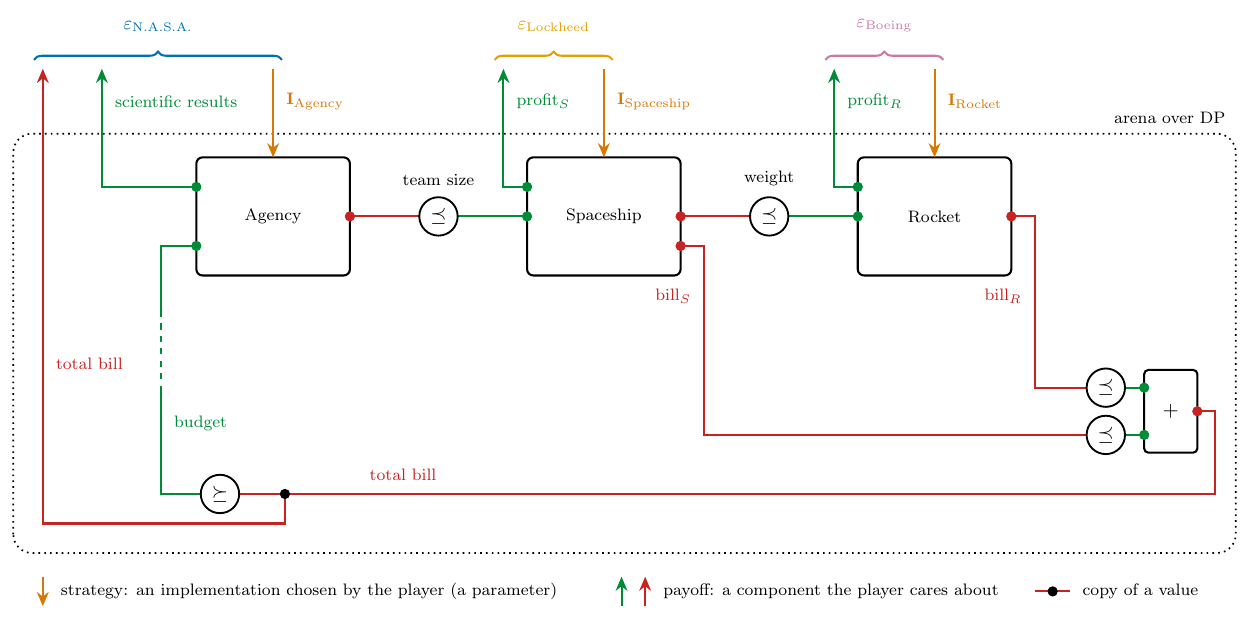}
\caption{The open game $\ogfunctor(\mathcal{G}_{\feasibledp})$ associated with the space mission of Figure~\ref{fig:intro_sdcs}, drawn in the style of \cite[p.~227]{capucci2022_translating}.
The $\stylereq{\text{total bill}}$ stands for the two bills of the workaround of Section~\ref{sec:case_study_1}.
The arena is the MCD diagram; the strategies enter it as parameters, and the payoffs are copies of the components that each player cares about.
The brace of player $k$ is its selection function $\stylemaps{\varepsilon}_k$, which returns the maximal feasible responses of $k$, as in the winning relation of Definition~\ref{def:og_functor}.}
\label{fig:space_mission_open_game}
\end{figure}

Figure~\ref{fig:space_mission_open_game} shows the open game $\ogfunctor(\mathcal{G}_{\feasibledp})$ associated with the space mission of Figure~\ref{fig:intro_sdcs}.

\section{Validation case studies}
\label{sec:case_studies}

We validate the results of Section \ref{sec:SDCS} through two case studies.
Both concern the design of a space mission.
We will show that the framework works both in the case of full complementarity among the players (Section~\ref{sec:case_study_1}) and in the case in which some players can substitute each other in the design (Section~\ref{sec:case_study_2}).

\subsection{Case study 1: space mission}
\label{sec:case_study_1}

\begin{figure}[h]
\centering
\includegraphics[width=\linewidth]{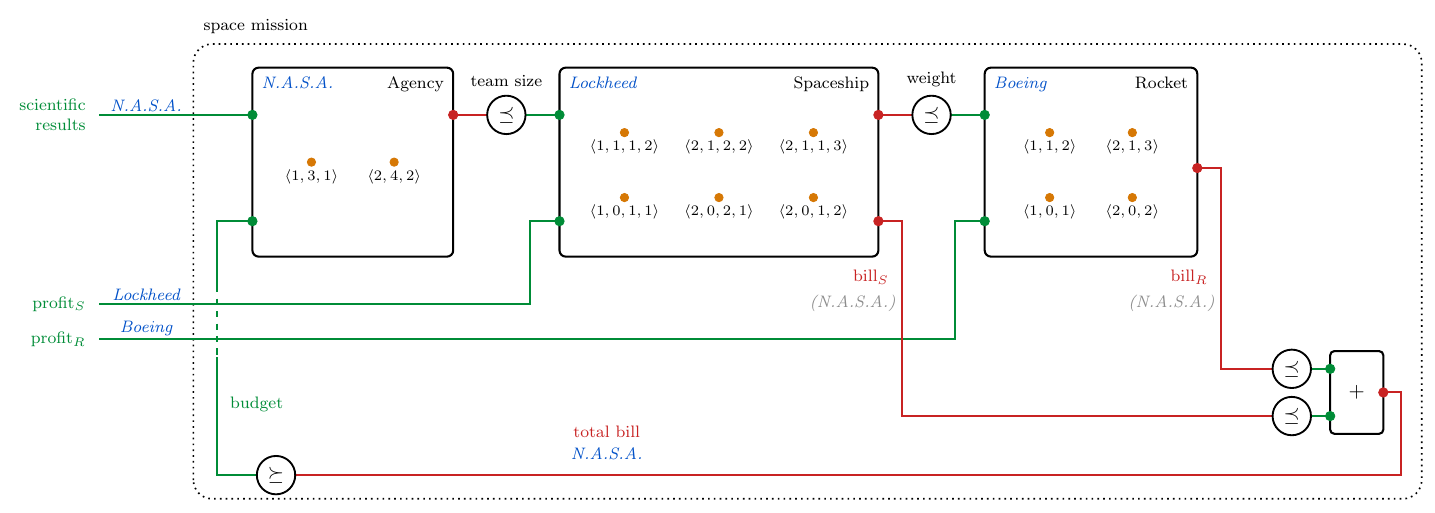}
\caption{The space mission SDCS problem.
Each box shows the catalogue of the player's maximal implementations. The strategies of each player are all the implementations below them.
A blue name on an edge tells the player whose utility contains that component.
The $\stylereq{\text{total bill}}$ is a component of the trivial sum box, so the theory does not cover this case.
As a workaround, the utility of \player{N.A.S.A.} contains the two bills instead (shown by grey names in brackets), and the solutions are then filtered by the total bill after the computations.}
\label{fig:space_mission_bills}
\end{figure}

The SDCS problem is drawn in Figure \ref{fig:space_mission_bills} and consists of the co-design of a space mission.
There are three main subsystems to design: the space agency and the space vehicle, constituted by a spaceship and a rocket.
The design is not implemented by a central authority but split among three agents: \player{N.A.S.A.}, \player{Lockheed}, and \player{Boeing}, each one having the competences to deliver a subsystem.
Each box reports in blue the name of the player designing it and in black the name of the box itself.
The orange dots within them represent the catalogue made available by each player.
The implementations of each box are all the points below its catalogue entries, in the discretisation fixed below: a box can always provide less or require more than an entry.
So the dots of each box $i$ are its maximal implementations, the elements of $M_{\feasibledp_i}$.
The design of such catalogues is out of the scope of this work, as it falls in the category of R\&D problems mentioned in Section \ref{sec:introduction}.

\player{N.A.S.A.} has a bi-dimensional utility, the maximisation of $\stylefun{\text{scientific results}}$ while minimising the $\stylereq{\text{total bill}}$.
\player{Lockheed} and \player{Boeing} want to maximise their profits.
The formalism developed in Definition~\ref{def:codesign_game} allows utility components only on the boxes of the players.
This can be easily worked around by having \player{N.A.S.A.} minimise both $\stylereq{\text{bill}_\stylereq{S}}$ and $\stylereq{\text{bill}_\stylereq{R}}$.
Then, we filter the SDCS problem solutions by the sum of the bills.
The tables of this section, their utility classes and the runs of the solver use the utility of \player{N.A.S.A.} after this filter, $\tup{\stylefun{\text{scientific results}},\stylereq{\text{total bill}}}$.

As anticipated, the SDCS problem does not satisfy condition \wcompatibility.
\player{Lockheed} and \player{Boeing} want to increase their profit, which necessarily raises their bills.
This is against the interests of \player{N.A.S.A.}, which wants to keep the $\stylereq{\text{total bill}}$ low.
Thus, ${<_{\stylemaps{\pi}_{\text{Lockheed}}}}\cap(\Phi\cap M_{\feasibledp})^2\not\subseteq{\lesssim_{\stylemaps{\tau}_{\text{Lockheed}}}}$.
For the same reason, the rise of the bills limits \player{N.A.S.A.}'s feasible actions.
So, ${<_{\stylemaps{\pi}_{\text{Lockheed}}}}\cap(\Phi\cap M_{\feasibledp})^2\not\subseteq{\lesssim_{C_{\text{Lockheed}}}}$ too.

On the other hand, $\stylefun{\text{budget}}$ is a filler for the only two externality components $\stylereq{\text{bill}}_{\stylereq{S}}$ and $\stylereq{\text{bill}}_{\stylereq{R}}$.
The link through which the filling takes place is the sum box.
Moreover, each player is linked  with no more than one externality component.
Assuming that the requirement and functionality posets along each edge are the same, e.g., bounded real values, then condition \pfcompatibility holds.
Thus, we can expect that $\equalitycondition$ holds and that the MCDP library, followed by a minimisation map, returns a maximal equilibrium for each utility class of $\maxequilibria$ (Theorem~\ref{thm:library_retrieval}).
For the sake of readability, we will impose that the implementations of all the boxes take integer values, between $0$ and the largest value of each quantity in the catalogues.
This choice does not affect the generality of the presentation.

We summarise the result of the study in Table~\ref{tab:validation_bills_equilibria}.
The set $\equilibria$ contains the $10$ equilibria of the game, while $\resultquery$ has $12$ profiles.
Both are computed by brute force.
As expected, $\equalitycondition$ holds.
Furthermore, the MCDP solver identifies $6$ out of the $9$ maximal equilibria, one for each utility class.
This is in line with the results of Section \ref{sec:how_to_retrieve_maximal_equilibria}.

\begin{table}[h]
\centering
\small
\setlength{\tabcolsep}{4pt}
\renewcommand{\arraystretch}{1.2}
\newcommand{\bandmark}[1]{\makebox[1.2em]{\tikz[remember picture,overlay]\coordinate (#1);}}
\begin{tabular}{@{}c@{\hspace{2pt}}c@{\hspace{2pt}}c@{\hspace{6pt}}ccccccc}
\hline
 & & & Agency & Spaceship & Rocket & $\stylemaps{J}_{\text{N.A.S.A.}}$ & $\stylemaps{J}_{\text{Lockheed}}$ & $\stylemaps{J}_{\text{Boeing}}$ & $\maxequilibria$ \\
 & & & $\tup{\stylefun{\text{sr}},\stylefun{\text{bu}},\stylereq{\text{ts}}}$ & $\tup{\stylefun{\text{ts}},\stylefun{\text{p}},\stylereq{\text{w}},\stylereq{\text{b}}}$ & $\tup{\stylefun{\text{w}},\stylefun{\text{p}},\stylereq{\text{b}}}$ & $\tup{\stylefun{\text{sr}},\stylereq{\text{tb}}}$ & $\stylefun{\text{p}}_S$ & $\stylefun{\text{p}}_R$ & \\
\hline
 & \bandmark{billsQtop} &  & $\tup{2,4,2}$ & $\tup{2,0,1,2}$ & $\tup{1,0,1}$ & $\tup{2,3}$ & $0$ & $0$ & $\times$ \\
 &  &  & $\tup{2,4,2}$ & $\tup{2,0,2,1}$ & $\tup{2,0,2}$ & $\tup{2,3}$ & $0$ & $0$ & $\times$ \\
 &  &  & $\tup{1,3,1}$ & $\tup{1,0,1,1}$ & $\tup{1,0,1}$ & $\tup{1,2}$ & $0$ & $0$ & $\times$ \\
\bandmark{billsStop} &  & \bandmark{billsEtop} & $\tup{2,3,2}$ & $\tup{2,0,1,2}$ & $\tup{1,0,1}$ & $\tup{2,3}$ & $0$ & $0$ & $\checkmark$ \\
 &  &  & $\tup{2,4,2}$ & $\tup{2,1,2,2}$ & $\tup{2,0,2}$ & $\tup{2,4}$ & $1$ & $0$ & $\checkmark$ \\
 &  &  & $\tup{2,4,2}$ & $\tup{2,0,1,2}$ & $\tup{1,1,2}$ & $\tup{2,4}$ & $0$ & $1$ & $\checkmark$ \\
 &  &  & $\tup{1,2,1}$ & $\tup{1,0,1,1}$ & $\tup{1,0,1}$ & $\tup{1,2}$ & $0$ & $0$ & $\checkmark$ \\
 &  &  & $\tup{1,3,1}$ & $\tup{1,1,1,2}$ & $\tup{1,0,1}$ & $\tup{1,3}$ & $1$ & $0$ & $\checkmark$ \\
\bandmark{billsSbot} &  &  & $\tup{1,3,1}$ & $\tup{1,0,1,1}$ & $\tup{1,1,2}$ & $\tup{1,3}$ & $0$ & $1$ & $\checkmark$ \\
 &  &  & $\tup{2,3,2}$ & $\tup{2,0,2,1}$ & $\tup{2,0,2}$ & $\tup{2,3}$ & $0$ & $0$ & $\checkmark$ \\
 &  &  & $\tup{2,4,2}$ & $\tup{2,1,1,3}$ & $\tup{1,0,1}$ & $\tup{2,4}$ & $1$ & $0$ & $\checkmark$ \\
 & \bandmark{billsQbot} &  & $\tup{2,4,2}$ & $\tup{2,0,2,1}$ & $\tup{2,1,3}$ & $\tup{2,4}$ & $0$ & $1$ & $\checkmark$ \\
 &  & \bandmark{billsEbot} & $\tup{1,3,1}$ & $\tup{1,0,2,1}$ & $\tup{2,0,2}$ & $\tup{1,3}$ & $0$ & $0$ & $\times$ \\
\hline
\end{tabular}%
\begin{tikzpicture}[remember picture,overlay]
\foreach \t/\b/\s/\col in {billsQtop/billsQbot/\resultquery/bandQ, billsEtop/billsEbot/\equilibria/bandE}{
  \fill[fill=\col,rounded corners=2pt] ([xshift=-0.6em,yshift=9pt]\t) rectangle ([xshift=0.6em,yshift=-3.3pt]\b);
  \path ([yshift=9pt]\t) -- ([yshift=-3.3pt]\b) node[midway] {$\s$};
}
\fill[fill=bandS,rounded corners=2pt] ([xshift=-0.6em,yshift=9pt]billsStop) rectangle ([xshift=0.6em,yshift=-3.3pt]billsSbot);
\path ([yshift=9pt]billsStop) -- ([yshift=-3.3pt]billsSbot) node[midway,rotate=90] {solver};
\end{tikzpicture}
\caption{Profile and utilities for each equilibrium (band $\equilibria$), Pareto-efficient profile (band $\resultquery$), and solution found by the MCDP solver, followed by a minimisation map, of the game of Figure~\ref{fig:space_mission_bills}. sr: scientific results; bu: budget; ts: team size; p: profit; w: weight; b: bill; tb: total bill.}
\label{tab:validation_bills_equilibria}
\end{table}

\subsection{Case study 2: competing rocket makers}
\label{sec:case_study_2}

\begin{figure}[h]
\centering
\includegraphics[width=\linewidth]{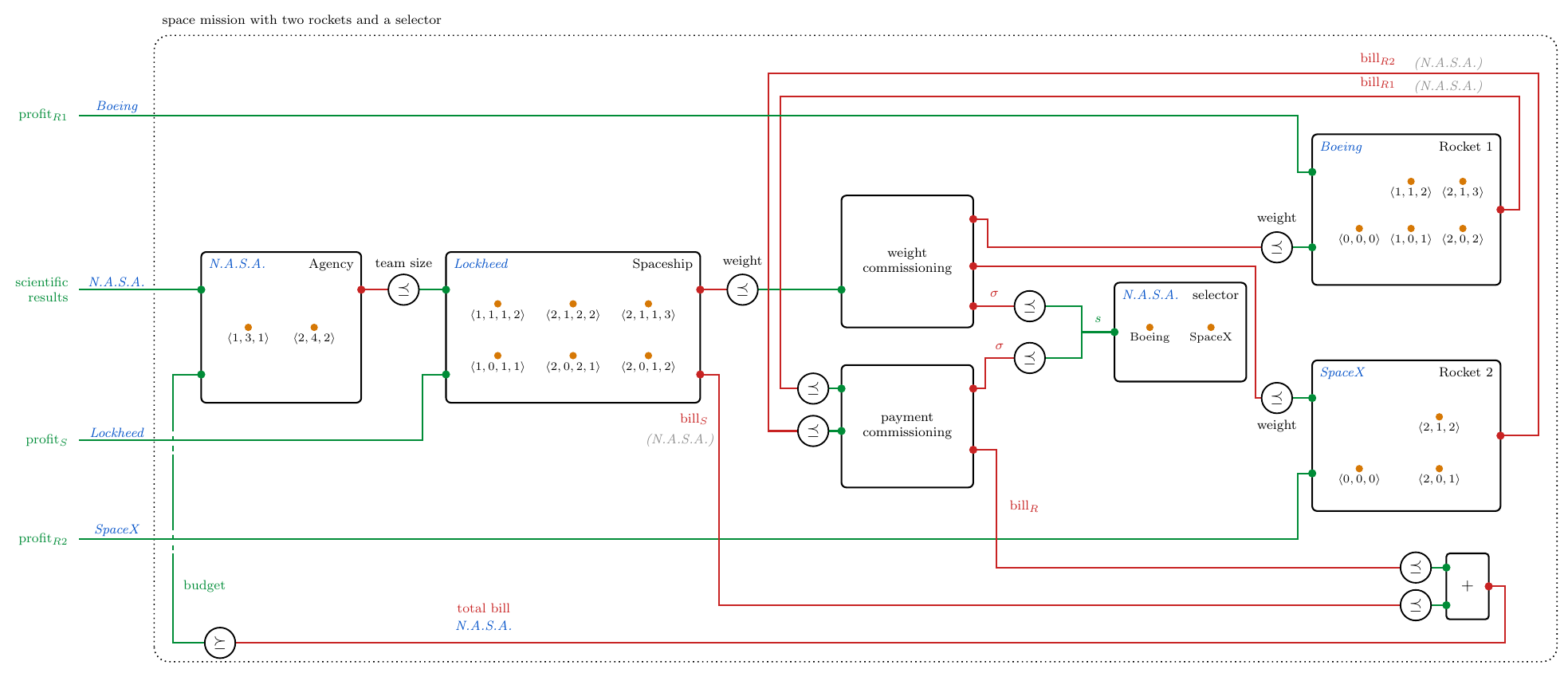}
\caption{The space mission SDCS problem of Figure~\ref{fig:space_mission_bills} with two companies competing for the design of the rocket: \player{Boeing} and \player{SpaceX}.
The same notation as before applies.
\player{N.A.S.A.} controls two boxes, the \boxname{Agency} and the \boxname{selector}, which allows commissioning according to the lower price offered by the companies.
The \boxname{weight commissioning} and \boxname{payment commissioning} are trivial boxes that enable the commissioning.
Condition \pfcompatibility holds for this problem.}
\label{fig:space_mission_selector}
\end{figure}

In Figure \ref{fig:space_mission_selector}, we present an extended version of the SDCS problem in Figure \ref{fig:space_mission_bills}.
Here, we allow for two companies, \player{Boeing} and \player{SpaceX}, competing for the commissioning of the design of the rocket.
This serves to show that the formalism is general enough to model substitutability of subsystem designs.
The choice of the commissioning is represented by a new box assigned to \player{N.A.S.A.}, the \boxname{selector}, which allows \player{N.A.S.A.} to opt for the cheaper offer.
Thus, the study will also show the case in which a player controls more than one box.

We added two trivial boxes in order to link the company selection and the actual commissioning.
We called them \boxname{weight commissioning} and \boxname{payment commissioning}.
The first one models the request for the spaceship weight to a company, while the second selects the bill to pay.
The implementation of the two commissioning boxes follows.
Let $\makesymbolpos{W}$ be the weight poset, $\makesymbolpos{B}$ the bill poset, and $\makesymbolpos{S}$ the selector poset $\{\bot,\text{Boeing},\text{SpaceX},\top\}$ where $\text{Boeing} \| \text{SpaceX}$.
Let also $I\coloneqq\{\text{Boeing},\text{SpaceX}\}$.
Then, the \boxname{weight commissioning} DP $\styledp{\mathbf{w}}\in\DP(\genericfunsp{W},\genericressp{W}\times\genericressp{W}\times\genericressp{S})$ is
\[
\styledp{\mathbf{w}}(\stylefun{w};\,\stylereq{w}_{\text{Boeing}},\stylereq{w}_{\text{SpaceX}},\stylereq{\sigma})=\top_{\Bool}\;:\Longleftrightarrow\;\stylefun{w}\preceq\sum_{i\in I}\mathds{1}[i\preceq\stylereq{\sigma}]\,\stylereq{w}_i,
\]
while the \boxname{payment commissioning} DP $\styledp{\mathbf{p}}\in\DP(\genericfunsp{B}\times\genericfunsp{B},\genericressp{B}\times\genericressp{S})$ is
\[
\styledp{\mathbf{p}}(\stylefun{b}_{\text{Boeing}},\stylefun{b}_{\text{SpaceX}};\,\stylereq{\text{bill}}_R,\stylereq{\sigma})=\top_{\Bool}\;:\Longleftrightarrow\;\sum_{i\in I}\stylefun{b}_i\preceq\stylereq{\text{bill}}_R\ \text{and}\ \stylefun{b}_i=0\ \ \forall\,i\in I\colon i\not\preceq\stylereq{\sigma}.
\]
Their implementations are their minimal feasible points in $\funsp^{\op}\times\ressp$, which form an antichain, so the two boxes are trivial DPIs.

As for the previous SDCS problem and for the same reasons, condition \wcompatibility does not hold while \pfcompatibility does.
We report the results of the study in Table \ref{tab:validation_selector_equilibria}.
There are a total of 29 equilibria, while the query $\resultquery$ returns $11$ profiles (not all of them equilibria).
The solver identifies $6$ out of the $7$ maximal equilibria since all but one belong to different utility classes.
Among the $7$ maximal equilibria, $4$ commission the rocket to \player{SpaceX} and $3$ to \player{Boeing}. 

\begin{table}[!htbp]
\centering
\small
\setlength{\tabcolsep}{3pt}
\renewcommand{\arraystretch}{1.2}
\newcommand{\bandmark}[1]{\makebox[1.2em]{\tikz[remember picture,overlay]\coordinate (#1);}}
\begin{tabular}{@{}c@{\hspace{2pt}}c@{\hspace{2pt}}c@{\hspace{6pt}}cccccccccc}
\hline
 & & & Agency & selector & Spaceship & Rocket~1 & Rocket~2 & $\stylemaps{J}_{\text{N.A.S.A.}}$ & $\stylemaps{J}_{\text{Lockheed}}$ & $\stylemaps{J}_{\text{Boeing}}$ & $\stylemaps{J}_{\text{SpaceX}}$ & $\maxequilibria$ \\
 & & & $\tup{\stylefun{\text{sr}},\stylefun{\text{bu}},\stylereq{\text{ts}}}$ & $\stylefun{s}$ & $\tup{\stylefun{\text{ts}},\stylefun{\text{p}},\stylereq{\text{w}},\stylereq{\text{b}}}$ & $\tup{\stylefun{\text{w}},\stylefun{\text{p}},\stylereq{\text{b}}}$ & $\tup{\stylefun{\text{w}},\stylefun{\text{p}},\stylereq{\text{b}}}$ & $\tup{\stylefun{\text{sr}},\stylereq{\text{tb}}}$ & $\stylefun{\text{p}}_S$ & $\stylefun{\text{p}}_{R1}$ & $\stylefun{\text{p}}_{R2}$ & \\
\hline
 & \bandmark{selQtop} &  & $\tup{2,3,2}$ & SpaceX & $\tup{2,0,2,1}$ & $\tup{0,0,0}$ & $\tup{2,0,1}$ & $\tup{2,2}$ & $0$ & $0$ & $0$ & $\times$ \\
 &  &  & $\tup{2,4,2}$ & SpaceX & $\tup{2,0,2,1}$ & $\tup{0,0,0}$ & $\tup{2,0,1}$ & $\tup{2,2}$ & $0$ & $0$ & $0$ & $\times$ \\
 &  &  & $\tup{2,4,2}$ & SpaceX & $\tup{2,0,2,1}$ & $\tup{0,0,0}$ & $\tup{2,1,2}$ & $\tup{2,3}$ & $0$ & $0$ & $1$ & $\times$ \\
 &  &  & $\tup{2,4,2}$ & SpaceX & $\tup{2,1,2,2}$ & $\tup{0,0,0}$ & $\tup{2,0,1}$ & $\tup{2,3}$ & $1$ & $0$ & $0$ & $\times$ \\
\bandmark{selStop} &  & \bandmark{selEtop} & $\tup{2,4,2}$ & Boeing & $\tup{2,0,1,2}$ & $\tup{1,1,2}$ & $\tup{0,0,0}$ & $\tup{2,4}$ & $0$ & $1$ & $0$ & $\checkmark$ \\
 &  &  & $\tup{1,3,1}$ & Boeing & $\tup{1,0,1,1}$ & $\tup{1,1,2}$ & $\tup{0,0,0}$ & $\tup{1,3}$ & $0$ & $1$ & $0$ & $\checkmark$ \\
 &  &  & $\tup{2,2,2}$ & SpaceX & $\tup{2,0,2,1}$ & $\tup{0,0,0}$ & $\tup{2,0,1}$ & $\tup{2,2}$ & $0$ & $0$ & $0$ & $\checkmark$ \\
 &  &  & $\tup{2,3,2}$ & SpaceX & $\tup{2,0,2,1}$ & $\tup{0,0,0}$ & $\tup{2,1,2}$ & $\tup{2,3}$ & $0$ & $0$ & $1$ & $\checkmark$ \\
 &  &  & $\tup{2,3,2}$ & SpaceX & $\tup{2,1,2,2}$ & $\tup{0,0,0}$ & $\tup{2,0,1}$ & $\tup{2,3}$ & $1$ & $0$ & $0$ & $\checkmark$ \\
\bandmark{selSbot} &  &  & $\tup{2,4,2}$ & SpaceX & $\tup{2,1,2,2}$ & $\tup{0,0,0}$ & $\tup{2,1,2}$ & $\tup{2,4}$ & $1$ & $0$ & $1$ & $\checkmark$ \\
 & \bandmark{selQbot} &  & $\tup{2,4,2}$ & Boeing & $\tup{2,0,2,1}$ & $\tup{2,1,3}$ & $\tup{0,0,0}$ & $\tup{2,4}$ & $0$ & $1$ & $0$ & $\checkmark$ \\
 &  &  & $\tup{2,3,2}$ & Boeing & $\tup{2,0,1,2}$ & $\tup{1,0,1}$ & $\tup{0,0,0}$ & $\tup{2,3}$ & $0$ & $0$ & $0$ & $\times$ \\
 &  &  & $\tup{2,3,2}$ & Boeing & $\tup{2,0,2,1}$ & $\tup{2,0,2}$ & $\tup{0,0,0}$ & $\tup{2,3}$ & $0$ & $0$ & $0$ & $\times$ \\
 &  &  & $\tup{2,4,2}$ & Boeing & $\tup{2,1,1,3}$ & $\tup{1,0,1}$ & $\tup{0,0,0}$ & $\tup{2,4}$ & $1$ & $0$ & $0$ & $\times$ \\
 &  &  & $\tup{2,4,2}$ & Boeing & $\tup{2,1,2,2}$ & $\tup{2,0,2}$ & $\tup{0,0,0}$ & $\tup{2,4}$ & $1$ & $0$ & $0$ & $\times$ \\
 &  &  & $\tup{1,2,1}$ & Boeing & $\tup{1,0,1,1}$ & $\tup{1,0,1}$ & $\tup{0,0,0}$ & $\tup{1,2}$ & $0$ & $0$ & $0$ & $\times$ \\
 &  &  & $\tup{1,3,1}$ & Boeing & $\tup{1,0,2,1}$ & $\tup{2,0,2}$ & $\tup{0,0,0}$ & $\tup{1,3}$ & $0$ & $0$ & $0$ & $\times$ \\
 &  &  & $\tup{1,3,1}$ & Boeing & $\tup{1,1,1,2}$ & $\tup{1,0,1}$ & $\tup{0,0,0}$ & $\tup{1,3}$ & $1$ & $0$ & $0$ & $\times$ \\
 &  &  & $\tup{2,3,2}$ & SpaceX & $\tup{2,0,1,2}$ & $\tup{0,0,0}$ & $\tup{1,0,1}$ & $\tup{2,3}$ & $0$ & $0$ & $0$ & $\times$ \\
 &  &  & $\tup{2,4,2}$ & SpaceX & $\tup{2,0,1,2}$ & $\tup{0,0,0}$ & $\tup{1,1,2}$ & $\tup{2,4}$ & $0$ & $0$ & $1$ & $\times$ \\
 &  &  & $\tup{2,4,2}$ & SpaceX & $\tup{2,0,2,1}$ & $\tup{0,0,0}$ & $\tup{2,1,3}$ & $\tup{2,4}$ & $0$ & $0$ & $1$ & $\times$ \\
 &  &  & $\tup{2,4,2}$ & SpaceX & $\tup{2,1,1,3}$ & $\tup{0,0,0}$ & $\tup{1,0,1}$ & $\tup{2,4}$ & $1$ & $0$ & $0$ & $\times$ \\
 &  &  & $\tup{2,4,2}$ & SpaceX & $\tup{2,1,1,3}$ & $\tup{0,0,0}$ & $\tup{2,0,1}$ & $\tup{2,4}$ & $1$ & $0$ & $0$ & $\times$ \\
 &  &  & $\tup{2,4,2}$ & SpaceX & $\tup{2,1,2,3}$ & $\tup{0,0,0}$ & $\tup{2,0,1}$ & $\tup{2,4}$ & $1$ & $0$ & $0$ & $\times$ \\
 &  &  & $\tup{1,2,1}$ & SpaceX & $\tup{1,0,1,1}$ & $\tup{0,0,0}$ & $\tup{1,0,1}$ & $\tup{1,2}$ & $0$ & $0$ & $0$ & $\times$ \\
 &  &  & $\tup{1,2,1}$ & SpaceX & $\tup{1,0,1,1}$ & $\tup{0,0,0}$ & $\tup{2,0,1}$ & $\tup{1,2}$ & $0$ & $0$ & $0$ & $\times$ \\
 &  &  & $\tup{1,2,1}$ & SpaceX & $\tup{1,0,2,1}$ & $\tup{0,0,0}$ & $\tup{2,0,1}$ & $\tup{1,2}$ & $0$ & $0$ & $0$ & $\times$ \\
 &  &  & $\tup{1,3,1}$ & SpaceX & $\tup{1,0,1,1}$ & $\tup{0,0,0}$ & $\tup{1,1,2}$ & $\tup{1,3}$ & $0$ & $0$ & $1$ & $\times$ \\
 &  &  & $\tup{1,3,1}$ & SpaceX & $\tup{1,0,1,1}$ & $\tup{0,0,0}$ & $\tup{2,1,2}$ & $\tup{1,3}$ & $0$ & $0$ & $1$ & $\times$ \\
 &  &  & $\tup{1,3,1}$ & SpaceX & $\tup{1,0,2,1}$ & $\tup{0,0,0}$ & $\tup{2,1,2}$ & $\tup{1,3}$ & $0$ & $0$ & $1$ & $\times$ \\
 &  &  & $\tup{1,3,1}$ & SpaceX & $\tup{1,1,1,2}$ & $\tup{0,0,0}$ & $\tup{1,0,1}$ & $\tup{1,3}$ & $1$ & $0$ & $0$ & $\times$ \\
 &  &  & $\tup{1,3,1}$ & SpaceX & $\tup{1,1,1,2}$ & $\tup{0,0,0}$ & $\tup{2,0,1}$ & $\tup{1,3}$ & $1$ & $0$ & $0$ & $\times$ \\
 &  & \bandmark{selEbot} & $\tup{1,3,1}$ & SpaceX & $\tup{1,1,2,2}$ & $\tup{0,0,0}$ & $\tup{2,0,1}$ & $\tup{1,3}$ & $1$ & $0$ & $0$ & $\times$ \\
\hline
\end{tabular}%
\begin{tikzpicture}[remember picture,overlay]
\foreach \t/\b/\s/\col in {selQtop/selQbot/\resultquery/bandQ, selEtop/selEbot/\equilibria/bandE}{
  \fill[fill=\col,rounded corners=2pt] ([xshift=-0.6em,yshift=9pt]\t) rectangle ([xshift=0.6em,yshift=-3.3pt]\b);
  \path ([yshift=9pt]\t) -- ([yshift=-3.3pt]\b) node[midway] {$\s$};
}
\fill[fill=bandS,rounded corners=2pt] ([xshift=-0.6em,yshift=9pt]selStop) rectangle ([xshift=0.6em,yshift=-3.3pt]selSbot);
\path ([yshift=9pt]selStop) -- ([yshift=-3.3pt]selSbot) node[midway,rotate=90]{solver};
\end{tikzpicture}
\caption{Profile and utilities for each equilibrium (band $\equilibria$), Pareto-efficient profile (band $\resultquery$), and solution found by the MCDP solver, followed by a minimisation map, of the game of Figure~\ref{fig:space_mission_selector}. Abbreviations as in Table~\ref{tab:validation_bills_equilibria}.}
\label{tab:validation_selector_equilibria}
\end{table}

\section{Conclusions and future work}

In this paper, we introduced strategic interactions in monotone co-design problems.
We formalised them as SDCS problems, where the players design different subsystems of a common system.
Then, we showed that equilibria exist under the mild Assumption~\ref{ass:maximal}.
Moreover, the query of the maximal utility DPs, $\resultquery$, always contains maximal equilibria.
We gave two sufficient conditions, the weak compatibility condition \wcompatibility{} and the pinning-and-filling condition \pfcompatibility, under which $\resultquery$ contains all the maximal equilibria, i.e., $\equalitycondition$.
We proposed an algorithm, based on the MCDP library, that retrieves a maximal equilibrium for each utility class of $\maxequilibria$ under either condition.
We validated the results on two case studies on the design of a space mission, showing the applicability of our approach.
Finally, we gave a categorical construction of SDCS problems and proved that every SDCS problem is an open game with the same equilibria.

Several directions remain open.
First, we plan to find more general conditions under which $\equalitycondition$.
Second, we plan to design algorithms that compute the maximal equilibria when this equality does not hold.
Third, we want to study multi-level interactions, where some players are asked to commit to designs before the others.
Finally, we want to study other classes of strategic interactions in MCDPs, such as those we described in the introduction.

\appendix

\section{Proofs of the lemmas and corollaries}
\label{app:proofs}

\begin{proof}[Proof of Lemma~\ref{lem:potential_maxima_equilibria} {\cite[Proposition~2(i)]{park2015_incomplete}}]
Let $\principaldp\in\psi^{-1}\big(\Max\psi(\Phi)\big)$, $k\in\players$, $\principaldp'_{\ak}\in\Phi(\principaldp_{\alpha(-k)})$, and $\principaldp'\coloneqq\tup{\principaldp'_{\ak},\principaldp_{\alpha(-k)}}$.
Then:
\[
\psi(\principaldp')\in\psi(\Phi)\implies\psi(\principaldp')\nsucc\psi(\principaldp)\implies \stylemaps{J}_k(\principaldp')\nsucc \stylemaps{J}_k(\principaldp).
\]
Therefore $\principaldp\in\equilibria$.
\end{proof}

\begin{proof}[Proof of Corollary~\ref{cor:equilibria_maximal_implementations}]
By Assumption~\ref{ass:maximal}, $\exists\,w\in\Max\ownporti{\players}(\Phi)$ such that $\ownporti{\players}(\principaldp)\preceq w$.
By Proposition~\ref{prop:maximal_values_attained}, $\exists\,\principaldp^*\in\equilibria^{\max}\cap M_{\feasibledp}\subseteq\equilibria\cap M_{\feasibledp}$ such that $\ownporti{\players}(\principaldp^*)=w\succeq\ownporti{\players}(\principaldp)$.
\end{proof}

\begin{proof}[Proof of Lemma~\ref{lem:weak_compatibility_step}]
By monotonicity of $\stylemaps{\varphi}$ and $\extport$, $\forall\,k\in\players$, $\hat{\principaldp}\in\Phi$, $C_k(\principaldp_{\ak})\subseteq C_k(\hat{\principaldp}_{\ak})$ and $\extport(\principaldp)\preceq\extport(\hat{\principaldp})$.
Since $\testdp\notin\equilibria$, $\exists\,k\in\players$ and $\testdp'_{\ak}\in\Phi(\testdp_{\alpha(-k)})$ with $\stylemaps{J}_k(\testdp'_{\ak},\testdp_{\alpha(-k)})\succ \stylemaps{J}_k(\testdp)$.
By Assumption~\ref{ass:maximal}, $\exists\,\testdp''_{\ak}\in M_{\feasibledp_{\ak}}$ such that $\testdp'_{\ak}\preceq\testdp''_{\ak}$; let $\testdp''\coloneqq\tup{\testdp''_{\ak},\testdp_{\alpha(-k)}}\in M_{\feasibledp}$.
By monotonicity of $\stylemaps{\varphi}$ and $\stylemaps{J}_k$, $\testdp''\in\Phi$ and $\stylemaps{J}_k(\testdp'')\succeq \stylemaps{J}_k(\testdp'_{\ak},\testdp_{\alpha(-k)})\succ \stylemaps{J}_k(\testdp)$.
By Proposition~\ref{prop:own_port_potential}, and as $\testdp''_{\alpha(-k)}=\testdp_{\alpha(-k)}$,
\[
\ownporti{\players}(\testdp'')\succ\ownporti{\players}(\testdp)\succeq\ownporti{\players}(\hat{\principaldp}),\ \ownporti{-k}(\testdp'')=\ownporti{-k}(\testdp)\implies\ownport(\testdp'')\succ\ownport(\testdp)\succeq\ownport(\hat{\principaldp})\implies\hat{\principaldp}<_{\stylemaps{\pi}_k}\testdp''.
\]
So, by \wcompatibility, $\hat{\principaldp}\lesssim_{C_k}\testdp''$ or $\hat{\principaldp}\lesssim_{\stylemaps{\tau}_k}\testdp''$.
The first is impossible, because
\[
\principaldp_{\alpha(-k)}\in C_k(\principaldp_{\ak})\subseteq C_k(\hat{\principaldp}_{\ak})\subseteq C_k(\testdp''_{\ak})\implies\testdp''_{\ak}\in\Phi(\principaldp_{\alpha(-k)})
\]
and, as $\ownport(\testdp'')\succ\ownport(\testdp)\succeq\ownport(\principaldp)$ by monotonicity of $\ownporti{\players}$ and the definition of $B$,
\[
\stylemaps{J}_k(\testdp''_{\ak},\principaldp_{\alpha(-k)})=\tup{\ownport(\testdp''),\otherport(\principaldp)}\succ\tup{\ownport(\principaldp),\otherport(\principaldp)}=\stylemaps{J}_k(\principaldp),
\]
against $\principaldp\in\equilibria$.
So $\extport(\testdp'')\succeq\extport(\hat{\principaldp})\succeq\extport(\principaldp)$, and:
\begin{itemize}
\item $\stylemaps{J}_k(\testdp'')\succ \stylemaps{J}_k(\testdp)\succeq \stylemaps{J}_k(\principaldp)$;
\item $\forall\,l\in\players\setminus\{k\}$, $\stylemaps{J}_l(\testdp'')\succeq\stylemaps{J}_l(\principaldp)$, since the components of $\stylemaps{J}_l$ on the boxes of $\ak$ are components of $\extport$, and its other components lie on boxes of $\alpha(-k)$, where $\testdp''$ and $\testdp$ agree and $\stylemaps{J}_l(\testdp)\succeq\stylemaps{J}_l(\principaldp)$.
\end{itemize}
Therefore $\stylemaps{J}_{\players}(\testdp'')\succeq \stylemaps{J}_{\players}(\principaldp)$, and $\testdp''\in B(\principaldp,\hat{\principaldp})$.
\end{proof}

\begin{proof}[Proof of Lemma~\ref{lem:weak_compatibility_class}]
By Assumption~\ref{ass:maximal}, $B(\principaldp,\hat{\principaldp})\subseteq\Phi\cap M_{\feasibledp}$ is finite, so $\exists\,\testdp^*\in B(\principaldp,\hat{\principaldp})$ such that $\ownporti{\players}(\testdp)\preceq\ownporti{\players}(\testdp^*)$ and $\ownporti{\players}(\testdp^*)\in\Max\ownporti{\players}\big(B(\principaldp,\hat{\principaldp})\big)$.
By Lemma~\ref{lem:weak_compatibility_step}, $\testdp^*\in\equilibria$, so $\stylemaps{J}_{\players}(\testdp^*)=\stylemaps{J}_{\players}(\principaldp)$, as $\principaldp\in\equilibria^{\max}$.
Then, by monotonicity of $\ownporti{\players}$,
\[
\ownporti{\players}(\principaldp)\preceq\ownporti{\players}(\hat{\principaldp})\preceq\ownporti{\players}(\testdp)\preceq\ownporti{\players}(\testdp^*)=\ownporti{\players}(\principaldp)\implies\ownporti{\players}(\testdp)=\ownporti{\players}(\testdp^*)\in\Max\ownporti{\players}\big(B(\principaldp,\hat{\principaldp})\big),
\]
so, by Lemma~\ref{lem:weak_compatibility_step}, $\testdp\in\equilibria$, and $\stylemaps{J}_{\players}(\testdp)=\stylemaps{J}_{\players}(\principaldp)$, as $\principaldp\in\equilibria^{\max}$.
\end{proof}

\begin{proof}[Proof of Lemma~\ref{lem:lowering_equilibria}]
Let $k\in\players$ and $\tilde{\principaldp}_{\ak}\in\Phi(\principaldp'_{\alpha(-k)})$.
By monotonicity of $\stylemaps{\varphi}$, $\tilde{\principaldp}_{\ak}\in\Phi(\principaldp_{\alpha(-k)})$, so, by monotonicity of $\stylemaps{J}_k$ and as $\principaldp\in\equilibria$,
\[
\stylemaps{J}_k(\tilde{\principaldp}_{\ak},\principaldp'_{\alpha(-k)})\preceq \stylemaps{J}_k(\tilde{\principaldp}_{\ak},\principaldp_{\alpha(-k)})\nsucc \stylemaps{J}_k(\principaldp)=\stylemaps{J}_k(\principaldp')\implies \stylemaps{J}_k(\tilde{\principaldp}_{\ak},\principaldp'_{\alpha(-k)})\nsucc \stylemaps{J}_k(\principaldp').
\]
Therefore $\principaldp'\in\equilibria$.
\end{proof}

\begin{proof}[Proof of Corollary~\ref{cor:minimal_maximal_equilibria}]
By Assumption~\ref{ass:compact}, $\exists\,\principaldp_*\in\Min[\principaldp]$ such that $\principaldp_*\preceq\principaldp$.
Then $\principaldp_*\in\equilibria$ by Lemma~\ref{lem:lowering_equilibria}, and $\principaldp_*\in\equilibria^{\max}$, since an equilibrium that Pareto-dominates $\principaldp_*$ would Pareto-dominate $\principaldp$.
\end{proof}

\begin{proof}[Proof of Lemma~\ref{lem:PF_pinned_equilibrium}]
Let $k\in\players$, $\testdp'_{\ak}\in\Phi(\testdp_{\alpha(-k)})$, $\testdp'\coloneqq\tup{\testdp'_{\ak},\testdp_{\alpha(-k)}}$, and $\stylemaps{J}_k(\testdp')\succ \stylemaps{J}_k(\testdp)$.
For $l\in\players\setminus\{k\}$ and every component $\stylecomp{r}$ of $\stylemaps{J}_l$:
\begin{itemize}
\item $\testdp=_{\stylecomp{r}}\testdp'$ if $\stylecomp{r}$ lies on a box of $\alpha(-k)$;
\item $\testdp\lesssim_{\stylecomp{r}}\testdp'$ if $\stylecomp{r}$ is a component of $\ownport$, as $\stylemaps{J}_k(\testdp')\succeq \stylemaps{J}_k(\testdp)$;
\item $\testdp\lesssim_{\stylecomp{r}}\testdp'$ if $\stylecomp{r}$ lies on a box of $\ak$ and is not a component of $\ownport$, as $\stylecomp{r}$ is then an externality component of $k$ (Remark~\ref{rem:externality}), pinned at $\testdp$.
\end{itemize}
So
\[
\stylemaps{J}_l(\testdp')\succeq \stylemaps{J}_l(\testdp)\succeq \stylemaps{J}_l(\principaldp)\quad\forall\,l\in\players\setminus\{k\}
\]
and
\[
\stylemaps{J}_k(\testdp')\succ \stylemaps{J}_k(\testdp)\succeq \stylemaps{J}_k(\principaldp).
\]
Then $\testdp'\in A$, and, by Proposition~\ref{prop:own_port_potential}, $\ownporti{\players}(\testdp')\succ\ownporti{\players}(\testdp)$, against $\ownporti{\players}(\testdp)\in\Max\ownporti{\players}(A)$.
Therefore $\testdp\in\equilibria$.
\end{proof}

\begin{proof}[Proof of Lemma~\ref{lem:PF_pinning}]
Let $\stylecomp{p}_1,\ldots,\stylecomp{p}_s$ be the components of the statement, with owners $k_1,\ldots,k_s$, links $\stylelink{\ell}_1,\ldots,\stylelink{\ell}_s$ of \pfcompatibility{} and fillers $\stylecomp{q}_1,\ldots,\stylecomp{q}_s$.
Let $\testdp^0\coloneqq\testdp$ and, for $t=1,\ldots,s$, let $\testdp^t\in\Phi$ be the profile of Definition~\ref{def:filler} for the filler $\stylecomp{q}_t$ at $\testdp^{t-1}$: $\testdp^t\lesssim_{\stylecomp{q}_t}\testdp^{t-1}$, $\testdp^t=_{\stylecomp{z}}\testdp^{t-1}$ $\forall\,\stylecomp{z}\neq\stylecomp{q}_t$, and every tuple equal to $\testdp^t$ off $\stylecomp{p}_t$ and not above $\testdp^t$ at $\stylecomp{p}_t$ violates $\stylelink{\ell}_t$.
Let $\hat\testdp\coloneqq\testdp^s$.
The fillers lie in no utility, so $\hat\testdp\in[\testdp]$, and $\hat\testdp\preceq\testdp$.

Let $t\in\{1,\ldots,s\}$, $k\coloneqq k_t$, $\minimaldp'\in\Phi$ with $\minimaldp'_{\alpha(-k)}=\hat\testdp_{\alpha(-k)}$, and suppose $\hat\testdp\not\lesssim_{\stylecomp{p}_t}\minimaldp'$.
Let $\tilde\testdp$ be equal to $\minimaldp'$ at $\stylecomp{p}_t$, and to $\testdp^t$ at every other component.
Then:
\begin{itemize}
\item $\tilde\testdp$ violates $\stylelink{\ell}_t$, as $\testdp^t=_{\stylecomp{p}_t}\hat\testdp\not\lesssim_{\stylecomp{p}_t}\minimaldp'=_{\stylecomp{p}_t}\tilde\testdp$, where the equality holds because $\stylecomp{p}_t$ lies in a utility and is no filler;
\item $\minimaldp'$ violates $\stylelink{\ell}_t$, as $\minimaldp'\lesssim_{\stylecomp{z}}\tilde\testdp$ at every end $\stylecomp{z}$ of an edge of $\stylelink{\ell}_t$ on the boxes $1,\ldots,m$, and lowering the values at the ends of its edges keeps a link violated (Definition~\ref{def:violated_links}): at $\stylecomp{p}_t$ the two are equal, and elsewhere, by \pfcompatibility, $\stylecomp{z}$ lies on a box of $\alpha(-k)$, where $\minimaldp'$ and $\hat\testdp$ agree and $\hat\testdp\preceq\testdp^t$.
\end{itemize}
This contradicts $\minimaldp'\in\Phi$: a feasible profile violates no link, since the implementations of the boxes of $T$ in an element of $\impsp(\minimaldp')$ give values that satisfy the conditions of Definition~\ref{def:violated_links}.
Therefore $\stylecomp{p}_t$ is pinned at $\hat\testdp$.
\end{proof}

\begin{proof}[Proof of Lemma~\ref{lem:PF_equilibrium}]\hfill\\
(i) Let $\hat\testdp$ be a profile of Lemma~\ref{lem:PF_pinning}.
As $\stylemaps{J}_{\players}(\hat\testdp)=\stylemaps{J}_{\players}(\testdp)$ and $\stylemaps{J}_k=\tup{\ownport,\otherport}$ $\forall\,k\in\players$, $\hat\testdp\in A$ and $\ownporti{\players}(\hat\testdp)\in\Max\ownporti{\players}(A)$.
By \pfcompatibility, every externality component of every $k\in\players$ that is not a component of $\ownport$ satisfies \pfcompatibility, so it is pinned at $\hat\testdp$.
Therefore $\hat\testdp\in[\testdp]\cap\equilibria$, by Lemma~\ref{lem:PF_pinned_equilibrium}.

\bigskip
\noindent(ii) Let $\minimaldp\in\Min[\testdp]$.
By Lemma~\ref{lem:PF_pinning}, some $\hat\minimaldp\in[\minimaldp]$ with $\hat\minimaldp\preceq\minimaldp$ has every component of \pfcompatibility{} pinned, and $\hat\minimaldp=\minimaldp$, as $\minimaldp\in\Min[\testdp]$.
As $\stylemaps{J}_{\players}(\minimaldp)=\stylemaps{J}_{\players}(\testdp)$, $\minimaldp\in A$ and $\ownporti{\players}(\minimaldp)\in\Max\ownporti{\players}(A)$.
Therefore $\minimaldp\in\equilibria$, by Lemma~\ref{lem:PF_pinned_equilibrium}.
\end{proof}

\begin{proof}[Proof of Lemma~\ref{lem:fixreqmaxfuni}]
Let $Y\coloneqq\Max\{\prov^{\flat}(\imp)\mid\imp\in\impsp(\feasibledp)\}$, the set $Y$ of Definition~\ref{def:fixreqmaxfuni} at $\resel_0=\bullet$.
$\forall\,\imp\in\impsp(\feasibledp)$, $\marginali{\players}(\principaldp^{\imp})=\DP_{\imp}({\colF\mathbf{U}}_{\players},{\colR\mathbf{V}}_{\players})$, and these DPIs are ordered as the values $\prov^{\flat}(\imp)$ in ${\colF\mathbf{U}}_{\players}\times{\colR\mathbf{V}}_{\players}^{\op}$.
So, by Definition~\ref{def:maxfunminreq} and the definition of $M_{\marginali{\players}(\feasibledp)}$,
\[
\principaldp^{\imp}\in\resultquery\iff\prov^{\flat}(\imp)\in Y\qquad\forall\,\imp\in\impsp(\feasibledp).
\]
Let $X\coloneqq\textnormal{\FixReqMaxFunI}(\marginali{\players}^{\flat}(\feasibledp),\bullet)$, so $\hat{\resultquery}(\feasibledp)=\stylemaps{\rho}(X)$.
Then:
\begin{itemize}
\item $\prov^{\flat}(\imp)\in Y$ $\forall\,\DP_{\imp}\in X$, so $\hat{\resultquery}(\feasibledp)\subseteq\resultquery$;
\item $\forall\,\principaldp\in\resultquery$ and $\imp'\in\impsp(\principaldp)$, $\principaldp=\principaldp^{\imp'}$, so $\prov^{\flat}(\imp')\in Y$, and $X$ holds exactly one $\DP_{\imp}$ with $\prov^{\flat}(\imp)=\prov^{\flat}(\imp')$, that is, with $\marginali{\players}(\principaldp^{\imp})=\marginali{\players}(\principaldp)$.
\end{itemize}
Therefore, as two profiles of $\Phi$ have the same utilities if and only if they have the same value of $\marginali{\players}$, $|\hat{\resultquery}(\feasibledp)\cap[\principaldp]|=1$ $\forall\,\principaldp\in\resultquery$.
\end{proof}

\begin{proof}[Proof of Corollary~\ref{cor:equilibria_query_open_games}]
By Propositions~\ref{prop:sdcs_closed} and~\ref{prop:query_merged}, $\equilibria=\equilibria_{\mathcal{G}_{\feasibledp}}$ and $\resultquery=\equilibria_{!_*\mathcal{G}_{\feasibledp}}$, and both problems have the feasible profiles $\Phi$, which is not empty by~\eqref{eq:d_feasible}.
Therefore Theorem~\ref{thm:sdcs_open_games}~(iii) gives the claim.
\end{proof}


\newpage

\bibliographystyle{IEEEtran}
\bibliography{refs}

\end{document}